\documentclass[aip,pop,reprint,onecolumn,amsmath,amssymb]{revtex4-2}
\usepackage[letterpaper,margin=1in]{geometry}
\usepackage{graphicx}
\usepackage{bm}
\usepackage[T1]{fontenc}

\usepackage[utf8]{inputenc}
\usepackage[compat=1.1.0]{tikz-feynman}
\tikzfeynmanset{
  dressed fermion/.style={
    /tikz/draw=none,
    /tikz/postaction={
      /tikz/draw,
      /tikz/double=white,
      /tikz/double distance=1.5pt,
      /tikzfeynman/with arrow=0.5
    }
  }
}
\usepackage{lmodern}
\usepackage{algpseudocode}
\newcounter{paperalgorithm}
\newcommand{\paperalgorithmcaption}[1]{%
  \refstepcounter{paperalgorithm}%
  \noindent\textbf{Algorithm~\thepaperalgorithm. #1}\par\smallskip}
\usepackage{amsmath,amssymb,bm}
\usepackage{slashed}
\usepackage{array}[=2016-10-06]
\usepackage{booktabs,tabularx}
\usepackage[hidelinks]{hyperref}

\AtBeginDocument{\setlength{\tabcolsep}{5pt}}
\usepackage{amsmath,amssymb}
\usepackage{booktabs}
\usepackage{tabularx}
\usepackage{longtable}
\usepackage{array}
\usepackage{xcolor}
\usepackage{listings}
\usepackage{enumitem}
\usepackage{needspace}
\usepackage[hidelinks]{hyperref}
\hypersetup{
  pdftitle={Implementation of spin- and polarisation-resolved QED processes in the particle-in-cell code EPOCH},
  pdfauthor={Zheyuan Chen, Diana Gorlova, Christopher Ridgers}
}
\usepackage{slashed}
\usepackage{booktabs}
\usepackage{amsmath}
\usepackage{colortbl}
\usepackage{xcolor}

\newcommand{\vs}{\mathbf{s}}

\newcommand{\vB}{\mathbf{B}}
\newcommand{\vE}{\mathbf{E}}
\newcommand{\vbeta}{\bm{\beta}}
\newcommand{\vOmega}{\bm{\Omega}}
\newcommand{\hv}{\hat{\mathbf{v}}}
\newcommand{\hn}{\hat{\mathbf{n}}}

\newcolumntype{L}{>{\raggedright\arraybackslash}X}
\definecolor{deckbg}{RGB}{246,246,243}
\definecolor{deckcomment}{RGB}{110,110,110}
\lstdefinelanguage{epochdeck}{
  morekeywords={begin,end},
  sensitive=true,
  morecomment=[l]{\#},
}
\tikzfeynmanset{warn luatex=false}
\begin{document}
\bibpunct{[}{]}{,}{n}{}{,}
\tikzfeynmanset{
  dressed fermion/.style={
    /tikz/draw=none,
    /tikz/postaction={
      /tikz/draw,
      /tikz/double=white,
      /tikz/double distance=1.5pt,
      /tikzfeynman/with arrow=0.5
    }
  },
  dressed anti fermion/.style={
    /tikz/draw=none,
    /tikz/postaction={
      /tikz/draw,
      /tikz/double=white,
      /tikz/double distance=1.5pt,
      /tikzfeynman/with reversed arrow=0.5
    }
  }
}

\newcommand{\FeynNLCS}{%
  \begin{tikzpicture}
    \begin{feynman}
      \vertex (ei) at (-2,0) {$e^-(p_i,s_i)$};
      \vertex (v) at (0,0);
      \vertex (eo) at (2,1.1) {$e^-(p_f,s_f)$};
      \vertex (g) at (2,-1.1) {$\gamma(k', \varepsilon_{\lambda'})$};
      \diagram*{
        (ei) -- [dressed fermion] (v),
        (v) -- [dressed fermion] (eo),
        (v) -- [photon] (g),
      };
    \end{feynman}
  \end{tikzpicture}%
}

\newcommand{\FeynNBW}{%
  \begin{tikzpicture}
    \begin{feynman}
      \vertex (g) at (-2,0) {$\gamma(k,\varepsilon_\lambda)$};
      \vertex (v) at (0,0);
      \vertex (em) at (2,1.1) {$e^-(p_-,s_-)$};
      \vertex (ep) at (2,-1.1) {$e^+(p_+,s_+)$};
      \diagram*{
        (g) -- [photon] (v),
        (v) -- [dressed fermion] (em),
        (v) -- [dressed anti fermion] (ep),
      };
    \end{feynman}
  \end{tikzpicture}%
}

\newcommand{\FeynPairOrdered}[3]{%
  \begin{tikzpicture}
    \begin{feynman}
      \vertex (gu) at (-2,0.9) {$#1$};
      \vertex (gl) at (-2,-0.9) {$#2$};
      \vertex (vt) at (0,0.7);
      \vertex (vb) at (0,-0.7);
      \vertex (em) at (1.8,1.35) {$e^-(p_-,s_-)$};
      \vertex (ep) at (1.8,-1.35) {$e^+(p_+,s_+)$};
      \diagram*{
        (ep) -- [fermion] (vb)
             -- [fermion, edge label'=$#3$] (vt)
             -- [fermion] (em),
        (gu) -- [photon] (vt),
        (gl) -- [photon] (vb),
      };
    \end{feynman}
  \end{tikzpicture}%
}

\newcommand{\FeynLBWOne}{%
  \FeynPairOrdered
    {\gamma(k_i,\varepsilon_i)}
    {\gamma(k_j,\varepsilon_j)}
    {\ell_i}%
}
\newcommand{\FeynLBWTwo}{%
  \FeynPairOrdered
    {\gamma(k_j,\varepsilon_j)}
    {\gamma(k_i,\varepsilon_i)}
    {\ell_j}%
}

\newcommand{\FeynBHOne}{%
  \FeynPairOrdered
    {\gamma(k,\varepsilon_\lambda)}
    {\gamma_{\rm C}^{*}(q)}
    {\ell_1}%
}
\newcommand{\FeynBHTwo}{%
  \FeynPairOrdered
    {\gamma_{\rm C}^{*}(q)}
    {\gamma(k,\varepsilon_\lambda)}
    {\ell_2}%
}

\newcommand{\FeynBremOrdered}[2]{%
  \begin{tikzpicture}
    \begin{feynman}
      \vertex (ei) at (-2.4,0) {$e^-(p_i,s_i)$};
      \vertex (v1) at (-0.7,0);
      \vertex (v2) at (0.7,0);
      \vertex (ef) at (2.4,0) {$e^-(p_f,s_f)$};
      \diagram*{
        (ei) -- [fermion] (v1)
             -- [fermion] (v2)
             -- [fermion] (ef),
      };
      #1
      #2
    \end{feynman}
  \end{tikzpicture}%
}
\newcommand{\FeynBremOne}{%
  \FeynBremOrdered
    {\vertex (c) at (-0.7,-1.4) {$\gamma_{\rm C}^{*}(q)$};
     \diagram*{(c) -- [photon] (v1)};}
    {\vertex (g) at (1.7,1.4) {$\gamma(k,\varepsilon_\lambda)$};
     \diagram*{(v2) -- [photon] (g)};}%
}
\newcommand{\FeynBremTwo}{%
  \FeynBremOrdered
    {\vertex (g) at (-1.7,1.4) {$\gamma(k,\varepsilon_\lambda)$};
     \diagram*{(v1) -- [photon] (g)};}
    {\vertex (c) at (0.7,-1.4) {$\gamma_{\rm C}^{*}(q)$};
     \diagram*{(c) -- [photon] (v2)};}%
}

\newcommand{\FeynAnnihilationOrdered}[3]{%
  \begin{tikzpicture}
    \begin{feynman}
      \vertex (em) at (-2,1.35) {$e^-(p_-,s_-)$};
      \vertex (ep) at (-2,-1.35) {$e^+(p_+,s_+)$};
      \vertex (vt) at (0,0.7);
      \vertex (vb) at (0,-0.7);
      \vertex (gu) at (2,0.9) {$#1$};
      \vertex (gl) at (2,-0.9) {$#2$};
      \diagram*{
        (em) -- [fermion] (vt)
             -- [fermion, edge label'=$#3$] (vb)
             -- [fermion] (ep),
        (vt) -- [photon] (gu),
        (vb) -- [photon] (gl),
      };
    \end{feynman}
  \end{tikzpicture}%
}

\newcommand{\FeynAnnihilationTwoOne}{%
  \FeynAnnihilationOrdered
    {\gamma(k_a,\varepsilon_a)}
    {\gamma(k_b,\varepsilon_b)}
    {\ell_a}%
}
\newcommand{\FeynAnnihilationTwoTwo}{%
  \FeynAnnihilationOrdered
    {\gamma(k_b,\varepsilon_b)}
    {\gamma(k_a,\varepsilon_a)}
    {\ell_b}%
}

\newcommand{\FeynAnnihilationOne}{%
  \begin{tikzpicture}
    \begin{feynman}
      \vertex (em) at (-2,1.1) {$e^-(p_-,s_-)$};
      \vertex (ep) at (-2,-1.1) {$e^+(p_+,s_+)$};
      \vertex (v) at (0,0);
      \vertex (g) at (2,0) {$\gamma(k,\varepsilon_\lambda)$};
      \diagram*{
        (em) -- [dressed fermion] (v),
        (ep) -- [dressed anti fermion] (v),
        (v) -- [photon] (g),
      };
    \end{feynman}
  \end{tikzpicture}%
}

\newcommand{\FeynSelfEnergy}{%
  \begin{tikzpicture}
    \begin{feynman}
      \vertex (ei) at (-2.8,0) {$e^-(p,s)$};
      \vertex (v1) at (-0.9,0);
      \vertex (v2) at (0.9,0);
      \vertex (eo) at (2.8,0) {$e^-(p,s')$};
      \diagram*{
        (ei) -- [dressed fermion] (v1),
        (v1) -- [dressed fermion] (v2),
        (v2) -- [dressed fermion] (eo),
        (v1) -- [photon, half left] (v2),
      };
    \end{feynman}
  \end{tikzpicture}%
}

\newcommand{\FeynVacBiref}{%
  \begin{tikzpicture}
    \begin{feynman}
      \vertex (gi) at (-2.2,0) {$\gamma(k, \varepsilon_\lambda)$};
      \vertex (v1) at (-0.8,0);
      \vertex (v2) at (0.8,0);
      \vertex (go) at (2.2,0) {$\gamma(k, \varepsilon_{\lambda'})$};
      \diagram*{
        (gi) -- [photon] (v1),
        (v1) -- [dressed fermion, half left] (v2),
        (v2) -- [dressed fermion, half left] (v1),
        (v2) -- [photon] (go),
      };
    \end{feynman}
  \end{tikzpicture}%
}

\newcommand{\FeynForwardBox}[4]{%
  \begin{tikzpicture}
    \begin{feynman}
      \vertex (iu) at (-2.5,1.1) {$#1$};
      \vertex (il) at (-2.5,-1.1) {$#2$};
      \vertex (ou) at (2.5,1.1) {$#3$};
      \vertex (ol) at (2.5,-1.1) {$#4$};
      \vertex (a) at (-0.7,0.6);
      \vertex (b) at (-0.7,-0.6);
      \vertex (c) at (0.7,0.6);
      \vertex (d) at (0.7,-0.6);
      \diagram*{
        (iu) -- [photon] (a),
        (il) -- [photon] (b),
        (c) -- [photon] (ou),
        (d) -- [photon] (ol),
        (b) -- [fermion] (a)
            -- [fermion] (c)
            -- [fermion] (d)
            -- [fermion] (b),
      };
    \end{feynman}
  \end{tikzpicture}%
}

\newcommand{\FeynLbLForward}{%
  \FeynForwardBox
    {\gamma(k_i,\varepsilon_i)}
    {\gamma(k_j,\varepsilon_j)}
    {\gamma(k_i,\varepsilon_i')}
    {\gamma(k_j,\varepsilon_j')}%
}

\newcommand{\FeynDelbruckForward}{%
  \FeynForwardBox
    {\gamma(k,\varepsilon_\lambda)}
    {\gamma_{\rm C}^{*}(q)}
    {\gamma(k,\varepsilon_{\lambda'})}
    {\gamma_{\rm C}^{*}(q)}%
}

\newcommand{\FeynBremForward}{%
  \begin{tikzpicture}
    \begin{feynman}
      \vertex (ei) at (-3.3,0) {$e^-(p,s)$};
      \vertex (c1) at (-1.6,0);
      \vertex (v1) at (-0.7,0);
      \vertex (v2) at (0.7,0);
      \vertex (c2) at (1.6,0);
      \vertex (eo) at (3.3,0) {$e^-(p,s')$};
      \vertex (n1) at (-1.6,-1.3) {$\gamma_{\rm C}^{*}(q)$};
      \vertex (n2) at (1.6,-1.3) {$\gamma_{\rm C}^{*}(q)$};
      \diagram*{
        (ei) -- [fermion] (c1)
             -- [fermion] (v1)
             -- [fermion] (v2)
             -- [fermion] (c2)
             -- [fermion] (eo),
        (v1) -- [photon, half left] (v2),
        (n1) -- [photon] (c1),
        (c2) -- [photon] (n2),
      };
    \end{feynman}
  \end{tikzpicture}%
}

\title{Implementation of spin- and polarisation-resolved QED processes in the particle-in-cell code EPOCH}

\author{Zheyuan Chen}
\email{zheyuan.chen@york.ac.uk}
\author{Diana Gorlova}
\author{Chris Ridgers}

\affiliation{York Plasma Institute, University of York, UK}

\begin{abstract}
We describe a spin and polarisation package for the open-source particle-in-cell (PIC) code EPOCH. Leptons carry their rest-frame spin vector and photons their Stokes vector. Spin and polarisation change how leptons radiate and how photons create pairs in intense laser fields, and they are the observables of proposed sources of polarised electron, positron, and $\gamma$-ray beams and of tests of vacuum birefringence. Spins precess according to the Thomas--Bargmann--Michel--Telegdi (T-BMT) equation with the field-dependent anomalous magnetic moment, and nonlinear Compton scattering (NCS) and nonlinear Breit--Wheeler (NBW) pair production use fully spin- and polarisation-resolved rates in the locally constant crossed-field approximation. The package also includes polarised linear Breit--Wheeler (LBW) pair production, vacuum birefringence, and, to our knowledge for the first time in a PIC code, polarised Bethe--Heitler (BH) pair production and bremsstrahlung. For every process, the evolution of particles that do not undergo an event follows from a single density-matrix equation; this results in the quantum no-event evolution. Each part is validated against theory, experiment, or other codes. T-BMT spin precession is second-order accurate in the time step in prescribed fields; the Sokolov--Ternov equilibrium polarisation and relaxation time agree with theory to $0.1\%$ and $1\%$ for $\chi_e=0.1$--$3$; the photon polarisation agrees with the synchrotron limit and with the Monte Carlo code Ptarmigan; the polarised linear Breit--Wheeler cross-sections agree with theory within $1.7\%$; vacuum birefringence follows the one-loop result to $2\times10^{-3}$ per photon in a focused three-dimensional pulse; and the Bethe--Heitler helicity transfer agrees with the Olsen--Maximon theory to $10^{-3}$ and with the KEK-ATF measurement of positron polarisation.
\end{abstract}

\maketitle

\tableofcontents
\clearpage

\section{Introduction}

Multi-petawatt lasers now deliver peak powers of 10\,PW~\cite{radier2022} and have reached focused intensities above $10^{23}\,\mathrm{W\,cm^{-2}}$~\cite{yoon2021}. At these intensities the normalised electric field amplitude $a_0=eE_0/(m_ec\omega)$ exceeds 100, and an electron of GeV energy sees, in its rest frame, a field comparable to the Schwinger field
$E_S=m_e^2c^3/(e\hbar)\simeq1.3\times10^{18}\,\mathrm{V\,m^{-1}}$. The ratio is measured by the quantum nonlinearity parameters, $\chi_e$ for leptons and $\chi_\gamma$ for photons (Sec.~\ref{sec:sf-basics}). When $\chi_e\gtrsim1$, radiation reaction due to photon emission (nonlinear Compton scattering) is strongly quantum, the recoil of each emission is significant, and photons may decay into electron--positron pairs (nonlinear Breit--Wheeler). This is the regime of strong-field quantum electrodynamics (SFQED)~\cite{dipiazza2012,gonoskov2022,fedotov2023}. It has been probed in electron--laser collisions, from SLAC E144~\cite{bula1996,burke1997}
to all-optical experiments with laser-wakefield-accelerated beams~\cite{cole2018,poder2018,mirzaie2024}, and dedicated experiments such as LUXE are planned~\cite{luxe2021}.

Particle-in-cell (PIC) codes are a widely used tool for modelling laser--plasma interactions. Coupled with Monte Carlo methods, they can include SFQED processes, in what are called QED-PIC codes: photon emission and pair production are treated as point-like stochastic events with rates from the locally constant crossed-field approximation (LCFA), while the fields and the classical particle motion are evolved as usual~\cite{elkina2011,ridgers2014,gonoskov2015}. QED-PIC codes have been used to study radiation reaction, pair production, and QED
cascades, bright $\gamma$-ray sources, and laboratory astrophysical plasmas. EPOCH~\cite{ridgers2014,arber2015} is one of the open-source codes with these capabilities, alongside Smilei~\cite{derouillat2018}, OSIRIS~\cite{fonseca2002}, and codes built on the PICSAR-QED~\cite{fedeli2022} and SFQEDtoolkit~\cite{montefiori2023} libraries. Besides the strong-field processes, EPOCH includes bremsstrahlung~\cite{morris2021} and Bethe--Heitler (BH) pair production in the Coulomb field of the target nuclei, as do some other codes~\cite{martinez2019}, and, recently, linear Breit--Wheeler (LBW) pair production by colliding photons~\cite{He2023Algorithm}.

In most of these codes the leptons are usually unpolarised and the photons carry no polarisation. Yet the SFQED rates depend on both. A lepton's emission rate depends on its spin relative to the rest-frame magnetic field, and the rates of spin flips during emission differ between the two spin directions, so leptons can polarise spontaneously in a field whose direction does not average out, as in the Sokolov--Ternov effect~\cite{sokolov1964,baier1970,delsorbo2017,seipt2018}. Unpolarised leptons emit photons that are, on average, partially linearly polarised along the rest-frame electric field, whereas NBW is faster for photons polarised perpendicular to the local transverse electric force direction than for those polarised along it, so polarisation changes the pair yield of a QED cascade~\cite{kingelkinaruhl2013,seipt2021}. Many schemes have been proposed to produce polarised electron, positron, and $\gamma$-ray beams with intense lasers~\cite{li2019,chen2019,li2020gamma,li2020positron, li2022,sun2022}. Such beams are needed at colliders~\cite{moortgatpick2008} and in polarised positron sources~\cite{abbott2016,omori2006}, and the spin of ejected particles can also serve as a diagnostic of the transient fields in a plasma~\cite{gong2021}. Finally, a strong field makes the vacuum birefringent and dichroic for a high-energy photon, a long-sought signature of SFQED~\cite{heinzl2006,dinu2014,bragin2017,king2023birefringence}.

The theory needed to include these effects is now complete at the level of the LCFA. Each massive particle carries a spin vector, which precesses in the electromagnetic field according to the Thomas--Bargmann--Michel--Telegdi (T-BMT) equation~\cite{thomas1927,bargmann1959}. At the same order in the fine-structure constant $\alpha$ as the emission itself, the anomalous magnetic moment of an electron is no longer the constant $\alpha/2\pi$ but depends on $\chi_e$~\cite{ritus1970,meuren2011,ilderton2020}. The fully spin- and polarisation-resolved LCFA probabilities of NCS and NBW, with the spins of all leptons and the Stokes vector of the photon kept, have been derived by several groups~\cite{seiptking2020,torgrimsson2021,chen2022}. The same loop corrections give the change of the spin or polarisation of a particle that does not emit or decay, which must be included to retain unitarity~\cite{torgrimsson2021,qian2025}. The polarised LBW cross section, including its dependence on the pair angles, has been given by Zhao \emph{et al.}~\cite{zhao2023}.

Monte Carlo and PIC codes that use these results have appeared in the last few years. Among Monte Carlo codes without self-consistent fields, CAIN~\cite{chen1995cain} tracks polarised beams in beam--beam collisions, Ptarmigan~\cite{blackburn2023} resolves the photon polarisation in emission, and Geant4 includes polarised bremsstrahlung and BH pair production for the design of polarised positron sources~\cite{dollan2006}. Table~\ref{tab:codes} summarises the spin- and polarisation-resolved processes implemented in PIC codes. The T-BMT equation was added early to PIC codes for polarised beams in plasma accelerators~\cite{vieira2011,wen2019,wu2019}, and later radiative polarisation~\cite{thomas2020}. Gong, Hatsagortsyan, and Keitel extended EPOCH with T-BMT precession, spin-dependent photon emission, and the polarisation of the emitted photons, using the probabilities of Ref.~\cite{chen2022}, and used it to study electron polarisation in laser--plasma interactions and plasma instabilities~\cite{gong2021,gong2022prr,gong2023prl,shen2024}; the implementation is described in the supplementary material of those papers and is not publicly available. T-BMT precession alone was used in EPOCH to study spin-polarised beams from colliding-pulse injection~\cite{gong2023}. Spin- and polarisation-resolved NCS and NBW are now included in OSIRIS~\cite{qian2025}, SLIPs~\cite{wan2023},
YUNIC~\cite{song2021yunic,song2021njp} and SPIRE~\cite{wu2026spire}. OSIRIS, YUNIC, and SPIRE also evolve the spins and polarisations of particles that do not emit or decay~\cite{qian2025,wang2025rmpp,wu2026spire}, SLIPs updates the spins of leptons that do not emit~\cite{wan2023}, and OSIRIS and SPIRE use the field-dependent moment~\cite{qian2025,wu2026spire}; the YUNIC implementation is reviewed in Ref.~\cite{wang2025rmpp}. SLIPs and SPIRE include vacuum birefringence~\cite{wan2023,wu2026spire}, SLIPs includes polarised LBW and polarised linear Compton scattering (LCS)~\cite{dou2026fireball,dou2026}, as binary collisions sampled from the fully polarised cross-sections of Ref.~\cite{zhao2023cascade}, and YUNIC resolves the photon polarisation in LBW~\cite{songsheng2025}. These codes have produced much of the recent work on polarised beams from laser--plasma interactions. To our knowledge, however, none of these codes is publicly available with its spin- and polarisation-resolved module. OSIRIS is open source, but the public release does not include the module of Qian \emph{et al.}, which covers T-BMT, NCS, and NBW; its authors list vacuum birefringence, LBW, and polarised linear Compton scattering as future work~\cite{qian2025}. We are not aware of any PIC code that includes spin- or polarisation-dependent BH pair production or bremsstrahlung.

\begin{table*}[t]
\centering
\caption{Spin- and polarisation-resolved processes in PIC codes, as reported in the cited code papers. ``--'' means only that we found no published report of the feature; it does not mean that the feature has not been developed. The table reflects our own literature search, which covered peer-reviewed papers and preprints and is not necessarily complete, so features that exist in a code but are not described in a publication or in a public release, or that we did not find, are not shown. In the last column, ``--'' means that we know of no public release of the module. ``No-event'' is the spin and polarisation evolution of particles that do not emit or convert (Sec.~\ref{sec:no-transition-phys}); for NBW it is vacuum dichroism. LCS is linear Compton scattering, which EPOCH does not model. We have no access to these codes, so the features are taken from their publications as of the time of writing, and we welcome corrections from their developers.}
\label{tab:codes}
\small
\setlength{\tabcolsep}{2.8pt}
\begin{tabular}{@{}lcccccccccc@{}}
\toprule
code & T-BMT & $a(\chi_e)$ & \shortstack{NCS,\\NBW} & \shortstack{no-event\\NCS, NBW}
  & VB & LBW & \shortstack{no-event\\LBW} & LCS & \shortstack{BH,\\brems.} & public \\
\midrule
OSIRIS~\cite{qian2025}            & \checkmark & \checkmark & \checkmark & \checkmark
  & -- & -- & -- & -- & -- & -- \\
SLIPs~\cite{wan2023,dou2026fireball} & \checkmark & -- & \checkmark & NCS
  & \checkmark & \checkmark & -- & \checkmark & -- & -- \\
YUNIC~\cite{song2021njp,wang2025rmpp,songsheng2025} & \checkmark & -- & \checkmark & \checkmark
  & -- & no spin & -- & -- & -- & -- \\
SPIRE~\cite{wu2026spire}          & \checkmark & \checkmark & \checkmark & \checkmark
  & \checkmark & -- & -- & -- & -- & -- \\
\shortstack[l]{EPOCH, Gong\\\emph{et al.}~\cite{gong2021,gong2022prr}} & \checkmark & -- & NCS & --
  & -- & -- & -- & -- & -- & -- \\
EPOCH (this work)                 & \checkmark & \checkmark & \checkmark & \checkmark
  & \checkmark & \checkmark & \checkmark & -- & \checkmark & \checkmark \\
\bottomrule
\end{tabular}
\end{table*}

In this paper we describe the spin and polarisation package of EPOCH and its validation. For T-BMT, NCS, and NBW we broadly follow the algorithm of Qian \emph{et al.}~\cite{qian2025} implemented in OSIRIS, so that the two codes can be compared directly. Beyond bringing EPOCH to the state of the art in spin- and polarisation-resolved processes, the work makes four contributions. First, to our knowledge, this is the first PIC implementation of spin- and polarisation-dependent BH pair production and bremsstrahlung. It is based on the screened Olsen--Maximon kernels~\cite{olsenmaximon1959} and includes the helicity transfer to the pair, the longitudinal electron--positron spin correlation, the pair azimuth set by linear polarisation, and the photon polarisation and electron depolarisation in bremsstrahlung (Secs.~\ref{sec:BH-processes-phys} and~\ref{sec:BH-processes-code}). Second, photons that cross a polarised photon population without converting through LBW become polarised themselves, because one polarisation state converts faster than the other. We include this no-event evolution for every photon, not only for those taking part in a collision; in our tests it raises the transmission of an unpolarised probe from $1.9\%$ to $9.5\%$ at an optical depth of 4 (Sec.~\ref{sec:val-lbw-dichroism}). Third, the survivor update of every channel follows from a single density-matrix equation, which contains the coherent and absorptive parts of the forward amplitude, covers single-particle and two-body channels, and has an exact finite-step solution that keeps pure states pure (Sec.~\ref{sec:no-transition-phys}). The same equation gives vacuum birefringence and dichroism for photons, and shows that the BH survivor update is the identity. Fourth, the electron--positron spin correlation is retained in NBW, LBW, and BH along the sampled axis of the electron spin, by sampling the positron conditionally on the electron; we show which pair correlations this reproduces and which no pair of stored spin vectors can carry (Sec.~\ref{sec:NLCS-NBW-code}).

The paper is organised as follows. Section~\ref{sec:physics} defines the spin and polarisation conventions and summarises the physics of each process, and Sec.~\ref{sec:implementation} describes how each is implemented in EPOCH. Section~\ref{sec:validation} presents the verification and validation tests, and Sec.~\ref{sec:discussion} discusses the limitations and future work. The resolved kernels are listed in the appendices. The version of the code described here is archived on Zenodo~\cite{zenodo_epochspin}, and its use is documented in the EPOCH user manual.

\section{Physics model and conventions} \label{sec:physics}
We first define the spin and photon polarisation conventions used throughout the paper and in EPOCH. Lepton spins are represented by laboratory Cartesian components, whereas photon Stokes vectors refer to momentum-dependent reference axes. The resolved kernels use axes adapted to the local field or collision geometry. We then summarise the physics of each process implemented in EPOCH: T-BMT spin precession with the $\chi_e$-dependent anomalous magnetic moment, nonlinear Compton scattering (NCS), nonlinear Breit--Wheeler (NBW) pair production, linear Breit--Wheeler (LBW) pair production, Bethe--Heitler (BH) pair production and bremsstrahlung in the Coulomb field of a nucleus, and the no-event evolution of particles that undergo none of these processes during a timestep. Vacuum birefringence and dichroism are the no-event evolution of a photon in the NBW channel.

Each process is described in the approximation that is standard for it in QED-PIC and Monte Carlo codes. NCS and NBW, and the associated vacuum birefringence, use the locally constant crossed-field approximation (LCFA); LBW uses the tree-level vacuum two-photon amplitude~\cite{breitwheeler1934}; and BH pair production and bremsstrahlung use the high-energy, small-angle results of Olsen and Maximon in a screened Coulomb field with the Coulomb correction~\cite{olsenmaximon1959}. The lengthy resolved expressions are collected in the appendices. Our results are compared with published after conversion to EPOCH's conventions~\cite{seiptking2020,chen2022,torgrimsson2021,zhao2022,zhao2023,olsenmaximon1959,dinu2014,bragin2017,king2023birefringence}.

\subsection{Spin and photon polarisation conventions}
\label{sec:conventions}

Lepton spin $\mathbf s$ is the physical rest-frame polarisation vector, represented by Cartesian components in the laboratory frame, with $|\mathbf s|\leq1$, normalised such that equality denotes a pure state. A positron's vector denotes its physical spin, rather than its spinor label. A photon carries a Stokes vector $\boldsymbol\xi=(\xi_1,\xi_2,\xi_3)$ with $|\boldsymbol\xi|\leq1$; zero denotes an unpolarised state while unity denotes a pure state. On the local transverse axes $(e_1,e_2=e_1\times\hat n)$, $\xi_1=+1$ denotes linear polarisation along $e_1$, $\xi_2=+1$ positive helicity, and $\xi_3=+1$ linear polarisation along $(e_1+e_2)/\sqrt2$. These definitions also apply to mixed states.

A stored vector is the particle's one-particle (reduced) state: it fixes every single-particle average, but not the correlations with other particles, such as the spin correlation of a pair created in the same event (Secs.~\ref{sec:bethe-heitler-phys} and~\ref{sec:NLCS-NBW-code}).

The photon state is represented relative to reference axes ($\hat{n},\hat{r}_1,\hat{r}_2$) determined by its direction $\hat n$ and the lab-frame $\hat{z}$-axis:
\begin{equation}
 r_1=\frac{\hat z\times\hat n}{|\hat z\times\hat n|},
 \qquad r_2=\hat n\times r_1.
 \label{eq:photon-reference-axes}
\end{equation}
Near $\hat n\parallel\hat z$, $r_1$ is instead the normalised projection of $\hat x$ onto the transverse plane. In this reference frame, $\xi_{3,\mathrm{stored}}=+1$ denotes linear polarisation along $(r_1-r_2)/\sqrt2$; this sign follows the Stokes component ordering used by EPOCH. The axes are determined by the momentum, so only the three Stokes components are needed to represent the photon state.

For a local strong-field interaction, let $\hat v$ be the particle's direction and define
\begin{equation}
 \mathbf E_\perp=\mathbf E-\hat v(\hat v\cdot\mathbf E),\qquad
 \hat\varepsilon=
 \frac{\mathbf E_\perp+\mathbf v\times\mathbf B}
 {|\mathbf E_\perp+\mathbf v\times\mathbf B|},\qquad
 \hat\beta=\hat\varepsilon\times\hat v.
 \label{eq:local-field-axes}
\end{equation}
For a photon, take $\mathbf v=c\hat n$. The ordered component axes $(\hat\varepsilon,\hat\beta,\hat v)$ are left-handed: $\hat\varepsilon\times\hat\beta=-\hat v$. The lepton spin components in the strong-field kernels are projections of its physical spin onto these axes. The strong-field photon kernels use the transverse pair $(\hat E,\hat B)$, with $\hat B=\hat E\times\hat n$; their particular choice of $\hat E$ is specified with the kernels. When the effective transverse field vanishes, the local field axes are undefined and no field-basis rotation is made.

To relate the stored photon vector to a local pair $(e_1,e_1\times\hat n)$, set $c_\Omega=e_1\cdot r_1$, $d_\Omega=e_1\cdot r_2$, $C_\Omega=c_\Omega^2-d_\Omega^2$, and $S_\Omega=2c_\Omega d_\Omega$. In EPOCH's Stokes ordering the conversion is
\begin{equation}
 \begin{pmatrix}\xi_{1,\mathrm{loc}}\\
                 \xi_{2,\mathrm{loc}}\\
                 \xi_{3,\mathrm{loc}}\end{pmatrix}
 =\begin{pmatrix}C_\Omega&0&-S_\Omega\\0&1&0\\S_\Omega&0&C_\Omega\end{pmatrix}
 \begin{pmatrix}\xi_{1,\mathrm{stored}}\\
                 \xi_{2,\mathrm{stored}}\\
                 \xi_{3,\mathrm{stored}}\end{pmatrix}.
 \label{eq:stokes-frame-rotation}
\end{equation}
The inverse is the transpose. In the resolved kernels below, $\boldsymbol\xi$ denotes components on the stated local axes unless ``stored'' is written explicitly. For collision and scattering-plane bases, the corresponding rotation is made using the axes and Stokes ordering specified with that kernel.

The main text uses SI units; the appendices set $\hbar=c=1$.

\subsection{Strong-field parameters and the locally constant crossed-field approximation}
\label{sec:sf-basics}
An intense laser of angular frequency $\omega_L$ and peak field $E_0$ is characterised by its normalised amplitude $a_0=eE_0/(mc\omega_L)$. Whether a particle in such a field behaves quantum mechanically is measured by the quantum nonlinearity parameters
\begin{equation}
 \chi_e=\frac{\gamma}{E_S}\sqrt{(\mathbf E+\mathbf v\times\mathbf B)^2-\frac{(\mathbf v\cdot\mathbf E)^2}{c^2}},\qquad
 \chi_\gamma=\frac{\hbar\omega}{mc^2E_S}\bigl|\mathbf E_\perp+c\hat n\times\mathbf B\bigr|,
 \label{eq:chi}
\end{equation}
where $E_S=m^2c^3/(e\hbar)\simeq1.3\times10^{18}\,\mathrm{V\,m^{-1}}$ is the Schwinger field and $\mathbf E_\perp$ is the field component transverse to the photon direction $\hat n$. $\chi_e$ is the field in the lepton's rest frame in units of $E_S$, and $\chi_\gamma$ plays the same role for a photon of energy $\hbar\omega$. For a lepton colliding head on with a plane wave, $\chi_e\simeq2\gamma a_0\hbar\omega_L/(mc^2)$. When $\chi_e\gtrsim1$ the recoil of a single emission is comparable to the lepton energy. NBW pair production, exponentially suppressed as $\exp[-8/(3\chi_\gamma)]$ for $\chi_\gamma\ll1$, becomes efficient for $\chi_\gamma\gtrsim1$~\cite{ritus1970,dipiazza2012}.

The strong-field rates in EPOCH use the LCFA. Each event is treated as instantaneous, with the rate of a constant crossed field of the same $\chi_e$ or $\chi_\gamma$. The LCFA is accurate when the formation length, a fraction of order $1/a_0$ of the laser wavelength, is short compared with the scale on which the field varies, i.e.\ for $a_0\gg1$, and when the field invariants are small compared with $\chi_e^2E_S^2$ or $\chi_\gamma^2E_S^2$, which holds for ultrarelativistic particles. It misses the harmonic and interference structure at $a_0\lesssim1$ and overestimates the emission of the softest photons~\cite{gonoskov2022,fedotov2023}. The emitted particles move along the direction of their parent, to within an angle of order $1/\gamma$. The loop expansion in $\alpha$ is expected to break down for $\alpha\chi_e^{2/3}\gtrsim1$ or $\alpha\chi_\gamma^{2/3}\gtrsim1$ (the Ritus--Narozhny conjecture)~\cite{fedotov2023}, far beyond the parameters considered here.

\subsection{T-BMT precession and the field-dependent anomalous moment}
\label{sec:tbmt-phys}
Between QED events, the rest-frame spin of a lepton with anomalous magnetic moment $a=(g-2)/2$ precesses according to the Thomas--Bargmann--Michel--Telegdi (T-BMT) equation~\cite{thomas1927,bargmann1959,jackson1999},
\begin{equation}
  \frac{d\vs}{dt} = \vOmega\times\vs, \qquad
  \vOmega = -\frac{q}{m}\left[\left(a+\frac{1}{\gamma}\right)\vB
    - \frac{a\gamma}{\gamma+1}(\vbeta\cdot\vB)\,\vbeta
    - \left(a+\frac{1}{\gamma+1}\right)\frac{\vbeta\times\vE}{c}\right],
  \label{eq:tbmt}
\end{equation}
where $\mathbf s$ is measured in the particle's rest frame, $\mathbf E$ and $\mathbf B$ in the laboratory frame, and $\boldsymbol\beta=\mathbf v/c$. The equation is linear in $\mathbf s$, so it applies equally to the mean spin of a mixed state, $|\mathbf s|<1$. It treats the spin semi-classically and the orbit classically: the spin does not act back on the orbit (the Stern--Gerlach force is neglected), and Eq.~\eqref{eq:tbmt} contains no radiation reaction.

Radiation reaction enters through the stochastic NCS events instead. Each emission recoils the lepton and can change its spin, and the spin also evolves between emissions (Secs.~\ref{sec:nlcs-nbw-phys} and~\ref{sec:no-transition-phys}); this is the quantum counterpart of radiation reaction on the spin. A semi-classical treatment of radiation reaction acting on the spin, as in the kinetic theory of Seipt and Thomas~\cite{seipt2023}, is not implemented.

Without QED, $a$ is the constant free-particle moment of each species, for electrons and positrons $a=\alpha/2\pi+O(\alpha^2)\approx1.16\times10^{-3}$, Schwinger's one-loop result~\cite{peskin1995}. When the spin-resolved QED processes are included, the one-loop self-energy of the lepton in the background field must be treated consistently. Its imaginary part gives the emission rate and, by unitarity, the no-emission evolution of Sec.~\ref{sec:no-transition-phys}; its real part changes the magnetic moment, which then depends on the field through $\chi_e$~\cite{ritus1970,meuren2011,ilderton2020,seipt2023}. In a locally constant crossed field
\begin{equation}
 a(\chi_e)=\frac{\alpha}{\chi_e}\int_0^1 d\lambda\,\lambda\,\frac{\operatorname{Gi}(z)}{\sqrt z},\qquad z=\left[\frac{\lambda}{\chi_e(1-\lambda)}\right]^{2/3},
 \label{eq:amm-chi}
\end{equation}
where $\operatorname{Gi}$ is the Scorer function. The moment tends to $\alpha/2\pi$ as $\chi_e\to0$, falls to $0.487\,\alpha/2\pi$ at $\chi_e=1$, and decreases as $\chi_e^{-2/3}$ at large $\chi_e$. Since $a(\chi_e)$ and the emission rates are of the same order in $\alpha$, the field-dependent moment should be used whenever spin-dependent emission is included~\cite{qian2025}.

\subsection{Nonlinear Compton scattering and nonlinear Breit--Wheeler pair production}
\label{sec:nlcs-nbw-phys}
\FeynNLCS \quad \FeynNBW

NCS and NBW are both 1-to-2 processes in the background field~\cite{ritus1970,dipiazza2012,gonoskov2022}. For the NCS process, let us denote the initial lepton spin as $\mathbf{s}_i$, the final lepton spin $\mathbf{s}_f$, and the emitted photon polarisation $\boldsymbol{\xi}$. For the NBW process, denote the photon polarisation $\boldsymbol{\xi}$ and the final electron (positron) spin $\mathbf{s}_- (\mathbf{s}_+)$. 

The joint probability depends on the three spin and polarisation vectors, the quantum nonlinearity parameter $\chi_e$ or $\chi_\gamma$, and an energy fraction ($\lambda$ for NCS, $x_-$ for NBW).

Summed over the final spins and the photon polarisation, and averaged over the initial ones, the rates are~\cite{ridgers2014,seiptking2020}
\begin{equation}
\begin{split}
 \frac{dW_{\rm C}}{d\lambda\,dt}&=\frac{\alpha m^2c^4}{\sqrt3\pi\hbar E_{\ell,i}}\Bigl[\Bigl(1-\lambda+\frac{1}{1-\lambda}\Bigr)K_{2/3}(z_{\rm C})-\int_{z_{\rm C}}^\infty K_{1/3}(t)\,dt\Bigr],\qquad z_{\rm C}=\frac{2\lambda}{3\chi_e(1-\lambda)},\\
 \frac{dW_{\rm B}}{dx_-\,dt}&=\frac{\alpha m^2c^4}{\sqrt3\pi\hbar E_\gamma}\Bigl[\Bigl(\frac{x_-}{x_+}+\frac{x_+}{x_-}\Bigr)K_{2/3}(z_{\rm B})+\int_{z_{\rm B}}^\infty K_{1/3}(t)\,dt\Bigr],\qquad z_{\rm B}=\frac{2}{3\chi_\gamma x_-x_+},
\end{split}
\label{eq:nlcs-nbw-unpolarised}
\end{equation}
with $\lambda=E_\gamma/E_{\ell,i}$ and $x_\mp=E_\mp/E_\gamma$.

Three spin- and polarisation-related effects will change how NCS and NBW behave. First, the NCS rate depends on the initial spin through its projection on $\hat\beta$, the direction of the magnetic field in the lepton's rest frame: $W_{\rm C}=\overline W_{\rm C}[1+A_{\rm C}(\chi_e)\,q_s\mathbf s_i\cdot\hat\beta]$, with $q_s$ the charge sign. Together with the spin flips at emission and the no-emission evolution of Sec.~\ref{sec:no-transition-phys}, this polarises leptons along the rest-frame magnetic field, as in the Sokolov--Ternov effect: electrons antiparallel to it and positrons parallel, with an equilibrium degree of $8/(5\sqrt3)\simeq92\%$ at $\chi_e\ll1$ that decreases at larger $\chi_e$~\cite{sokolov1964,baier1970,delsorbo2017,seipt2018}. Second, photons emitted by unpolarised leptons are linearly polarised along $\hat\varepsilon$, with a degree of linear polarisation of $75\%$ in the classical limit, and longitudinally polarised leptons emit circularly polarised photons, with a helicity transfer that approaches unity as $\lambda\to1$~\cite{li2020gamma}. Third, the NBW rate depends on the linear polarisation of the photon, so photons polarised along $\hat E$ and $\hat B$ decay at different rates~\cite{kingelkinaruhl2013}; the pairs are polarised along $\pm\hat\beta$ even when the photon is unpolarised, and circularly polarised photons transfer helicity to the pair~\cite{li2020positron,chen2022}.

In EPOCH's convention, the joint probabilities are linear in each spin and polarisation vector~\cite{seiptking2020,torgrimsson2021,chen2022}. Expanded in the photon Stokes vector, they are
\begin{align}
 \mathcal P_C(\mathbf s_i,\mathbf s_f,\boldsymbol\xi) &=F_0(\mathbf s_i,\mathbf s_f)+\boldsymbol\xi\cdot\mathbf F(\mathbf s_i,\mathbf s_f),\\
 \mathcal P_B(\boldsymbol\xi,\mathbf s_-,\mathbf s_+)&=G_0(\mathbf s_-,\mathbf s_+)+\boldsymbol\xi\cdot\mathbf G(\mathbf s_-,\mathbf s_+),
\end{align}
with $\mathbf F=(F_1,F_2,F_3)$ and $\mathbf G=(G_1,G_2,G_3)$. The terms independent of $\boldsymbol\xi$ have the form
\begin{align}
 F_0(\mathbf s_i,\mathbf s_f)&=w(\mathbf s_i)+\mathbf s_f\cdot\mathbf g(\mathbf s_i), \label{eq:nlcs-f0}\\
 G_0(\mathbf s_-,\mathbf s_+)&=w_0(\mathbf 0)+\mathbf s_-\cdot\mathbf j_-(\mathbf 0)+\mathbf s_+\cdot\mathbf j_+(\mathbf 0)+\mathbf s_+\cdot\mathsf M(\mathbf 0)\,\mathbf s_-. \label{eq:nbw-g0}
\end{align}
Here $w$ and $\mathbf g$ depend on the initial spin but not on the final one. The coefficients $w_0(\boldsymbol\xi)$, $\mathbf j_\mp(\boldsymbol\xi)$, and $\mathsf M(\boldsymbol\xi)$ depend on the photon polarisation but not on the pair spins, and $G_0$ contains their values for an unpolarised photon, $\boldsymbol\xi=\mathbf 0$. Each $G_k$ ($k=1,2,3$) has the same dependence on the pair spins, so for a polarised photon $G_0+\boldsymbol\xi\cdot\mathbf G$ has the form of Eq.~\eqref{eq:nbw-g0} with the coefficients evaluated at $\boldsymbol\xi$. The photon is outgoing in NCS and incoming in NBW, so $\boldsymbol\xi$ describes a final state in $\mathcal P_C$ and the initial state in $\mathcal P_B$. All coefficients also depend on $\chi_e$ or $\chi_\gamma$ and on the energy fraction. The resolved rates are Eq.~\eqref{eq:nlcs-nbw-unpolarised} with the square brackets replaced by $K_{2/3}(z)\,\mathcal P_C$ or $K_{2/3}(z)\,\mathcal P_B$, written so that the final-state spin and Stokes vectors select the final state. Setting them to zero sums over final states, which for an unpolarised incoming particle recovers the brackets; a definite pure final state carries a factor $1/4$ (Appendix~\ref{app:sfqed}).

The complete LCFA coefficients in EPOCH's spin and Stokes conventions are listed in Appendix~\ref{app:sfqed}. The rates agree with published calculations~\cite{torgrimsson2021,chen2022,seiptking2020}.

\subsection{Linear Breit--Wheeler pair production} \label{sec:LBW-phys}
\FeynLBWOne\quad\FeynLBWTwo

LBW is the QED process in which two on-shell photons collide and produce an electron--positron pair~\cite{breitwheeler1934}. Zhao \emph{et al.} gave its full differential cross section with both photon polarisations and both pair spins resolved, with the coefficients in the Supplemental Material of Ref.~\cite{zhao2022} and in Appendix~B of Ref.~\cite{zhao2023}, and its angle-dependent pair production and helicity transfer~\cite{zhao2023}.

The process depends on the invariant $s=2E_iE_j(1-\cos\psi_{ij})$ of two photons with energies $E_{i,j}$ colliding at an angle $\psi_{ij}$. In the centre-of-momentum frame each photon has energy $C_{\rm LBW}mc^2$, with $C_{\rm LBW}=\sqrt s/(2mc^2)$, and each lepton moves with speed $\beta c$, $\beta=\sqrt{1-C_{\rm LBW}^{-2}}$; the threshold is $C_{\rm LBW}=1$. Summed over the pair spins and integrated over the pair angles, the cross-section depends on the photon polarisations as
\begin{equation}
 \sigma=\sigma_0+\sigma_L(\xi_{i1}\xi_{j1}-\xi_{i3}\xi_{j3})+\sigma_C\,\xi_{i2}\xi_{j2},
 \label{eq:lbw-total}
\end{equation}
where, with $\Theta=\operatorname{atanh}\beta$ and $r_e=e^2/(4\pi\varepsilon_0mc^2)=\alpha\hbar/(mc)$ the classical electron radius, the coefficients obtained by integrating the angular kernel below are
\begin{equation}
 \begin{split}
 \sigma_0&=\frac{\pi r_e^2}{2C_{\rm LBW}^2}
  [2(3-\beta^4)\Theta-2\beta(2-\beta^2)],\\
 \sigma_L&=-\frac{\pi r_e^2}{2C_{\rm LBW}^4}
  (\beta+\Theta/C_{\rm LBW}^2),\\
 \sigma_C&=\frac{\pi r_e^2}{C_{\rm LBW}^2}(3\beta-2\Theta).
 \end{split}
 \label{eq:lbw-cross-section-coefficients}
\end{equation}
Here $\sigma_0$ is Breit and Wheeler's unpolarised cross-section~\cite{breitwheeler1934}. Since $\sigma_L<0$, photons with parallel linear polarisations convert less often than perpendicular ones, and not at all at threshold. The Stokes vectors in $\mathcal K$ below refer to axes tied to the scattering plane, so linear polarisation also modulates the azimuth of the pair about the collision axis: a $\cos2\varphi$ term appears only for parallel polarisations, and a $\cos4\varphi$ term, of opposite sign, for both parallel and perpendicular ones (Appendix~\ref{app:lbw-kernels})~\cite{zhao2023}.

The differential LBW cross section is listed in Appendix~\ref{app:lbw-kernels}. Suppose the two incoming photons $i$ and $j$ have polarisation Stokes vectors $\boldsymbol{\xi}_i$ and $\boldsymbol{\xi}_j$ and the outgoing leptons have spins $\mathbf s_-$ and $\mathbf s_+$. Then
\begin{align}
\frac{d\sigma(\mathbf s_-,\mathbf s_+,\boldsymbol\xi_i,\boldsymbol\xi_j)}{d\Omega}&=\frac{r_e^2\beta}{8C_{\rm LBW}^2}\,b(\mathbf s_-,\mathbf s_+,\boldsymbol\xi_i,\boldsymbol\xi_j), \label{eq:LBW-diff-x-sec}\\
b(\mathbf s_-,\mathbf s_+,\boldsymbol\xi_i,\boldsymbol\xi_j)&=\tfrac14\bigl[\mathcal K(\boldsymbol\xi_i,\boldsymbol\xi_j)+\mathbf g_-(\boldsymbol\xi_i,\boldsymbol\xi_j)\cdot\mathbf s_-+\mathbf g_+(\boldsymbol\xi_i,\boldsymbol\xi_j)\cdot\mathbf s_++\mathbf s_-^{\rm T}\mathsf C(\boldsymbol\xi_i,\boldsymbol\xi_j)\,\mathbf s_+\bigr], \\
\mathcal K(\boldsymbol\xi_i,\boldsymbol\xi_j)&= K_{00} + K_{10}(\xi_{i1}+\xi_{j1}) + K_{11}\xi_{i1}\xi_{j1} + K_{33}\xi_{i3}\xi_{j3} +K_{22} \xi_{i2} \xi_{j2}. \label{eq:LBW-K-kernels}
\end{align}
See Refs.~\cite{zhao2022,zhao2023,songsheng2025} for the same cross section in other bases.

Here $b$ is the spin- and polarisation-resolved kernel and $\mathcal K$ the spin-summed, polarisation-resolved one: summing $b$ over two opposite spin states of each lepton gives $\mathcal K$, so the spin-summed cross-section is $d\sigma(\boldsymbol\xi_i,\boldsymbol\xi_j)/d\Omega=r_e^2\beta\,\mathcal K(\boldsymbol\xi_i,\boldsymbol\xi_j)/(8C_{\rm LBW}^2)$. The five coefficients $K_{00},\dots,K_{22}$ depend on the pair angles but not on the photon polarisations, whereas $\mathbf g_\mp$ and $\mathsf C$ depend on both. Appendix~\ref{app:lbw-kernels} lists the five $K$ coefficients, both one-lepton mean-spin numerators, and all nine entries of $\mathsf C$. We derived them from the tree-level amplitudes. After convention conversion, the spin-summed and one-lepton terms agree with Zhao \emph{et al.}~\cite{zhao2023}, as do two entries of $\mathsf C$; Appendix~\ref{app:lbw-kernels} discusses the other seven.

\subsection{Bethe--Heitler processes} \label{sec:BH-processes-phys}

BH pair production and bremsstrahlung are the Coulomb-field counterparts of NBW and NCS: a photon converts into a pair, or a lepton radiates, in the field of a nucleus rather than of a laser, and the two processes are related by crossing symmetry~\cite{betheheitler1934}. They dominate pair production and $\gamma$-ray emission in thick high-$Z$ targets~\cite{chen2009,martinez2019}, and they set the polarisation of conventional polarised positron sources~\cite{omori2006,abbott2016}. EPOCH already contains unpolarised BH pair production and bremsstrahlung, adapted from Geant4~\cite{agostinelli2003}; the bremsstrahlung implementation is described in Ref.~\cite{morris2021}. We extend them with the spin- and polarisation-resolved high-energy, small-angle results of Olsen and Maximon, which include screening and the Coulomb correction~\cite{olsenmaximon1959}. For pair production these results are used integrated over the lepton directions, apart from the azimuthal modulation by linear polarisation; for bremsstrahlung the photon energy and angle are kept and the final electron direction is integrated out. The fully differential Born kernel with all spins can be written down (Appendix~\ref{app:bh-kernel}), but a screened, fully differential form suitable for event-by-event sampling is not available, so correlations between spins and angles are omitted.

Two further correlations are not carried by the stored states: the transverse spin correlation of the pair (Sec.~\ref{sec:bethe-heitler-phys}) and, in bremsstrahlung, the correlation between the final electron spin and the photon polarisation (Sec.~\ref{sec:bh-brem-phys}). The modification of both processes by a strong laser field, in which the Coulomb and laser fields act together, is discussed at the end of Sec.~\ref{sec:bethe-heitler-phys} and is outside the model.

\subsubsection{Bethe--Heitler pair production}
\label{sec:bethe-heitler-phys}
Bethe--Heitler (BH) conversion on a nucleus is
\begin{equation}
 \gamma(k,\boldsymbol\xi)+Z(P)
 \longrightarrow e^-(p_-,\mathbf s_-)+e^+(p_+,\mathbf s_+)+Z(P').
\end{equation}
The nucleus takes recoil momentum, allowing a single real photon to produce a pair; for a heavy stationary nucleus the photon energy must exceed approximately $2mc^2$. In the leading Born description, the photon and the exchanged Coulomb field can attach to the lepton line in either order, as in the two diagrams below. Their amplitudes must be added before squaring. The nuclear charge gives the familiar $Z^2$ scaling of the unscreened Born cross section, while screening, Coulomb corrections, and finite recoil affect the differential spectrum and its range of validity~\cite{betheheitler1934,olsenmaximon1959}.

\FeynBHOne \quad \FeynBHTwo

At fixed pair momenta the two diagrams define a spin- and polarisation-resolved amplitude $M_{s_-s_+,\lambda}(p_-,p_+)$. Contracting its photon indices with the incident density matrix gives the unnormalised joint spin state
\begin{equation}
 \widetilde\rho_{-+}(p_-,p_+)
 =M(p_-,p_+)\,\rho_\gamma\,M(p_-,p_+)^\dagger.
 \label{eq:bh-joint-spin}
\end{equation}
The phase-space and target-recoil factors turn its trace into the differential cross section. Linear photon polarisation produces an azimuthal modulation of the pair plane; circular polarisation transfers helicity to the leptons~\cite{olsenmaximon1959,grosbernard2017}. These are different marginals of the same joint kernel, and two mean lepton spins do not determine its spin--spin correlations.

\paragraph*{Factorisation.}
For an unpolarised, isotropic target the total rate and the pair energy spectrum do not depend on the photon Stokes vector. With the lepton spins summed and the directions integrated out, the only preferred direction is $\hat n$. The linear components $\xi_1,\xi_3$ change under rotations about $\hat n$ and must integrate out, and a $\xi_2$ term would need a parity-odd quantity. The rate $\sigma(E_\gamma,Z)$ and the energy split $d\sigma/dx_-(E_\gamma,Z)$, with $x_\mp=E_\mp/E_\gamma$ and $x_-+x_+=1$, are therefore independent of $\boldsymbol\xi$. An event can be generated in stages: the rate, then the split, then the spins $\rho(\mathbf s_-,\mathbf s_+\mid x_-,\boldsymbol\xi)$ and the angles conditional on $x_-$ and $\boldsymbol\xi$. In the model below the conditional spins and the azimuth are drawn independently of each other, which neglects their correlation.

\paragraph*{Angle-integrated spin kernel.}
In the high-energy, small-angle limit ($E_\gamma,E_\pm\gg mc^2$), Olsen and Maximon give the cross section integrated over both lepton directions, with both spins and the full photon polarisation kept, and with screening and the Coulomb correction~\cite{olsenmaximon1959} (Appendix~\ref{app:bh-om}). With their screening functions $\psi_{1,2}$, the spin-summed part is the familiar spectrum
\begin{equation}
 \frac{d\sigma}{dx_-}\propto d(x_-)=(x_-^2+x_+^2)\psi_1+\tfrac23x_-x_+\psi_2 .
 \label{eq:bh-spectrum}
\end{equation}
Its longitudinal part gives the electron and positron helicities and their correlation, with each spin measured along the photon direction:
\begin{equation}
 \begin{split}
 P_-&=\xi_2\,\frac{x_-\psi_1-x_+\psi_d}{d},\qquad
 P_+=\xi_2\,\frac{x_+\psi_1-x_-\psi_d}{d},\\
 C_{zz}&=\langle h_-h_+\rangle
 =\frac{\tfrac23x_-x_+\psi_2-(x_-^2+x_+^2)\psi_d}{d},\qquad
 \psi_d=\psi_1-\tfrac23\psi_2 .
 \end{split}
 \label{eq:bh-longitudinal}
\end{equation}
Here $\xi_2$ is EPOCH's circular Stokes component, and $P_+$ is the positron's physical helicity. Without screening ($\psi_1=\psi_2$), Eq.~\eqref{eq:bh-longitudinal} reduces to the familiar leading result~\cite{olsenmaximon1959,mullermuller2011}
\begin{equation}
 \mathbf s_\pm\cdot\hat{\mathbf p}_\pm
 \simeq\xi_2\,\frac{4x_\pm-1}{4x_\pm^2-4x_\pm+3},\qquad
 x_\pm=\frac{E_\pm}{E_\gamma},
 \label{eq:bh-helicity-transfer}
\end{equation}
and $C_{zz}=(4x_-x_+-1)/(3-4x_-x_+)$, where the energies are total energies in the nuclear rest frame. Complete screening changes $P_\pm$ by up to about $0.03$ ($0.027$ for aluminium, $0.034$ for tungsten) and $C_{zz}$ by up to $0.036$. $C_{zz}$ does not depend on the photon polarisation, so even unpolarised photons produce anticorrelated helicities, with $C_{zz}\to-1/3$ when one lepton takes almost all of the energy.

The same kernel also contains a transverse correlation $\mathbf s_{-\perp}\cdot\mathbf s_{+\perp}$, of up to about $0.5$ at $x_-=1/2$, and the only term through which linear polarisation reaches the spins. For circularly polarised photons the partial transpose of the pair density matrix is negative at every $x_-$, so the pair is entangled~\cite{peres1996}. An entangled state is not a mixture of product states, so no assignment of two separate spin vectors, even averaged over many events, can reproduce it. Equation~\eqref{eq:bh-longitudinal} is the part that two stored spins can carry, as single-lepton means and as the correlation along the sampled axis.

\paragraph*{Pair azimuth.}
Linear polarisation acts on the angular distribution instead. Summing Olsen and Maximon's one-lepton cross section over spins and integrating over the lepton's polar angle gives each lepton's azimuth $\varphi$ about $\hat n$, measured from the stored reference axis $r_1$ towards $r_2$ of Eq.~\eqref{eq:photon-reference-axes}:
\begin{equation}
 p(\varphi)=\frac{1+A\,(\xi_1\cos2\varphi-\xi_3\sin2\varphi)}{2\pi},\qquad
 A=\frac{\tfrac23x_-x_+(\psi_2-6)}{d(x_-)} ,
 \label{eq:bh-azimuth}
\end{equation}
with stored Stokes components (Appendix~\ref{app:bh-om}). The leptons favour the plane of the photon's electric vector. $A$ is symmetric in $x_-\leftrightarrow x_+$, tends to $1/4$ at $x_-=1/2$ in the leading-logarithm limit, and is about $0.13$ at $x_-=1/2$ for gold with complete screening. Correlations between spin and azimuth are beyond this angle-integrated description.

Equations~\eqref{eq:bh-longitudinal}--\eqref{eq:bh-azimuth} are high-energy, angle-integrated results. Ordinary BH depends on target density and charge, photon energy, and screening, and has no $\chi_\gamma$ dependence. A strong field modifies it only if it deflects the pair appreciably within the formation length $l_f\simeq2\hbar E_\gamma x_-x_+/(m^2c^3)$. Comparing the field's transverse momentum over $l_f$ with $mc$ gives the order-of-magnitude condition $\chi_\gamma x_-x_+\gtrsim1$, the same regime in which NBW is important. There the Coulomb and laser fields act together, and the process is not BH plus NBW; Di Piazza and Milstein find that the laser field already raises the total BH cross section by about $10\%$ at $\chi_\gamma=0.25$ and lowers it by about $40\%$ at $\chi_\gamma=1$~\cite{dipiazzamilstein2012}. Laser-assisted (nonlinear) BH, in which the pair also exchanges energy with the laser field, is likewise a distinct process~\cite{mullermuller2011}.

\subsubsection{Bethe--Heitler bremsstrahlung}
\label{sec:bh-brem-phys}
The crossed process of BH pair production is nuclear bremsstrahlung,
\begin{equation}
 e^-(p_i,\mathbf s_i)+Z(P)
 \longrightarrow e^-(p_f,\mathbf s_f)+\gamma(k,\boldsymbol\xi)+Z(P').
\end{equation}
As for pair production, the photon can be emitted before or after the Coulomb exchange, and the two amplitudes are added before squaring:

\FeynBremOne \quad \FeynBremTwo

Here the incoming electron spin is given, while the final spin and the photon polarisation are outputs. Olsen and Maximon give the high-energy, small-angle cross section with the incoming and outgoing electron spins and the photon polarisation all kept, including screening and the Coulomb correction~\cite{olsenmaximon1959}. We use this result with the final electron's direction integrated out. Write $y=E_\gamma/E_i$ and $r=1-y$ for the photon energy fraction and its complement, and $u=|\mathbf p_i\times\hat n|/(mc)$ for the photon's transverse momentum relative to the incident electron, so that the emission angle is $\theta\simeq u/\gamma_i$. With $\varpi=1/(1+u^2)$ (Olsen and Maximon's $\xi$, renamed here to avoid confusion with the Stokes vector), the spin- and polarisation-summed cross section is
\begin{equation}
 d\sigma=2Z^2\alpha r_e^2\,D\,\frac{dy}{y}\,d\varpi,\qquad
 D=(1+r^2)(3+2\Gamma)-2r\bigl(1+4u^2\varpi^2\Gamma\bigr),
 \label{eq:brem-cross-section}
\end{equation}
where $r_e$ is the classical electron radius and $\Gamma(\gamma_i,y,\varpi,Z)$ is the screening function of Appendix~\ref{app:bh-brem-kernel}. Since $d\varpi=\varpi^2\,d(u^2)$ in magnitude, the angular measure is $u\,du/(1+u^2)^2$, the familiar emission cone of opening angle $1/\gamma_i$. Integrated over all angles at complete screening, Eq.~\eqref{eq:brem-cross-section} reproduces Tsai's nuclear bremsstrahlung spectrum~\cite{tsai1974},
\begin{equation}
 \frac{d\sigma}{dy}=\frac{4Z^2\alpha r_e^2}{y}
 \Bigl\{\bigl[\tfrac43(1-y)+y^2\bigr]
 \bigl[\ln(184.15Z^{-1/3})-f(Z)\bigr]+\tfrac19(1-y)\Bigr\},
 \label{eq:brem-tsai}
\end{equation}
to within $0.02$--$1.5\,\%$ for gold; the residual comes from the different screening models.

For an unpolarised, isotropic target, the inclusive rate and the $(y,u)$ distribution, integrated over the photon azimuth and summed over the final states, do not depend on the incoming spin. The only remaining direction is $\hat{\mathbf p}_i$, and a term proportional to $\mathbf s_i\cdot\hat{\mathbf p}_i$ is forbidden by parity. The same symmetry applies to the forward amplitude, so an electron that does not radiate keeps its spin as far as bremsstrahlung is concerned, as for the photon in BH conversion (Sec.~\ref{sec:no-transition-phys}). At a fixed photon direction, parity also allows a term proportional to $\mathbf s_i\cdot(\hat{\mathbf p}_i\times\hat n)$, which would make the photon azimuth depend on the transverse spin. It averages to zero over the azimuth, so it changes neither of these results. It is absent from the Olsen--Maximon kernel used here, and we neglect it. An event can therefore be sampled in stages: first the rate, then the photon energy and polar angle from Eq.~\eqref{eq:brem-cross-section} with a uniform azimuth, and then the final spin and photon polarisation conditioned on them.

\paragraph*{Conditional spin and Stokes states.}
At fixed $(y,u)$, define the event axes
\begin{equation}
 \mathbf a_1=\frac{\hat{\mathbf p}_i-(\hat{\mathbf p}_i\cdot\hat n)\hat n}
 {|\hat{\mathbf p}_i-(\hat{\mathbf p}_i\cdot\hat n)\hat n|},
 \qquad
 \mathbf a_2=\hat n\times\mathbf a_1,
 \label{eq:brem-event-axes}
\end{equation}
so that $\mathbf a_1$ lies in the emission plane spanned by $\mathbf p_i$ and $\mathbf k$. Let $(s_{ix},s_{iy},s_{iz})$ be the incoming spin's components on $(\mathbf a_1,\mathbf a_2,\hat n)$. Tracing Olsen and Maximon's Eq.~(5.7) over the unobserved final electron direction, and summing over the final spin (for the photon) or the photon polarisation (for the electron), gives the mean (marginal) photon Stokes vector on the axes $(\mathbf a_1,\mathbf a_2)$ and the mean final spin,
\begin{equation}
 \begin{split}
 \xi_1&=-D_b,\qquad \xi_2=T_b\,s_{ix}+L_b\,s_{iz},\qquad \xi_3=0,\\
 \mathbf s_f&=(M_bs_{ix}+E_bs_{iz})\,\mathbf a_1+M_bs_{iy}\,\mathbf a_2
 +\bigl[F_bs_{ix}+(M_b+P_b)s_{iz}\bigr]\hat n.
 \end{split}
 \label{eq:brem-transfer}
\end{equation}
The seven coefficients, each divided by $D$, are listed in Appendix~\ref{app:bh-brem-kernel}.

Equation~\eqref{eq:brem-transfer} has three notable consequences. First, even an unpolarised electron emits linearly polarised photons. Since $D_b\geq0$ wherever $\Gamma\geq0$, the photon's electric vector lies preferentially along $\mathbf a_2$, normal to the emission plane. This plane turns with the photon azimuth, so the polarisation averages out for an axially symmetric beam but appears in angle-resolved observables.

Second, longitudinal electron spin is transferred to circular photon polarisation through $L_b$, and $L_b\to1$ as $y\to1$: the hardest photons carry the full helicity. Integrated over angles in the leading-logarithm limit, the transfer is $\xi_2/s_{iz}=y(4-y)/(4-4y+3y^2)$~\cite[Eq.~(8.11)]{olsenmaximon1959}. This mechanism has been used to produce polarised positrons from a polarised electron beam~\cite{abbott2016}. Transverse spin in the emission plane also contributes, through $T_b\propto(2\varpi-1)$, which changes sign at $u=1$.

Third, the emitting electron keeps its spin in the soft limit, since $M_b\to1$ and $E_b,F_b,P_b\to0$ as $y\to0$. For harder photons it is partially depolarised and its spin is rotated.

The vectors in Eq.~\eqref{eq:brem-transfer} are mean one-particle states, whose lengths can be below unity. They do not describe the correlation between the final electron spin and the photon polarisation.

The model is a high-energy, small-angle result for the nuclear Coulomb field. It does not include bremsstrahlung on atomic electrons, medium effects, or nuclear recoil energy. A strong field modifies the process when it deflects the electron appreciably within the formation length, by the same argument as for pair production; that regime is not covered here.

\subsection{Quantum no-event evolution} \label{sec:no-transition-phys}

Between QED events, the incoming spin or polarisation state can change in two ways. A state with a larger event rate is depleted faster among the survivors, while the real part of its forward-scattering amplitude produces coherent evolution. In strong-field QED the relevant forward correction is the lepton self-energy or the photon polarisation operator. For the photon, its real part gives vacuum birefringence and its absorptive part is connected to nonlinear Breit--Wheeler (NBW) conversion by the optical theorem (Appendix~\ref{app:optical-theorem})~\cite{dinu2014,torgrimsson2021}. We use a density matrix~\cite{seipt2018} to describe both effects and to organise their contributions by channel. The phrase \emph{no event} means that no real final-state particles have been produced. For collisions involving two incoming particles, the survivor state generally belongs to their joint spin or polarisation space, rather than to either particle alone.

This is the quantum-jump description of conditional propagation \cite{dalibard1992,qian2025,torgrimsson2021}. We use the incoming particle's density matrix $\rho$ (normalised to unit trace) and denote its unnormalised survivor state by $\widetilde\rho$. For each possible process $a$, let $J_a(\Phi)$ be a transition operator into a specified final state. The integration below includes the sum over unobserved final spins and polarisations, phase space, and the appropriate flux factor. Its total-rate operator is
\begin{equation}
 \Gamma_a=\int d\Phi\,J_a(\Phi)^\dagger J_a(\Phi),\qquad
 \Gamma=\sum_a\Gamma_a.
 \label{eq:no-transition-rate-operator}
\end{equation}
The no-event evolution, including coherent propagation, is
\begin{equation}
 \frac{d\widetilde\rho}{dt}
 =-\frac{i}{\hbar}[H_{\rm coh},\widetilde\rho]
  -\frac12\{\Gamma,\widetilde\rho\},\qquad
 P_{\rm surv}=\operatorname{tr}\widetilde\rho,\qquad
 \rho_{\rm surv}=\frac{\widetilde\rho}{P_{\rm surv}}.
 \label{eq:no-transition-master}
\end{equation}
The anticommutator describes selective loss; the commutator describes coherent motion. In EPOCH, $H_{\rm coh}$ describes T--BMT precession for leptons and vacuum birefringence in the grid fields for photons. The coherent term has no transition operator $J_a$, because it produces no real final state. Its commutator is traceless, so it does not itself reduce $P_{\rm surv}$, although rotating the state can change its later event rate. Equation~\eqref{eq:no-transition-master} holds whether or not $H_{\rm coh}$ and $\Gamma$ commute. If they are constant over a time step and commute, their effects can be applied separately in either order; if they do not commute, doing so introduces a splitting error.

For a lepton or photon, write $\rho=(I+\mathbf u\cdot\boldsymbol\sigma)/2$, where $\mathbf u$ is respectively the physical spin $\mathbf s$ or the local Stokes vector $\boldsymbol\xi$. The matrices $\boldsymbol\sigma$ are chosen so that $\mathbf u=\operatorname{tr}(\rho\boldsymbol\sigma)$ gives EPOCH's components in order. For leptons they are the usual Pauli matrices, $\boldsymbol\sigma=(\sigma_x,\sigma_y,\sigma_z)$, on the laboratory Cartesian axes. For photons we use amplitudes on the local axes $(e_1,e_2=e_1\times\hat n)$ of Sec.~\ref{sec:conventions}, with time dependence $e^{-i\omega t}$. Linear polarisation along $e_1$, positive helicity, $(e_1-ie_2)/\sqrt2$, and linear polarisation along $(e_1+e_2)/\sqrt2$ are then the eigenstates of $\sigma_z$, $-\sigma_y$, and $\sigma_x$ with eigenvalue $+1$. Since these states have $\xi_1=1$, $\xi_2=1$, and $\xi_3=1$, respectively, we take $\boldsymbol\sigma=(\sigma_z,-\sigma_y,\sigma_x)$ for photons. The minus sign arises because $(e_1,e_2,\hat n)$ is left-handed. With it, the three matrices satisfy the usual Pauli commutation relations, so the cross product in Eq.~\eqref{eq:no-transition-bloch} has its usual sign in the components $(\xi_1,\xi_2,\xi_3)$. Every Hermitian two-state rate operator has the form $\Gamma=\overline W I+\mathbf g\cdot\boldsymbol\sigma$, and hence $W(\mathbf u)=\overline W+\mathbf g\cdot\mathbf u$. Write $H_{\rm coh}=h_0I+(\hbar/2)\boldsymbol\Omega\cdot
\boldsymbol\sigma$. Equation~(\ref{eq:no-transition-master}) gives
the normalised evolution law
\begin{equation}
 \left.\frac{d\mathbf u}{dt}\right|_{\rm no\ event}
 =\boldsymbol\Omega\times\mathbf u
  -\mathbf g+(\mathbf g\cdot\mathbf u)\mathbf u.
 \label{eq:no-transition-bloch}
\end{equation}
For the absorptive part alone, with constant $\mathbf g$ over a step, put $\kappa=|\mathbf g|\Delta t$, $\widehat{\mathbf g}=\mathbf g/|\mathbf g|$, $u_\parallel=\mathbf u\cdot\widehat{\mathbf g}$, $\mathbf u_\perp=\mathbf u-u_\parallel\widehat{\mathbf g}$, and $T=\tanh\kappa$. The finite-step solution is
\begin{equation}
 \begin{split}
 P_{\rm surv}&=e^{-\overline W\Delta t}
  (\cosh\kappa-u_\parallel\sinh\kappa),\\
 u_\parallel'&=\frac{u_\parallel-T}{1-Tu_\parallel},\qquad
 \mathbf u_\perp'=\frac{\operatorname{sech}\kappa}
 {1-Tu_\parallel}\mathbf u_\perp.
 \end{split}
 \label{eq:no-transition-filter}
\end{equation}
For $\mathbf g=0$ and $H_{\rm coh}$ proportional to the identity, the state is unchanged and $P_{\rm surv}=e^{-\overline W\Delta t}$. Equation~\eqref{eq:no-transition-filter} is the exact solution of Eq.~\eqref{eq:no-transition-bloch} for any $\Delta t$ when $\boldsymbol\Omega=0$ and $\overline W$ and $\mathbf g$ are constant. If only their magnitudes vary, with $\widehat{\mathbf g}$ fixed, it remains exact with $\kappa=\int|\mathbf g|\,dt$ and with $\overline W\Delta t$ replaced by $\int\overline W\,dt$. If $\boldsymbol\Omega$ also stays along $\pm\widehat{\mathbf g}$, $\mathbf u_\perp$ is in addition rotated about that axis by the integrated angle. If $H_{\rm coh}$ and $\Gamma$ are constant but do not commute, they must be exponentiated together as $K=H_{\rm coh}-i\hbar\Gamma/2$ to obtain the exact evolution. If $K$ varies during the step and does not commute with itself at different times, the evolution must be time-ordered. Equation~\eqref{eq:no-transition-filter} preserves pure states and $|\mathbf u|\leq1$. The normalised survivor update of Qian \emph{et al.}~\cite{qian2025}, $\mathbf u'=[(1-\overline W\Delta t)\mathbf u-\mathbf g\Delta t]/[1-(\overline W+\mathbf g\cdot\mathbf u)\Delta t]$, agrees with it to first order in $\Delta t$, with a difference of $O(\Delta t^2)$ per step.

The following specialisations use EPOCH's spin and Stokes axes. The rates are inclusive over each channel's unobserved final states; their differential kernels are given in the corresponding appendices.

\subsubsection{Nonlinear Compton scattering}

A lepton propagating in the background field can emit a virtual photon and reabsorb it:

\FeynSelfEnergy

This loop is the lepton self-energy, and its forward amplitude contributes two parts to Eq.~\eqref{eq:no-transition-master}. By the optical theorem (Appendix~\ref{app:optical-theorem}), its imaginary (absorptive) part gives the NCS rate and hence the no-emission spin filter. Its real (dispersive) part gives a coherent spin rotation. Let $q_s=\pm1$ be the lepton charge sign and set $\mathbf n_C=q_s\hat\beta$, with $\hat\beta$ defined above. Up to a term in $H$ proportional to the identity, which does not affect the spin, the two parts for an ultrarelativistic lepton are
\begin{equation}
 H_\ell^{\rm NCS}=-\frac{a(\chi_e)\chi_e mc^2}{2\gamma}\,\mathbf n_C\cdot\boldsymbol\sigma,\qquad
 \Gamma_\ell^{\rm NCS}=\overline W_C\bigl[I+A_C(\chi_e)\,\mathbf n_C\cdot\boldsymbol\sigma\bigr].
 \label{eq:no-event-lepton-generator}
\end{equation}

\paragraph*{Absorptive part: no-emission spin filter.}
Summing over the emitted photon and final lepton gives $W_C=\overline W_C[1+A_C(\chi_e)\mathbf s\cdot\mathbf n_C]$. Here $\overline W_C=(W_\uparrow+W_\downarrow)/2$ and $A_C=(W_\uparrow-W_\downarrow)/(W_\uparrow+W_\downarrow)$, with $W_{\uparrow,\downarrow}$ the inclusive rates for spin parallel or antiparallel to $\mathbf n_C$. Thus $\mathbf g_C=\overline W_C A_C\mathbf n_C$ and
\begin{equation}
 \left.\frac{d\mathbf s}{dt}\right|_{\text{no NCS}}
 =-\overline W_C A_C
  [\mathbf n_C-(\mathbf n_C\cdot\mathbf s)\mathbf s].
 \label{eq:no-transition-nlcs}
\end{equation}
The corresponding finite-step map is Eq.~(\ref{eq:no-transition-filter}) with $\kappa=|\overline W_CA_C|\Delta t$ and the direction of $\mathbf g_C$.

\paragraph*{Real part: anomalous magnetic moment.}
The real part is the energy of the anomalous magnetic moment in the magnetic field of the lepton's rest frame~\cite{ritus1970,meuren2011,ilderton2020}. It rotates the spin with $\boldsymbol\Omega=-[a(\chi_e)\chi_e mc^2/(\hbar\gamma)]\,\mathbf n_C$, which is the part of the T-BMT equation~\eqref{eq:tbmt} proportional to $a$ for an ultrarelativistic lepton. It is therefore already included in the T-BMT precession through $a(\chi_e)$ of Eq.~\eqref{eq:amm-chi} and must not be added again. The rest of Eq.~\eqref{eq:tbmt}, with $a=0$, does not come from this loop. The two parts in Eq.~\eqref{eq:no-event-lepton-generator} share the axis $\mathbf n_C$ and commute, but the full T-BMT precession and the filter in general do not. Appendix~\ref{app:lepton-loop} combines the spin-dependent parts of Eq.~\eqref{eq:no-event-lepton-generator} into a single complex integral.

\subsubsection{Nonlinear Breit--Wheeler conversion and photon propagation (vacuum dichroism and birefringence)}

Similarly, a photon propagating in the background field can create a virtual electron--positron pair, which then recombines:

\FeynVacBiref

This loop is the photon polarisation operator, and its forward amplitude again contributes an absorptive and a real part. For a locally crossed field, let $\mu_E^2$ and $\mu_B^2$ be its complex, renormalised eigenvalues in the local $(E,B)$ basis. In physical energy units, its contribution to the no-event generator is
\begin{equation}
 \begin{split}
 H_\gamma^{\rm NBW}
 &=\frac{1}{2E_\gamma}
  \begin{pmatrix}\operatorname{Re}\mu_E^2&0\\
                  0&\operatorname{Re}\mu_B^2\end{pmatrix},\\
 \Gamma_\gamma^{\rm NBW}
 &=-\frac{1}{\hbar E_\gamma}
  \begin{pmatrix}\operatorname{Im}\mu_E^2&0\\
                  0&\operatorname{Im}\mu_B^2\end{pmatrix}
 =\begin{pmatrix}W_E&0\\0&W_B\end{pmatrix}.
 \end{split}
 \label{eq:no-event-photon-generator}
\end{equation}
The imaginary difference of the eigenvalues gives the NBW rate asymmetry, or vacuum dichroism; the real difference gives vacuum birefringence~\cite{dinu2014,aleksandrov2024}.

\paragraph*{Absorptive part: vacuum dichroism.}
The optical theorem (Appendix~\ref{app:optical-theorem}) identifies the pair-spin-summed NBW rates of the two linear eigenmodes as $W_{E,B}=-\operatorname{Im}\mu_{E,B}^2/(\hbar E_\gamma)$. With $\overline W_{\rm NBW}=(W_E+W_B)/2$ and $A_{\rm NBW}(\chi_\gamma)=(W_B-W_E)/(W_B+W_E)$, these are $W_E=\overline W_{\rm NBW}(1-A_{\rm NBW})$ and $W_B=\overline W_{\rm NBW}(1+A_{\rm NBW})$, and the rate for a general polarisation is $W_{\rm NBW}(\boldsymbol\xi)=\overline W_{\rm NBW}[1-A_{\rm NBW}(\chi_\gamma)\xi_1]$. Thus $\mathbf g_{\rm NBW}= -\overline W_{\rm NBW}A_{\rm NBW}(1,0,0)$ and the absorptive part of Eq.~\eqref{eq:no-transition-bloch} is
\begin{equation}
 \left.\frac{d\xi_1}{dt}\right|_{\text{no NBW}}
 =\overline W_{\rm NBW}A_{\rm NBW}(1-\xi_1^2),\qquad
 \left.\frac{d\xi_{2,3}}{dt}\right|_{\text{no NBW}}
 =-\overline W_{\rm NBW}A_{\rm NBW}\xi_1\xi_{2,3}.
 \label{eq:no-transition-nbw}
\end{equation}
Equivalently, with $\kappa=\overline W_{\rm NBW}A_{\rm NBW}\Delta t$ and $T=\tanh\kappa$, $\xi_1'=(\xi_1+T)/(1+T\xi_1)$ and $\xi_{2,3}'=\operatorname{sech}(\kappa)\xi_{2,3}/(1+T\xi_1)$, before converting back to the stored Stokes axes.

\paragraph*{Real part: vacuum birefringence.}
Over a short segment with fixed eigenaxes and eigenvalues, the real parts give the two modes the phases $\delta_{E,B}=-\operatorname{Re}\mu_{E,B}^2\Delta t/(2\hbar E_\gamma)$. Their common phase does not affect the Stokes vector. The relative phase $\phi=\delta_E-\delta_B$ rotates it about the $\xi_1$ axis, with $\boldsymbol\Omega=(-\phi/\Delta t,0,0)$ in Eq.~\eqref{eq:no-transition-bloch}:
\begin{equation}
 \xi_1'=\xi_1,\qquad
 \begin{pmatrix}\xi_3'\\\xi_2'\end{pmatrix}
 =\begin{pmatrix}\cos\phi&-\sin\phi\\
                  \sin\phi&\cos\phi\end{pmatrix}
  \begin{pmatrix}\xi_3\\\xi_2\end{pmatrix}.
 \label{eq:vacuum-birefringence-stokes}
\end{equation}
A photon linearly polarised along an eigenaxis stays there, whereas a $45^\circ$ linear state develops circular polarisation. Birefringence can remain appreciable when pair creation is negligible. A local crossed-field phase can miss finite frequency and pulse effects~\cite{king2023birefringence}.

\paragraph*{Both parts together.}
Since $H_\gamma^{\rm NBW}$ and $\Gamma_\gamma^{\rm NBW}$ are diagonal in the same basis, they commute. For fixed eigenaxes and rates, Eq.~\eqref{eq:no-transition-master} then acts on the photon amplitudes as
\begin{equation}
 \begin{pmatrix}a_E\\a_B\end{pmatrix}_{t+\Delta t}
 =\begin{pmatrix}
 e^{-W_E\Delta t/2+i\delta_E}&0\\
 0&e^{-W_B\Delta t/2+i\delta_B}
 \end{pmatrix}
 \begin{pmatrix}a_E\\a_B\end{pmatrix}_{t},
 \label{eq:vacuum-birefringence-jones}
\end{equation}
which gives the combined Stokes map of Eq.~\eqref{eq:vb-combined-map}. The complex crossed-field kernel is in Appendix~\ref{app:photon-loop} and the EPOCH phase convention in Appendix~\ref{app:vb-epoch-map}. EPOCH applies the absorptive term in the NBW survivor update and, optionally, the birefringence phase (Sec.~\ref{sec:VB-code}).

\subsubsection{Linear Breit--Wheeler conversion}

Two photons can scatter forward off each other through a virtual electron--positron loop:

\FeynLbLForward

One ordering of the four photons on the loop is shown; the others are added. This is forward light-by-light scattering. Cutting the diagram through its two horizontal lepton lines gives the LBW amplitude times its conjugate. The optical theorem (Appendix~\ref{app:optical-theorem}), applied to the two-photon state, relates its absorptive part to LBW, while its real part gives a coherent rotation of the polarisation. Both parts are of order $\alpha^2$, whereas the rate of real elastic photon--photon scattering is of order $\alpha^4$ and is neglected. The incoming space is the tensor product of the two photon polarisation spaces. If the partner photon $j$ has Stokes vector $\boldsymbol\xi_j$ in the collision basis of the LBW total cross-section, the effective operators for photon $i$ are, up to a term in $H$ proportional to the identity,
\begin{equation}
 \begin{split}
 H_{i|j}^{\rm LBW}&=-\frac{\hbar}{2}\mathcal F_{ij}\,
  \mathbf b_{i|j}\cdot\boldsymbol\sigma,\qquad
 \mathbf b_{i|j}=(\eta_L\xi_{j1},\,
                       \eta_C\xi_{j2},\,-\eta_L\xi_{j3}),\\
 \Gamma_{i|j}^{\rm LBW}&=\mathcal F_{ij}
  [\sigma_0 I+\mathbf a_{i|j}\cdot\boldsymbol\sigma],\qquad
 \mathbf a_{i|j}=(\sigma_L\xi_{j1},\,
                       \sigma_C\xi_{j2},\,-\sigma_L\xi_{j3}).
 \end{split}
 \label{eq:no-event-lbw-generator}
\end{equation}
Here $\mathcal F_{ij}$ is the encounter flux per photon (for a dilute partner density $n_j$, $\mathcal F_{ij}=n_jc(1-\cos\psi_{ij})$), $\sigma_0,\sigma_L,\sigma_C$ are the total cross-section coefficients of Eq.~\eqref{eq:lbw-total}, and $\eta_L,\eta_C$ are the dispersive counterparts of $\sigma_L,\sigma_C$, obtained from the real part of the same forward amplitude. The same operators hold with $i$ and $j$ exchanged, and the contributions of all partners are added. They assume independent incoming photon states; retaining correlations requires the joint two-photon density matrix in Eq.~(\ref{eq:no-transition-master}). For head-on collisions, the resulting evolution agrees with the equations of Kotkin and Serbo~\cite{kotkinserbo1997} for a high-energy photon crossing polarised laser photons, after conversion of the Stokes components.

\paragraph*{Absorptive part: dichroism.}
The absorptive part, which is the part that EPOCH includes, gives
\begin{equation}
 \left.\frac{d\boldsymbol\xi_i}{dt}\right|_{\text{no LBW}}
 =-\mathcal F_{ij}
  [\mathbf a_{i|j}-(\mathbf a_{i|j}\cdot\boldsymbol\xi_i)
   \boldsymbol\xi_i].
 \label{eq:no-transition-lbw}
\end{equation}

\paragraph*{Real part: birefringence and optical activity.}
The real part would add $\boldsymbol\Omega_{i|j}\times\boldsymbol\xi_i$ to Eq.~\eqref{eq:no-transition-lbw}, with $\boldsymbol\Omega_{i|j}=-\mathcal F_{ij}\mathbf b_{i|j}$. Linearly polarised partners thus act as a birefringent medium and circularly polarised partners as an optically active one, even below the pair threshold, where $\Gamma_{i|j}^{\rm LBW}=0$. Kotkin and Serbo give the forward amplitudes in closed form; in their notation, $\eta_{L,C}=\pi r_e^2R_{l,c}$~\cite{kotkinserbo1997}. The real part can be comparable to the absorptive part or larger: $\eta_L=-0.31\,r_e^2$ against $\sigma_L=-0.84\,r_e^2$ at $C_{\rm LBW}=1.1$, but $0.23\,r_e^2$ against $-0.12\,r_e^2$ at $C_{\rm LBW}=2$. EPOCH currently does not include this term. It can be neglected only when the phase accumulated over all partners, including those below threshold, is small. The vacuum birefringence described above is that of the electromagnetic fields on the grid, not of the photon macroparticles. If the real part of LBW is added, photons already represented by the grid fields must be left out of it to avoid double counting. The implementation is left for future work.

\subsubsection{Bethe--Heitler processes}

A photon or an electron can also scatter forward in the Coulomb field of a nucleus through a loop:

\FeynDelbruckForward \quad \FeynBremForward

The first diagram is forward Delbr\"uck scattering of a photon, and the second is the self-energy of an electron that exchanges two Coulomb photons with the nucleus. In each diagram both Coulomb photons attach to the same nucleus, whose line is not drawn. One ordering of the vertices is shown for each; the others are added. Cutting the first diagram through the two horizontal lepton lines gives BH pair production, and cutting the second through the virtual photon and the electron line below it gives bremsstrahlung (Appendix~\ref{app:optical-theorem}). As above, each loop has an absorptive and a real part, but here neither changes the polarisation or the spin, as follows.

For ordinary BH conversion on an unpolarised, isotropic target, the \emph{fully integrated} cross-section is independent of the incoming photon Stokes vector (Sec.~\ref{sec:bethe-heitler-phys}). The same symmetry applies to the whole forward amplitude. Its absorptive part, whose integral is the BH rate, and its dispersive part (Delbr\"uck forward scattering in the atomic field) are both proportional to the identity on the photon's polarisation states. The atom therefore causes neither dichroism nor birefringence. Therefore $\Gamma_\gamma^{\rm BH}=n_Zc\sigma_{\rm BH}^{\rm tot}I$, $H_\gamma^{\rm BH}\propto I$, and
\begin{equation}
 \left.\frac{d\boldsymbol\xi}{dt}\right|_{\text{no BH}}=0,
 \qquad P_{\rm surv}^{\rm BH}
 =e^{-n_Zc\sigma_{\rm BH}^{\rm tot}\Delta t}.
 \label{eq:no-transition-bh}
\end{equation}
The survivor update is the identity: an unconverted photon keeps its Stokes vector and is only attenuated. The same argument holds for leptons in the crossed process, bremsstrahlung (Sec.~\ref{sec:bh-brem-phys}), where the only scalar that can carry the spin into the total rate, $\mathbf s\cdot\mathbf p$, is parity odd. The argument fails for oriented crystals, polarised targets, and strong external fields, which define a direction or a spin. The spin- and polarisation-dependent \emph{differential} BH kernel still determines the produced pair and its angular distribution; its azimuthal dependence integrates out of the inclusive survival rate. The differential spin and Stokes kernel is given in Appendix~\ref{app:bh-kernel}.

\section{Implementation in EPOCH} \label{sec:implementation}

This section describes how the processes of Sec.~\ref{sec:physics} are implemented in EPOCH. Table~\ref{tab:processes} lists, for each process, the kernel, the range in which it is valid or used, the spins and polarisations it resolves, and the update of particles that do not undergo an event. We first give the order of these operations in a time step and then describe each in turn.

\begin{table*}[t]
\caption{Spin- and polarisation-resolved processes in EPOCH. The symbols are defined in Sec.~\ref{sec:physics}. For NCS, NBW, and VB, $a_0\gg1$ is a condition for the LCFA to be valid; it is not a cut applied by the code. For BH pairs and bremsstrahlung, the range is that of the polarised model, chosen so that the high-energy approximation is reasonable; it is not a reaction threshold.}
\label{tab:processes}
\small
\begin{tabular}{@{}lllll@{}}
\toprule
process & kernel & range & resolved & no-event update \\
\midrule
T-BMT & classical~\cite{thomas1927,bargmann1959}, $a(\chi_e)$~\cite{ritus1970,meuren2011} & all & $\mathbf s$ & precession \\[4pt]
NCS & LCFA~\cite{seiptking2020,torgrimsson2021,chen2022} & $a_0\gg1$ & $\mathbf s_i,\mathbf s_f,\boldsymbol\xi$ & spin filter along $\hat\beta$ \\[4pt]
NBW, VB & LCFA~\cite{seiptking2020,torgrimsson2021,chen2022,dinu2014} & $a_0\gg1$ & $\boldsymbol\xi,\mathbf s_-,\mathbf s_+$ & \begin{tabular}[t]{@{}l@{}}dichroism,\\birefringence\end{tabular} \\[4pt]
LBW & tree level~\cite{breitwheeler1934,zhao2022,zhao2023} & $s\geq4m^2c^4$ & $\boldsymbol\xi_i,\boldsymbol\xi_j,\mathbf s_-,\mathbf s_+$, angles & dichroism \\[4pt]
BH pairs & Olsen--Maximon~\cite{olsenmaximon1959} & \begin{tabular}[t]{@{}l@{}}$E_\gamma\geq20$\,MeV,\\$E_\pm\geq10\,mc^2$\end{tabular} & helicities, $C_{zz}$, azimuth & no effect \\[4pt]
Bremsstrahlung & Olsen--Maximon~\cite{olsenmaximon1959} & \begin{tabular}[t]{@{}l@{}}$50\leq\gamma_i\leq10^8$,\\electrons\end{tabular} & $\mathbf s_f$, $\boldsymbol\xi$ & no effect \\
\bottomrule
\end{tabular}
\end{table*}

\subsection{Order of operations in a time step}
\label{sec:step-order}
Algorithm~\ref{alg:master-step} shows where the spin and polarisation updates enter EPOCH's time step; the algorithms it calls are described in the rest of this section. As in standard EPOCH~\cite{arber2015}, the fields are advanced in two half steps around the particle push. The strong-field and Coulomb-field events are evaluated at the start of the step, with the fields and positions at $t^n$, whereas the precession uses the half-step fields of the push. Every interaction first changes basis with Algorithm~\ref{alg:spin-polarisation-setup}.

The processes are applied one after another, which is a first-order operator splitting. With the fields and rates held fixed over a step, the NCS spin filter and the combined NBW and birefringence map are exact; the T-BMT rotation is second order. The QED fields and rates are evaluated at $t^n$, however, so in a varying field the QED updates are in general first order in $\Delta t$, as is the default optical-depth decrement. The T-BMT precession and the no-emission spin filter of NCS also do not commute in general, so the combined evolution of the spin between events is first order in $\Delta t$. This splitting error vanishes when the precession and filter axes coincide, as for a lepton moving perpendicular to a uniform magnetic field. For LBW, the filters from successive partners generally do not commute, and applying them in turn is also first order.

\begin{figure}[tbp]
\small\hrule\smallskip
\paperalgorithmcaption{One EPOCH time step with spin and polarisation.}
\label{alg:master-step}
\begin{algorithmic}[1]
\For{each time step $t^n\to t^{n+1}$}
  \State \textbf{Strong-field QED} (fields at $t^n$):
  \State \quad for each lepton, NCS events and the no-emission spin
    update (Algorithm~\ref{alg:nlcs-nbw-step});
  \State \quad for each photon, NBW conversion, the no-decay filter, and
    the birefringent phase (Algorithms~\ref{alg:nlcs-nbw-step}
    and~\ref{alg:vb-step}).
  \State \textbf{Coulomb-field processes}: bremsstrahlung of each electron
    (Algorithm~\ref{alg:brem-step}), then BH conversion of each photon
    (Algorithm~\ref{alg:bh-step}).
  \State Advance $\mathbf E$ and $\mathbf B$ by half a step, to
    $t^{n+1/2}$.
  \State \textbf{Push}: advance momenta and positions, and precess the
    lepton spins with $a(\chi_e)$ (Algorithms~\ref{alg:tbmt-step}
    and~\ref{alg:amm-step}).
  \State \textbf{Binary collisions}: Coulomb collisions, which leave the
    spins unchanged; then LBW, first the no-event filter of every photon
    and then the collision tests (Algorithm~\ref{alg:lbw-step}).
  \State Deposit the current, advance the fields to $t^{n+1}$, apply the
    boundary conditions, and write output.
\EndFor
\end{algorithmic}
\smallskip\hrule
\end{figure}

\subsection{Representation and change of basis}
\label{sec:state-representation-code}
EPOCH carries the lepton's physical rest-frame spin as Cartesian components and the photon's Stokes vector on the momentum-dependent reference axes of Sec.~\ref{sec:conventions}. At an interaction it constructs the axes appropriate to that process from the sampled fields or collision geometry. Lepton spins are projected onto the local axes; photon Stokes vectors are rotated into the process basis, using Eq.~\eqref{eq:stokes-frame-rotation} for the strong-field basis. The resolved kernels act on these local components. Sampled final states and the states of surviving particles are then expressed in the stored representation. This common change of basis is used by the process updates described below.

\begin{figure}[tbp]
\small\hrule\smallskip
\paperalgorithmcaption{State representation at a resolved interaction.}
\label{alg:spin-polarisation-setup}
\begin{algorithmic}[1]
\State Obtain each incoming lepton spin and photon Stokes vector.
\State Construct the process axes from the local fields or collision geometry.
\State Project spins and rotate Stokes vectors into those axes.
\State Evaluate the resolved rate and sample or evolve the states.
\State Convert surviving and newly created states to the stored representation.
\end{algorithmic}
\smallskip\hrule
\end{figure}

\subsection{T-BMT precession}
\label{sec:tbmt-code}
EPOCH advances the momentum with the second-order Boris pusher~\cite{boris1970} or, optionally, the Higuera--Cary pusher~\cite{higuera2017}. The spin step is also second order. The precession vector of Eq.~\eqref{eq:tbmt} is evaluated with the fields interpolated for the momentum update, at $t^{n+1/2}$, and with the half-step velocity used by the pusher's magnetic rotation, $\boldsymbol\beta^{n+1/2}=(\mathbf u^-+\mathbf u^+)/(2\gamma^{n+1/2})$, where $\mathbf u^\mp$ are the normalised momenta before and after that rotation. The spin is then advanced by the implicit midpoint rule,
\begin{equation}
 \frac{\mathbf s^{n+1}-\mathbf s^n}{\Delta t}
 =\boldsymbol\Omega^{n+1/2}\times\frac{\mathbf s^{n+1}+\mathbf s^n}{2},
\end{equation}
whose solution has the form of the Boris rotation: with $\mathbf t_\Omega=-\boldsymbol\Omega^{n+1/2}\Delta t/2$,
\begin{equation}
 \mathbf s'=\mathbf s^n+\mathbf s^n\times\mathbf t_\Omega,\qquad
 \mathbf s^{n+1}=\mathbf s^n+\frac{2}{1+|\mathbf t_\Omega|^2}\,\mathbf s'\times\mathbf t_\Omega .
 \label{eq:tbmt-step}
\end{equation}
This is an exact rotation by the angle $2\arctan(|\boldsymbol\Omega|\Delta t/2)$ instead of $|\boldsymbol\Omega|\Delta t$, a phase error of $(|\boldsymbol\Omega|\Delta t)^3/12$ per step. It preserves $|\mathbf s|$ exactly, so mixed states keep their degree of polarisation, and it is time reversible. Precession can be switched off for tests of the QED processes alone.

\begin{figure}[tbp]
\small\hrule\smallskip
\paperalgorithmcaption{Second-order T-BMT spin step.}
\label{alg:tbmt-step}
\begin{algorithmic}[1]
\For{each lepton}
  \State Obtain the half-step fields and momentum from the particle update.
  \State Evaluate $\vOmega^{n+1/2}$, including the selected anomalous moment.
  \State Set $\mathbf t_\Omega=-\Delta t\,\vOmega^{n+1/2}/2$ and
    $\mathbf s'=\mathbf s^n+\mathbf s^n\times\mathbf t_\Omega$.
  \State Update $\mathbf s^{n+1}$ with Eq.~\eqref{eq:tbmt-step}.
\EndFor
\end{algorithmic}
\smallskip\hrule
\end{figure}

The spin does not act back on the orbit: the Stern--Gerlach force is neglected (Sec.~\ref{sec:tbmt-phys}). A pusher that couples spin and orbit is left for future work.

\subsection{Field-dependent anomalous moment}
\label{sec:amm-code}
When the field-dependent moment is selected, algorithm 4 is executed before 3. The moment in $\boldsymbol\Omega$ is $a=a(0)f(\chi_e)$, where $a(0)$ is the species' free moment and $f=a(\chi_e)/a(0)$ follows from Eq.~\eqref{eq:amm-chi}. $\chi_e$ is computed from the same half-step fields and velocity as $\boldsymbol\Omega$, so no further interpolation is needed. $f$ is tabulated once, on 141 points uniform in $\log_{10}\chi_e\in[-3,4]$, and interpolated linearly in $(\log\chi_e,\log f)$. Below the table $f=1$; above it, the two-term asymptote $f\propto\chi_e^{-2/3}(c_0+c_1\chi_e^{-2/3})$ is scaled to meet the last node, although the loop expansion is no longer reliable there (Sec.~\ref{sec:sf-basics}).

\begin{figure}[tbp]
\small\hrule\smallskip
\paperalgorithmcaption{Field-dependent anomalous moment in the spin step.}
\label{alg:amm-step}
\begin{algorithmic}[1]
\For{each lepton undergoing T-BMT precession}
  \State Evaluate its local quantum parameter $\chi_e$.
  \State Obtain $a(\chi_e)$ from the chosen moment model.
  \State Use $a(\chi_e)$ in $\vOmega$ for Algorithm~\ref{alg:tbmt-step}.
\EndFor
\end{algorithmic}
\smallskip\hrule
\end{figure}

\subsection{Nonlinear Compton scattering and nonlinear Breit--Wheeler pair production}
\label{sec:NLCS-NBW-code}

The spin- and polarisation-resolved NCS and NBW implementations use LCFA rates and collinear kinematics: an emitted photon follows the parent lepton, while the electron and positron from photon decay follow the incident photon. Their energy fractions are sampled first, and their spins and Stokes vectors are then assigned, following the approach of Qian \emph{et al.}~\cite{qian2025}. The same stages serve NCS and NBW; their rate tables and conditional final states differ.

\paragraph*{Optical depth method.}
For a particle created or reset with an independent uniform random number $r\in(0,1)$, EPOCH assigns an optical depth $\tau_0=-\ln(1-r)$. The integrated rate $H(t)=\int_{t_0}^t W(t')\,dt'$ triggers an event when $H\geq\tau_0$; therefore $P_{\rm surv}(t)=\exp[-H(t)]$. In a time step, EPOCH decrements the remaining optical depth by the rate integrated over that step. For a lepton, the rate is the spin-resolved NCS rate; for a photon, it is the polarisation-resolved NBW rate. In EPOCH's local axes these are
\begin{align}
 W_{\rm C}(\chi_e,\zeta)
   &=\overline W_{\rm C}(\chi_e)[1+A_{\rm C}(\chi_e)\zeta],
 &A_{\rm C}&=\frac{W_\uparrow-W_\downarrow}
                     {W_\uparrow+W_\downarrow},
 \label{eq:nlcs-implementation-rate}\\[6pt]
 W_{\rm NBW}(\chi_\gamma,\xi_1)
   &=\overline W_{\rm NBW}(\chi_\gamma)
     [1-A_{\rm NBW}(\chi_\gamma)\xi_{1,\rm loc}],
 &A_{\rm NBW}&=\frac{W_B-W_E}
                       {W_B+W_E}.
 \label{eq:nbw-implementation-rate}
\end{align}
Here $A_{\rm C}$ and $A_{\rm NBW}$ are the spin asymmetry factor of the NCS rate and the polarisation asymmetry factor of the NBW rate, respectively, $\zeta=q_s\,\mathbf s_i\cdot\hat\beta$ is the projection of the initial spin onto $q_s\hat\beta$, $q_s$ is the lepton charge sign of Sec.~\ref{sec:no-transition-phys}, $\chi_e$ is the lepton quantum nonlinearity parameter, and $\chi_\gamma$ is the photon quantum nonlinearity parameter. The rates $W_\uparrow$ and $W_\downarrow$ are those of leptons with $\zeta=+1$ and $\zeta=-1$, and $W_E$ and $W_B$ are those of photons linearly polarised along $\hat E$ and $\hat B$. They are introduced in Sec.~\ref{sec:no-transition-phys} and given explicitly in Eq.~\eqref{eq:sfqed-inclusive-rates}. The spin-averaged NCS rate $\overline W_{\rm C}$ is EPOCH's tabulated unpolarised emission rate~\cite{ridgers2014}; $A_{\rm C}$ is tabulated separately. For NBW, the spin-summed $\overline W_{\rm NBW}$ uses the pair-production table, and the polarisation asymmetry is tabulated separately. The incoming photon's stored Stokes vector is rotated into the local field basis before $\xi_{1,\rm loc}$ is used. The default optical-depth decrement, $W\Delta t$, is first order because it neglects the change of the rate as the no-event evolution changes the state; there is no such change for a state along $\pm\widehat{\mathbf g}$. An optional decrement, $-\ln P_{\rm surv}$ from Eq.~\eqref{eq:no-transition-filter}, includes this change. It is exact for rates held fixed over the step if the no-event filter is applied with the same rates. The no-transition spin and polarisation updates are described in Section~\ref{sec:no-transition-phys}. The default NCS path subdivides a step at each emission, updates the surviving lepton spin up to the event, and can process further emissions over the remaining interval using the recoiled momentum. Standard EPOCH's path allows at most one emission per step. From tests we have seen that this sub-time-step resolution can matter in simulations (the legacy step needs a time step about 13 times shorter at $\chi_e=30$, as described in App.~\ref{app:timing}). NBW tests photon decay once per step; when emission substeps and no-transition evolution are enabled, it evolves the photon's Stokes vector up to the inferred decay time.

\paragraph*{Energy fraction.}
After an NCS event, let $\lambda=E_\gamma/E_{\ell,i}$. Its spectrum is linear in the initial spin projection $\zeta$. EPOCH first selects the $\zeta=-1$ spectrum with probability
\begin{equation}
 P_{\downarrow\mid{\rm C}}=
 \frac{(1-\zeta)(1-A_{\rm C})}{2(1+A_{\rm C}\zeta)},
 \qquad
 P_{\uparrow\mid{\rm C}}=1-P_{\downarrow\mid{\rm C}},
 \label{eq:nlcs-implementation-mixture}
\end{equation}
and draws the energy fraction from the selected, normalised spectrum with an independent uniform random number. This two-stage selection gives the correct spin-dependent energy distribution even for $|\zeta|<1$. The emitted photon energy determines the collinear photon momentum and, when radiation reaction is enabled, the parent lepton's recoil.

For NBW, let $x_-=E_-/E_\gamma$ and $x_+=1-x_-$. The analogous first draw selects the split spectrum of the $\hat E$ mode ($\xi_{1,\rm loc}=+1$) with probability
\begin{equation}
 P_{E\mid{\rm NBW}}=
 \frac{(1+\xi_{1,\rm loc})(1-A_{\rm NBW})}
      {2(1-A_{\rm NBW}\xi_{1,\rm loc})},
 \qquad
 P_{B\mid{\rm NBW}}=1-P_{E\mid{\rm NBW}}.
 \label{eq:nbw-implementation-mixture}
\end{equation}
The electron energy fraction is then found by inverting the selected CDF at an independent uniform random number. The two new collinear particles receive fractions $x_-$ and $x_+$ of the photon momentum. Because the polarisation-dependent differential rate is linear in $\xi_1$, this mixture also applies to partially polarised photons.

\paragraph*{Conditional final states.}
EPOCH can assign the final spins and polarisations with either of two schemes. The collapse scheme, the default, samples a definite pure state for each outgoing particle: one particle is drawn first, along or opposite to the direction of its mean spin, and the other is then drawn conditional on that result. The mean-state scheme draws no random numbers for these states, and assigns each particle its mean spin or Stokes vector, with the other particle's final state summed over. Both give the same one-particle averages, but they keep different parts of the correlations between the outgoing particles. LBW and BH pair production also offer both schemes, whereas bremsstrahlung always uses mean states. The probabilities below are common to both schemes; for each process we give the collapse scheme first, and then the mean-state scheme for both.

At the sampled fraction, EPOCH evaluates the Bessel-function ratios in the LCFA kernels of Appendix~\ref{app:sfqed}. For NCS, the incoming spin is known, which fixes $w$ and $\mathbf g$ in Eq.~\eqref{eq:nlcs-f0}. The joint weight of the final spin and the photon polarisation is
\begin{equation}
 F_0(\mathbf s_f)=w+\mathbf s_f\cdot\mathbf g,
 \qquad \mathcal P_C(\mathbf s_f,\boldsymbol\xi)
       =F_0(\mathbf s_f)
        +\boldsymbol\xi\cdot\mathbf F(\mathbf s_f).
 \label{eq:nlcs-implementation-final}
\end{equation}
In the collapse scheme, EPOCH draws $\mathbf s_f=\pm\hat{\mathbf g}$ with $P(+)=\tfrac12(1+|\mathbf g|/w)$, then draws the emitted photon's local Stokes vector $\boldsymbol\xi=\pm\hat{\mathbf F}$ conditional on that spin, with $P(+\mid\mathbf s_f)=
\tfrac12[1+|\mathbf F(\mathbf s_f)|/F_0(\mathbf s_f)]$.
For a vanishing numerator the code chooses an arbitrary axis with equal probabilities. It then rotates the Stokes vector into the photon's stored reference frame.

NBW uses the same collapse scheme, but here the photon is the incoming particle: $\boldsymbol\xi$ is known, and the two lepton spins are sampled. At the sampled split, EPOCH therefore inserts the local $\boldsymbol\xi$ into $\mathcal P_B=G_0+\boldsymbol\xi\cdot\mathbf G$ and groups the terms by the pair spins they contain:
\begin{equation}
 \mathcal P_B(\mathbf s_-,\mathbf s_+)
 =w_0+\mathbf s_-\cdot\mathbf j_-
      +\mathbf s_+\cdot\mathbf j_+
      +\mathbf s_+\cdot\mathsf M\mathbf s_-.
 \label{eq:nbw-implementation-final}
\end{equation}
Here $w_0$, $\mathbf j_\mp$, and $\mathsf M$ are the coefficients introduced with Eq.~\eqref{eq:nbw-g0}, evaluated at the photon's local $\boldsymbol\xi$; for example, $w_0=\kappa'+R_2-\xi_1$, with $\kappa'$ and $R_2$ defined in Appendix~\ref{app:sfqed}. In the collapse scheme, the electron is drawn first along $\pm\hat{\mathbf j}_-$, with $P(+)=\tfrac12(1+|\mathbf j_-|/w_0)$. Given that draw, put $\mathbf k=\mathbf j_++\mathsf M\mathbf s_-$ and $w_-=w_0+\mathbf s_-\cdot\mathbf j_-$. The positron is drawn along $\pm\hat{\mathbf k}$ with $P(+\mid\mathbf s_-) =\tfrac12(1+|\mathbf k|/w_-)$. Both spins are converted from the local field triad to the stored laboratory vectors. The sequential draws retain the conditional correlation along the sampled electron axis; two separately stored three-vectors do not represent the entire joint pair density matrix.

The mean-state scheme instead stores the marginal Bloch vectors directly: $\mathbf s_f=\mathbf g/w$ and $\boldsymbol\xi=\mathbf F(\mathbf 0)/w$ for NCS, and $\mathbf s_-=\mathbf j_-/w_0$, $\mathbf s_+=\mathbf j_+/w_0$ for NBW. These vectors can have norm below unity. Their one-particle ensemble means agree with the collapse scheme, but storing only the marginals discards eventwise spin--photon or electron--positron correlations. In particular, the NCS photon mean must be evaluated after summing over the final lepton spin: evaluating $\mathbf F(\mathbf g/w)/F_0(\mathbf g/w)$ would generally give a different result.

\begin{figure}[t]
\centering
\includegraphics[width=\textwidth]{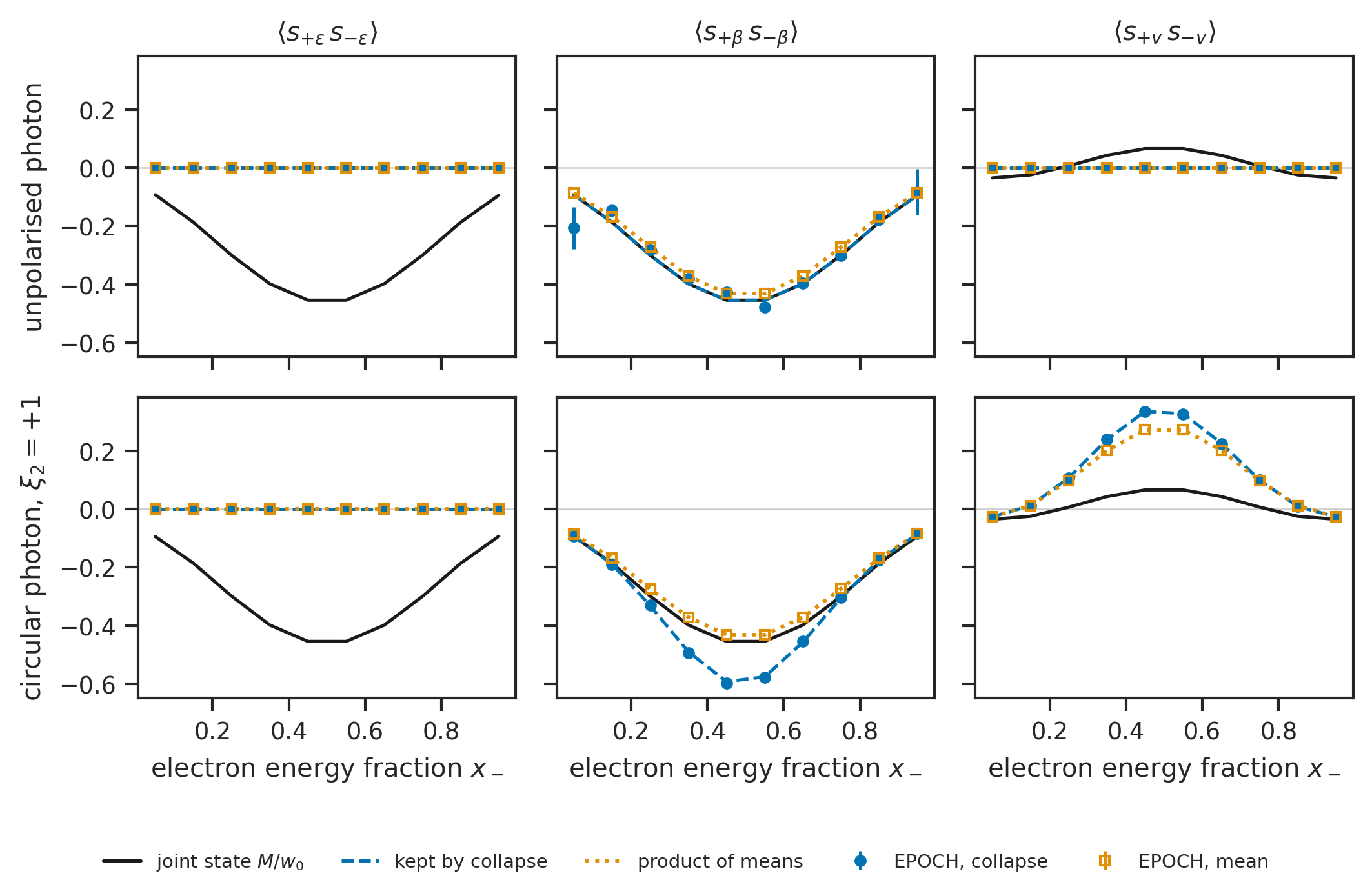}
\caption{How much of the electron--positron spin correlation in nonlinear Breit--Wheeler (NBW) pair creation EPOCH's two ways of assigning the pair spins retain. Photons of energy $1000\,mc^2$ convert in a uniform magnetic field at $\chi_\gamma=2$ in a single time step, and each electron is matched with its positron (about $2.8\times10^4$ pairs per photon state). Top row: unpolarised photons; bottom row: circularly polarised photons ($\xi_2=+1$). Each panel shows one diagonal component $\langle s_{+a}s_{-a}\rangle$ of the pair spin correlation against the electron's share $x_-$ of the photon energy, on the local axes of Eq.~\eqref{eq:local-field-axes}: $\hat\varepsilon$ along the effective transverse force, $\hat\beta=\hat\varepsilon\times\hat v$, and $\hat v$ along the photon momentum. Lines, evaluated over the same events: the correlation of the joint pair state, $\mathsf M/w_0$ (solid); the part kept by the collapse scheme, which draws the electron spin first and the positron spin conditionally on it (dashed); and the product of the two mean spins, which is all that the mean-state scheme keeps (dotted). Symbols: EPOCH with the collapse (circles) and mean-state (squares) schemes; error bars are standard errors. EPOCH reproduces what each scheme should keep, but neither scheme gives the full correlation: both miss $\langle s_{+\varepsilon}s_{-\varepsilon}\rangle$, which reaches $-0.46$, and for circularly polarised photons the collapse scheme gives a helicity correlation $\langle s_{+v}s_{-v}\rangle$ of $0.33$ near $x_-=1/2$, against $0.07$ for the joint state.}
\label{fig:nbw-correlation}
\end{figure}

Neither scheme stores the joint pair state, and Fig.~\ref{fig:nbw-correlation} shows what each retains. With the weight of Eq.~\eqref{eq:nbw-implementation-final}, the correlation of the pair along fixed axes is $\langle s_{+a}s_{-c}\rangle=M_{ac}/w_0$. The collapse scheme gives $(\mathsf M\hat{\mathbf j}_-)_a\hat j_{-c}/w_0$ instead, which is exact when the electron spin is measured along $\hat{\mathbf j}_-$, its sampling axis, but not along other axes. The mean-state scheme gives the product of the mean spins, $j_{+a}j_{-c}/w_0^2$. To test both, photons of $1000\,mc^2$ convert in a uniform magnetic field at $\chi_\gamma=2$ in a single step, and each electron is matched with its positron. In every bin of the electron energy fraction, EPOCH agrees with the prediction of the collapse scheme within $2.3$ standard errors and with that of the mean-state scheme exactly, as it must, since the mean-state spins are set to $\mathbf j_\mp/w_0$. For unpolarised photons, $\hat{\mathbf j}_-$ lies along $\pm\hat\beta$, so the collapse scheme gives the correct $\langle s_{+\beta}s_{-\beta}\rangle$, but both schemes miss the correlation along $\hat\varepsilon$, which reaches $-0.46$. For circularly polarised photons, $\hat{\mathbf j}_-$ also has a longitudinal component, and the collapse scheme mixes off-diagonal entries of $\mathsf M$ into the correlations along fixed axes: near $x_-=1/2$ it gives a helicity correlation $\langle s_{+v}s_{-v}\rangle=0.33$, against $0.07$ for the joint state and $0.27$ for the mean-state scheme. Both schemes give the exact single-lepton means, but neither reproduces pair correlations along fixed axes, apart from the collapse scheme's correlation with the electron spin along its sampling axis. We note that both methods are a compromise to reduce the computational cost of inverse sampling the full joint probability and of storing a matrix for the joint state.

The sampled final-state update is applied to the NCS lepton even if the emitted photon is discarded by the output energy or sampling cut; the photon Stokes vector is generated only for a retained photon. When NBW is accepted, EPOCH creates an electron--positron pair and normally removes the incident photon. In an optional weighted-sampling scheme, the sampled decay rate is multiplied by a factor $b$, each new particle receives $1/b$ of the incident photon's weight, and the photon is removed with probability $1/b$. The survivor-polarisation update uses the physical, unboosted rate. This weighted sampling changes the macro-particle event frequency, not the conditional kernels above.

\begin{figure}[tbp]
\small\hrule\smallskip
\paperalgorithmcaption{Shared NCS and NBW event sequence.}
\label{alg:nlcs-nbw-step}
\begin{algorithmic}[1]
\For{each eligible lepton (NCS) or photon (NBW)}
  \State Evaluate the local field basis and the resolved total rate.
  \State Advance optical depth and the no-event state to the next event or step end.
  \If{an event occurs}
    \State Draw the emitted-photon or electron energy fraction from the
      appropriate conditional spectrum.
    \State Draw the final spin and polarisation states from the conditional kernel.
    \State Apply collinear kinematics, recoil or pair creation, and particle weights.
    \State Rotate the stored states to their reference axes.
  \EndIf
\EndFor
\end{algorithmic}
\smallskip\hrule
\end{figure}

\subsubsection{Vacuum birefringence}
\label{sec:VB-code}

The coherent part of the photon no-event generator, Eq.~\eqref{eq:no-event-photon-generator}, is implemented for polarised photons in EPOCH. It can operate without pair production or spin-resolved emission: a photon can acquire a phase in a field where it essentially never converts. Every photon species is treated, not only the species that receives NCS photons. The photon's momentum and energy are unchanged, and the grid fields do not see the effect.

\begin{figure}[tbp]
\small\hrule\smallskip
\paperalgorithmcaption{Photon no-event update with vacuum birefringence and NBW.}
\label{alg:vb-step}
\begin{algorithmic}[1]
\For{each photon}
  \State Sample the fields and local axes; evaluate the phase where defined.
  \State Rotate the Stokes vector into the local basis when defined.
  \If{NBW pair production is active}
    \State Advance optical depth using the polarisation-resolved NBW rate.
    \State Evolve the Stokes vector to the conversion time, or to step end if it survives.
    \If{conversion occurs}
      \State Pass the Stokes vector at conversion to the NBW pair sampler.
      \State Evolve any retained photon over the remainder of the step.
    \EndIf
  \Else
    \State Apply the full birefringent phase without an absorption filter.
  \EndIf
  \State Rotate a retained photon's Stokes vector back when the axes are defined.
\EndFor
\end{algorithmic}
\smallskip\hrule
\end{figure}

\paragraph*{Phase table.}
The phase per step is Eq.~\eqref{eq:vb-epoch-phase}, with the function $G(\chi_\gamma)$ of Eq.~\eqref{eq:vb-table-kernel}. It is read from a table generated once with an independent quadrature: the Scorer derivatives are computed from an exponentially damped contour integral, and the $x$ integral is done in $\ln x$. Because $G$ grows from $-\chi_\gamma^2/(15\pi)$ to $C_\infty\chi_\gamma^{2/3}$, with $C_\infty=\Gamma(2/3)^2/[6^{4/3}\sqrt\pi\,\Gamma(13/6)]\simeq0.0877$, and changes sign once, at $\chi_\gamma\simeq11.46$, neither $G$ nor $\ln|G|$ is interpolated. The table stores the function
\begin{equation}
 g(\chi_\gamma)=\frac{1+\chi_\gamma^{4/3}}{\chi_\gamma^2}\,G(\chi_\gamma)
 \label{eq:vb-table-scaled}
\end{equation}
on a uniform grid of $\log_{10}\chi_\gamma\in[-3,8]$ with spacing $0.01$; $g$ runs from $-1/(15\pi)$ to $C_\infty$. EPOCH interpolates $g$ linearly in $\log_{10}\chi_\gamma$ and multiplies by $\chi_\gamma^2/(1+\chi_\gamma^{4/3})$; the largest relative error at the midpoints between nodes is $4\times10^{-5}$. Below the table it uses the weak-field limit of Eq.~\eqref{eq:vb-weak-field}; above it, the $\chi_\gamma^{2/3}$ asymptote joined continuously to the last node. The table was checked against the Euler--Heisenberg coefficients $8$ and $14$, the strong-field limits of both eigenvalues, the optical-theorem relation of $\operatorname{Im}\Delta\mu^2$ to the polarised NBW rates, Eq.~\eqref{eq:photon-absorptive} (to $3\times10^{-15}$), and a Kramers--Kronig dispersion integral, which rebuilds $\operatorname{Re}\mu_{E,B}^2$ from the NBW rates alone.

\paragraph*{Update in a step.}
The photon routine samples the field, computes $\chi_\gamma$ and builds the local axes once per photon, rotates the stored Stokes vector into the local basis, applies one combined update, and rotates the result back. The phase uses the physical time step $\Delta t$ and is unaffected by any pair-decay sampling enhancement. A photon without a defined local basis (no effective field or no momentum) keeps its Stokes vector. Without pair production, the update is Eq.~\eqref{eq:vacuum-birefringence-stokes}. The photon's optical depth is not touched and no random number is drawn. With pair production, a photon that does not convert in the step receives the fixed-axis map Eq.~\eqref{eq:vb-combined-map}, with $T=\tanh\kappa$ if the NBW no-event filter of Sec.~\ref{sec:no-transition-phys} is enabled and $T=0$ otherwise. Both effects are therefore applied together, in the local eigenbasis that diagonalises $H_\gamma^{\rm NBW}$ and $\Gamma_\gamma^{\rm NBW}$ together.

If the photon converts, the pair must see its state at the time of conversion. With emission substeps enabled (the default), EPOCH infers the fraction $f\in[0,1]$ of the step at which the optical depth ran out: from the default linear decrement, or by inverting the exact two-state decrement when that option is used. It then applies the map with phase $f\phi$ (and filter $\tanh(f\kappa)$ if enabled) before the pair is sampled. This holds even when the no-event filter is switched off. If weighted sampling retains the photon, the remaining $(1-f)\phi$ (and $\tanh[(1-f)\kappa]$) is applied afterwards. The kept photon therefore receives exactly the full-step update, and the phase is never applied twice. The fraction $f$ is clamped to $[0,1]$, because a photon retained by weighted sampling can begin a step with negative optical depth.

\paragraph*{Approximations.}
The field is sampled once per step, at the same time as for NBW, and the axes are held fixed over the step. In a field that changes direction, successive rotations about different axes do not commute, so the accuracy depends on the time step. The constant-field case is exact for any step; in a laser pulse, convergence in $\Delta t$ must be checked. The phase is the LCFA one-loop result. It does not include the finite-frequency and circular-background effects missed by a local treatment~\cite{king2023birefringence}, nor the breakdown of the loop expansion at $\alpha\chi_\gamma^{2/3}\gtrsim1$; the table extends to large $\chi_\gamma$ only for continuity.

\subsection{Linear Breit--Wheeler pair production}
\label{sec:LBW-code}

Polarised LBW has been simulated with a spin-resolved binary-collision Monte Carlo method by Zhao \emph{et al.}~\cite{zhao2022,zhao2023cascade}, and the same cross-sections, together with those of polarised linear Compton scattering, have been added to the PIC code SLIPs as binary collisions~\cite{dou2026fireball,dou2026}. Photon-polarisation-resolved LBW has also been added to a PIC code for photons confined to the laser's polarisation plane~\cite{songsheng2025}. EPOCH's implementation keeps both photon Stokes vectors and both pair spins for arbitrary collision geometry, and adds the no-event update of the survivors.

Pair production uses the binary-collision method of EPOCH's unpolarised LBW module~\cite{He2023Algorithm}, with the cross-section of Eq.~\eqref{eq:lbw-total} and the resolved kernels of Eqs.~\eqref{eq:LBW-diff-x-sec}--\eqref{eq:LBW-K-kernels}. A step has five parts: candidate pairs, acceptance, pair angles, pair spins, and the no-event evolution of the photons that do not convert.

\emph{Candidate pairs.} In each cell, photons are paired within a species and between species. Let $P_{\max}$ be the collision probability in one step of a pair with the largest cross-section (the polarised maximum when polarisation is on) and the largest photon weight, multiplied by the collision-rate amplification factor $A\geq1$. Then $N_{\rm coll}=P_{\max}N(N-1)/2$ candidates are tested within a species of $N$ photons, and $N_{\rm coll}=P_{\max}N_iN_j$ between species of $N_i$ and $N_j$ photons. The fractional part of $N_{\rm coll}$ is resolved by a random number, so the mean number of candidates is exact. The photon lists are shuffled and the candidates are disjoint consecutive pairs, so each photon enters at most one candidate per step. A run stops with an error if $N_{\rm coll}$ exceeds $N/2$, or $\min(N_i,N_j)$ between species; the time step or $A$ must then be reduced.

\emph{Acceptance.} Each candidate is transformed to its centre-of-momentum frame, its Stokes vectors are rotated into the collision basis, and $\sigma$ is evaluated from Eq.~\eqref{eq:lbw-total}; without polarisation only $\sigma_0$ remains. The candidate is accepted with probability $P_{\rm coll}\propto\sigma(1-\cos\psi_{ij})\max(w_i,w_j)/P_{\max}$, normalised so that the accepted rate is the physical rate times $A$. An accepted collision creates an electron and a positron of weight $Y=\min(w_i,w_j)/A$ and removes $Y$ from both photons. Without amplification the lighter photon is therefore removed, and the heavier one keeps the difference of the two weights. Weight is changed only here.

\emph{Pair angles.} The azimuth $\varphi$ is first drawn uniformly, and $\mu=\cos\theta$ from the unpolarised distribution $K_{00}$ by inverting its cumulative distribution. The Stokes vectors are rotated into the scattering plane at this $\varphi$, and the angles are accepted with probability $\mathcal K(\boldsymbol\xi_i,\boldsymbol\xi_j)/(\mathcal B\,K_{00})$, where $\mathcal B=(1+|\boldsymbol\xi_i|)(1+|\boldsymbol\xi_j|)$ bounds $\mathcal K/K_{00}$ at all angles; otherwise both angles are drawn again (rejection sampling~\cite{vonneumann1951}). The accepted $(\mu,\varphi)$ are then distributed as $\mathcal K(\boldsymbol\xi_i,\boldsymbol\xi_j)$. The mean number of draws is $\mathcal B\,\sigma_0/\sigma$. Near threshold, nearly pure states that suppress $\sigma$ can need very many draws (about $1.2/\beta^2$ for parallel linear polarisations and $1.5/\beta^2$ for opposite helicities), so if the expected number exceeds $10^3$, EPOCH keeps the unpolarised angles and counts the pair. This happens only for $\beta\lesssim0.04$, where the pair's centre-of-momentum momentum is below about $0.04\,mc$.

\begin{figure}[t]
\centering
\includegraphics[width=\textwidth]{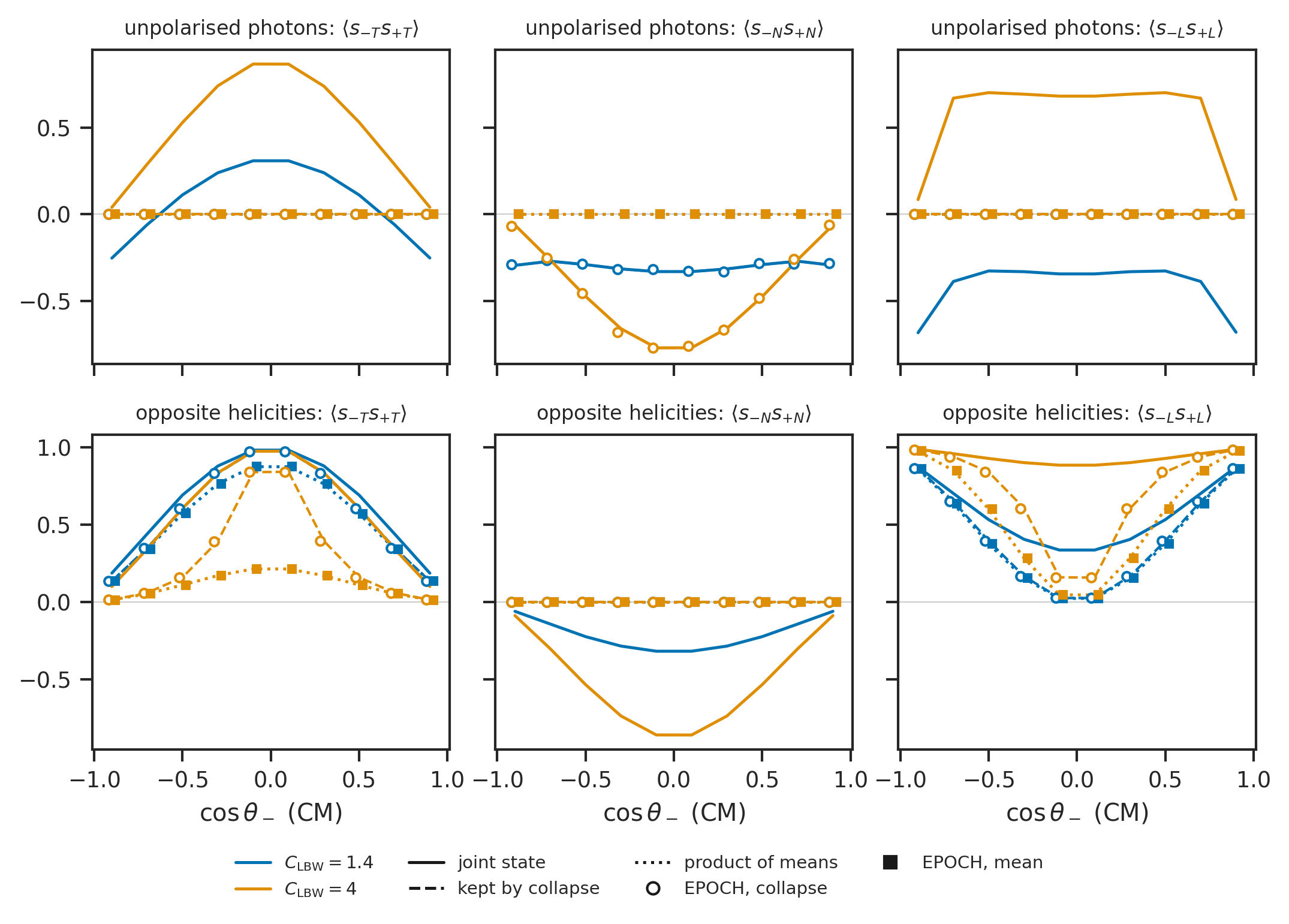}
\caption{As Fig.~\ref{fig:nbw-correlation}, for linear Breit--Wheeler (LBW) pair creation. Two photon beams of equal energy collide head on, so that the centre-of-momentum (CM) frame is the laboratory frame, at $C_{\rm LBW}=1.4$ (blue) and $4$ (orange), where $C_{\rm LBW}mc^2$ is each photon's energy in the CM frame; $10^5$ electrons per run are matched with their positrons. Top row: unpolarised photons; bottom row: photons of opposite helicities. Each panel shows one diagonal component of the pair spin correlation against $\cos\theta_-$, the cosine of the electron's polar angle from the first photon's direction in the CM frame, on the common axes of Appendix~\ref{app:lbw-kernels}: $\hat L$ along the electron, $\hat N$ normal to the plane of the collision axis and the electron, and $\hat T=\hat N\times\hat L$ in that plane. Lines: the joint state (solid), the part kept by the collapse scheme (dashed), and the product of the mean spins, kept by the mean-state scheme (dotted). Symbols: EPOCH with the collapse (open circles) and mean-state (filled squares) schemes; the standard errors are smaller than the symbols. EPOCH reproduces what each scheme should keep, but neither gives the full correlation: for unpolarised photons only $\langle s_{-N}s_{+N}\rangle$ is kept, and for opposite helicities neither scheme gives $\langle s_{-N}s_{+N}\rangle$, which reaches $-0.86$.}
\label{fig:lbw-correlation}
\end{figure}

\emph{Pair spins.} At the accepted angles, EPOCH evaluates $\mathcal K$, $\mathbf g_-$, $\mathbf g_+$, and $\mathsf C$, and assigns the spins in the mean-state or the collapse scheme of Sec.~\ref{sec:NLCS-NBW-code}. The mean-state scheme sets $\mathbf s_\mp=\mathbf g_\mp/\mathcal K$; it needs no $\mathsf C$, draws no random numbers, and leaves the pair spins uncorrelated. The collapse scheme draws the electron spin along $\pm\hat{\mathbf g}_-$, with $P(+)=\tfrac12(1+|\mathbf g_-|/\mathcal K)$, and then the positron spin along $\pm\hat{\mathbf k}$, with $\mathbf k=\mathbf g_++\mathsf C^{\rm T}\mathbf s_-$ and $P(+)=\tfrac12\bigl[1+|\mathbf k|/(\mathcal K+\mathbf s_-\cdot\mathbf g_-)\bigr]$. This is the NBW construction of Eq.~\eqref{eq:nbw-implementation-final} with $\mathsf M=\mathsf C^{\rm T}$: each spin is a unit vector, and the pair is correlated along the electron's sampling axis only, as for NBW (Figs.~\ref{fig:nbw-correlation} and~\ref{fig:lbw-correlation}). When $\mathbf g_-=0$, as for unpolarised photons, the electron is drawn along $\pm\hat N$, the normal to the plane of the collision axis and the electron (Appendix~\ref{app:lbw-kernels}).

Figure~\ref{fig:lbw-correlation} shows what the two schemes retain. Unpolarised photons and photons of opposite helicities collide head on at $C_{\rm LBW}=1.4$ and $4$, and $10^5$ electrons per run are matched with the positrons created with them. With the weight of Eq.~\eqref{eq:LBW-diff-x-sec}, the correlation of the pair on the common axes $(\hat T,\hat N,\hat L)$ of Appendix~\ref{app:lbw-kernels} is $\langle s_{-a}s_{+c}\rangle=\mathsf C_{ac}/\mathcal K$. The collapse scheme keeps $\hat g_{-a}(\hat{\mathbf g}_-^{\rm T}\mathsf C)_c/\mathcal K$, and the mean-state scheme gives the product $g_{-a}g_{+c}/\mathcal K^2$. EPOCH gives the product exactly in the mean-state scheme, and the kept part in the collapse scheme: for unpolarised photons with $\chi^2=19.4$ for the 20 non-zero values, and for opposite helicities, whose pure states fix the positron spin once the electron's is drawn, to $10^{-9}$. For unpolarised photons only $\langle s_{-N}s_{+N}\rangle$ is kept, while the joint state also has $\langle s_{-T}s_{+T}\rangle$ up to $0.87$ and $\langle s_{-L}s_{+L}\rangle$ between $-0.68$ and $0.70$. For opposite helicities neither scheme gives $\langle s_{-N}s_{+N}\rangle$, which reaches $-0.86$. As for NBW, both schemes give the exact one-lepton means but not the full pair correlation.

\emph{No-event evolution.} The photons that have not converted need the quantum no-transition evolution of Eq.~(\ref{eq:no-transition-lbw}). This applies to every such photon, not only to the part of a macro-photon that is left after an accepted collision. Without collision-rate amplification, the lighter macro-photon of an accepted pair is deleted, so an update tied to accepted collisions would leave almost every surviving photon unchanged. Deleting photons can still polarise a beam by selection, but only if its photons already differ: an unpolarised beam crossing a linearly polarised one would stay unpolarised, whereas the physical survivors become polarised along the partner's polarisation (dichroism).

EPOCH therefore applies the update as a separate weak filter, by default at the start of every step and before the collision tests. In each cell the photon lists are shuffled and every photon is given one partner, as in the random pairing of binary-collision Monte Carlo methods~\cite{takizuka1977,nanbu1997,perez2012}: consecutive photons within one species, or the two lists walked together, with the shorter one cycled, for two species. The partner $j$ stands for all $N$ photons of its list ($N-1$ within one species), so that the rate operator of photon $i$ (and likewise of $j$)
\begin{equation}
 \Gamma_i\simeq N\,\frac{w_j}{V}\,c\,(1-\cos\psi_{ij})
  \,[\sigma_0 I+\mathbf a_{i|j}\cdot\boldsymbol\sigma]
 \label{eq:lbw-step-estimate}
\end{equation}
is an unbiased estimate of the sum over partners, where $w_j/V$ is the partner's density. Photon $i$ is then updated with the finite-step map of Eq.~(\ref{eq:no-transition-filter}), with $\kappa=N(w_j/V)c(1-\cos\psi_{ij})|\mathbf a_{i|j}|\Delta t$ along $\widehat{\mathbf a}_{i|j}$; both photons of a pair are updated from each other's states before either changes. This map is the no-jump evolution of the quantum-trajectory picture~\cite{dalibard1992,plenio1998}. It is a positive (Kraus) map~\cite{nielsen2010}, so pure states stay pure and $|\boldsymbol\xi|\leq1$ holds without clipping. Its strength is the physical one: collision-rate amplification changes only how many collisions are tested, not the absorption, as for the unboosted NBW survivor update. Weight is still removed only by accepted collisions; the two agree in expectation, because the mean loss rate of photon $i$ is $\operatorname{tr}(\Gamma_i\rho_i)$. Since the map is nonlinear, the random partner introduces a bias of second order in the optical depth of one step, which is normally tiny.

An alternative candidate-based scheme ties the update to the null-collision tests~\cite{vahedi1995}. Both photons of every candidate pair, accepted or not, get $\rho\to\sqrt{I-X}\,\rho\,\sqrt{I-X}/\operatorname{tr}(\cdot)$, with $X=x_0(I+\mathbf a_{i|j}\cdot\boldsymbol\sigma/\sigma_0)$, $x_0=fP_{\rm coll}\sigma_0/\sigma$, and $f=Y/w_i$ the fraction of the macro-photon that the test would remove. This is the exact state of a photon after a finite test that did not absorb it, and it gives the right populations along $\mathbf a_{i|j}$. Without collision-rate amplification, however, a test is close to a projective measurement, and it damps the components normal to $\mathbf a_{i|j}$ far more than the continuous evolution, which is the limit of many weak measurements~\cite{jacobs2006}. In the test of Sec.~\ref{sec:val-lbw}, a pure circularly polarised probe crossing a linearly polarised beam to an optical depth of 4 keeps $\xi_2=0.093$ with this scheme, against $0.195$ with the default scheme and the exact result (Fig.~\ref{fig:lbw-dichroism}). It is kept for comparison only.

\begin{figure}[tbp]
\small\hrule\smallskip
\paperalgorithmcaption{Spin- and polarisation-resolved linear Breit--Wheeler step.}
\label{alg:lbw-step}
\begin{algorithmic}[1]
\For{each cell containing candidate photon species}
  \State Update each photon's no-event Stokes vector using a sampled partner.
  \State Form inter- and intra-species collision candidates.
  \For{each candidate photon pair above threshold}
    \State Transform to the centre-of-momentum frame and rotate Stokes vectors.
    \State Accept a collision using the polarisation-resolved total cross section.
    \If{accepted}
      \State Sample the pair angles from the polarisation-resolved angular kernel.
      \State Sample the conditional electron and positron spins.
      \State Create the weighted pair and remove the converted photon weight.
    \EndIf
  \EndFor
\EndFor
\end{algorithmic}
\smallskip\hrule
\end{figure}

\subsection{Bethe--Heitler processes} \label{sec:BH-processes-code}
\subsubsection{Bethe--Heitler pair production}
\label{sec:BH-code}

Spin and polarisation leave the BH rate and the pair energy split unchanged (Sec.~\ref{sec:bethe-heitler-phys}). The resolved model adds two ingredients to the unpolarised generator: the azimuth of the pair is drawn with the modulation produced by the photon's linear polarisation, and the lepton helicities and their correlation are assigned from the photon's circular polarisation, as mean states or by collapse.

\paragraph*{Event generator.}
EPOCH's BH module, adapted from Geant4~\cite{agostinelli2003}, treats a photon in a background of atoms of charge $Z$, with number density $n_Z$ taken from the ion species. In each step the photon's optical depth is decremented by $n_Z\sigma_{\rm BH}(E_\gamma)c\Delta t$, using the Geant4 parametrisation of the total cross section. Its factor $(Z+1)$ approximately includes conversion on the atomic electrons (triplet production). This rate does not depend on $\boldsymbol\xi$, and the survivor update is the identity (Sec.~\ref{sec:no-transition-phys}), so spin and polarisation leave the optical-depth step unchanged.

At an event, the energy split $\tilde x=\min(x_-,x_+)\in[\tilde x_{\min},\tfrac12]$ is drawn by composition and rejection from
\begin{equation}
 \frac{d\sigma}{d\tilde x}\propto
 \tfrac23\bigl(\tfrac12-\tilde x\bigr)^2F_1(\delta)+\tfrac13F_2(\delta),\qquad
 F_1=3\Phi_1-\Phi_2-F,\quad F_2=\tfrac32\Phi_1+\tfrac12\Phi_2-F,
 \label{eq:bh-split-sampler}
\end{equation}
which is identical to Eq.~\eqref{eq:bh-spectrum} with Eq.~\eqref{eq:bh-geant4-psi}. Released versions of EPOCH have $-\tfrac12\Phi_2$ in $F_2$, which over-samples asymmetric splits: at 1~GeV on gold, it gives about 25\,\% too many pairs with $\tilde x\to0$ and 27\,\% too few near $\tilde x=1/2$. We use the Geant4 form; the total rate is unaffected. Pairs below 2~MeV are given a uniform split. The polar angles are drawn independently from the approximate Geant4 distribution $\theta_\pm=u\,mc^2/E_\pm$. The pair is coplanar, $\varphi_+=\varphi_-+\pi$, with $\varphi_-$ uniform, and the two leptons are exchanged with probability $1/2$. In the weighted sampling of Sec.~\ref{sec:NLCS-NBW-code}, the rate is multiplied by $b$, each lepton receives $1/b$ of the photon's weight, and the photon is removed with probability $1/b$.

\paragraph*{Pair azimuth.}
The spin- and polarisation-resolved model adds the azimuthal modulation of Eq.~\eqref{eq:bh-azimuth} and the lepton spins of Eq.~\eqref{eq:bh-longitudinal} to this generator. Neither changes the rate or the energy split. Both are applied only if $E_\gamma\geq20$~MeV and $E_\pm\geq10\,mc^2$, as the high-energy kernel requires. These limits define where the model is used; they are not error bounds. Other pairs are produced unpolarised with a uniform azimuth. In particular, when one lepton takes almost all of the photon energy, its partner falls below $10\,mc^2$, and the harder lepton, which carries the largest helicity transfer, is then also unpolarised. The condition is applied to the pair rather than to each lepton because Olsen and Maximon's high-energy result assumes that both leptons are ultrarelativistic and emitted at small angles; with a soft partner the event lies outside that derivation, even though the harder lepton is itself ultrarelativistic. This choice lowers the positron polarisation from a thick target by $0.03$--$0.09$ (Sec.~\ref{sec:val-bh}). Assigning the helicity transfer to each lepton separately is left for future work. At the sampled split, $\psi_{1,2}$ are evaluated from Eq.~\eqref{eq:bh-geant4-psi} with the same fits and the same $F(Z)$ as the split sampler, so the spin-summed kernel is exactly the sampled spectrum.

For a photon with linear polarisation $P_L=(\xi_1^2+\xi_3^2)^{1/2}>0$, the electron azimuth is drawn from Eq.~\eqref{eq:bh-azimuth} by rejection. A uniform candidate $\varphi$ is accepted with probability $[1+A(\xi_1\cos2\varphi-\xi_3\sin2\varphi)]/(1+AP_L)$, and the uniform azimuth of the unpolarised generator serves as the first candidate. The stored Stokes components are used directly: $\varphi$ is measured from the photon's reference axis $r_1$, and both lepton momenta are constructed on $(\hat n,r_1,r_2)$ as $p_\pm[\cos\theta_\pm\hat n+\sin\theta_\pm(\cos\varphi_\pm r_1+\sin\varphi_\pm r_2)]$. Pairs from photons without linear polarisation are generated exactly as in the unpolarised model.

\paragraph*{Pair spins.}
The lepton spins follow from Eq.~\eqref{eq:bh-longitudinal}, with each helicity axis taken along the lepton's own momentum. Olsen and Maximon's common axis $\hat n$ differs from it by an angle of order $mc^2/E_\pm$. As for NBW and LBW, the spins can be assigned in the mean-state or the collapse scheme (Sec.~\ref{sec:NLCS-NBW-code}). The mean-state scheme sets $\mathbf s_\mp=P_\mp\hat{\mathbf p}_\mp$; it draws no random numbers and carries no correlation. The collapse scheme, the default, draws the electron first: $\mathbf s_-=\pm\hat{\mathbf p}_-$ with $P(+)=\tfrac12(1+P_-)$. Given its sign $h_-$, the positron is drawn as $\mathbf s_+=\pm\hat{\mathbf p}_+$ with $P(+)=\tfrac12(1+k)$, where
\begin{equation}
 k=\frac{P_++h_-C_{zz}}{1+h_-P_-}.
 \label{eq:bh-collapse}
\end{equation}
Averaged over the draws, collapse reproduces $P_\mp$ and $C_{zz}$ exactly, and positivity of Eq.~\eqref{eq:bh-om-state} guarantees $|k|\leq1$. The transverse correlations of Eq.~\eqref{eq:bh-om-state} cannot be carried, for the reason given in Sec.~\ref{sec:bethe-heitler-phys}. The spins are drawn independently of the azimuth, so spin--angle correlations are omitted.

To test each ingredient separately, the circular polarisation of the photon, the screening in the spin kernel ($\psi_2=\psi_1$, which recovers Eq.~\eqref{eq:bh-helicity-transfer}), the helicity correlation ($k=P_+$), and the azimuthal modulation can each be disabled. The first three do not change the sequence of random numbers, so runs that differ only in one of them have identical kinematics.

\begin{figure}[tbp]
\small\hrule\smallskip
\paperalgorithmcaption{Spin- and polarisation-resolved Bethe--Heitler step.}
\label{alg:bh-step}
\begin{algorithmic}[1]
\For{each ion species of charge $Z$ and each photon}
  \State Decrement the optical depth by $b\,n_Z\sigma_{\rm BH}(E_\gamma)c\Delta t$;
    leave the Stokes vector unchanged.
  \If{the optical depth is negative}
    \State Draw the split from Eq.~\eqref{eq:bh-split-sampler}, the polar
      angles $\theta_\pm$, and a uniform $\varphi_-$.
    \If{$E_\gamma$ and $E_\pm$ are within the model's range}
      \State Evaluate $\psi_{1,2}$ at the split.
      \If{$AP_L>0$}
        \State Redraw $\varphi_-$ by rejection from
          Eq.~\eqref{eq:bh-azimuth}.
      \EndIf
    \EndIf
    \State Set $\varphi_+=\varphi_-+\pi$ and exchange the leptons with
      probability $1/2$.
    \State Construct both momenta; on $(\hat n,r_1,r_2)$ if the
      azimuth was modulated.
    \If{$E_\gamma$ and $E_\pm$ are within the model's range}
      \State Evaluate $P_-$, $P_+$, and $C_{zz}$ from
        Eq.~\eqref{eq:bh-longitudinal}.
      \State Assign mean helicities, or collapse the electron and then
        the positron with Eq.~\eqref{eq:bh-collapse}.
    \EndIf
    \State Create the pair with weight $w/b$; remove the photon with
      probability $1/b$.
  \EndIf
\EndFor
\end{algorithmic}
\smallskip\hrule
\end{figure}

\subsubsection{Bethe--Heitler bremsstrahlung}
\label{sec:BH-brem-code}
The resolved bremsstrahlung model replaces the unpolarised generator for electrons in a given energy range. Unlike NCS, its rate does not depend on the incoming spin, and it assigns only mean final states.

EPOCH's bremsstrahlung module treats electrons and positrons in the field of ions of charge $Z$, with the ion number density $n_Z$ taken from the grid. In each step the lepton's optical depth is decremented by $n_Z\sigma(E_i)c\Delta t$, using tabulated total cross sections. At an event, the photon energy is drawn from a tabulated distribution, the polar angle from Geant4's approximation to Tsai's angular distribution~\cite{agostinelli2003,tsai1974} and the azimuth uniformly, and the lepton recoils by the photon momentum. Spin and polarisation play no part.

The model of Sec.~\ref{sec:bh-brem-phys} can replace this generator for electrons with $50\leq\gamma_i\leq10^8$. It supplies the rate, the photon energy and angle, and the final states, all from the same kernel. Outside this energy range the unpolarised generator is kept: the electron's spin is unchanged and the photon is emitted unpolarised.

\paragraph*{Event region and rate.}
Events are restricted to
\begin{equation}
 E_\gamma\geq E_{\min},\qquad \gamma_f\geq10,\qquad u\leq u_{\max}=50 .
 \label{eq:brem-event-region}
\end{equation}
The lower photon energy $E_{\min}$, 1~MeV by default, is a physical cut that enters the rate. It is distinct from the energy threshold below which emitted photons are not kept as macro-particles. The angular cut is needed because the tail of $D\,d\varpi$ falls only as $u^{-3}du$. With $u_{\max}=50$, it removes at most $1.8\times10^{-3}$ of the rate for $Z\leq79$ and $\gamma_i\leq10^5$. Because $u_{\max}$ equals the lowest $\gamma_i$ treated, the emission angle, $\sin\theta=u\,mc/p_i$, stays physical; the ratio exceeds unity only marginally near $\gamma_i=50$, where it is set to one. The total cross section $\sigma(E_i,Z)$ is tabulated at initialisation for each ion charge present.

\paragraph*{Photon energy and angle.}
At an event, $(y,\varpi)$ is drawn by rejection. The proposals are uniform in $\varpi$ and in $t=\ln(y/y_{\min})/\ln(y_{\max}/y_{\min})$, and the target density is $D$ itself, so the sampled distribution is exactly the one integrated for the rate. Since the screening correction to $\Gamma$ is never positive, $\Gamma\leq\ln(1/\delta_{\min})-2-f(Z)$ provides a global envelope. The photon is emitted at $\sin\theta=u\,mc/p_i$ about $\hat{\mathbf p}_i$, with a uniform azimuth. The electron's new momentum points along $\mathbf p_i-\mathbf k$, with magnitude fixed by $E_f=E_i-E_\gamma$. Energy is therefore conserved exactly and the electron remains on shell; the nucleus takes up the remaining momentum, and its kinetic energy is neglected.

\paragraph*{Spin and polarisation.}
The event axes~\eqref{eq:brem-event-axes} are constructed from the incident momentum and the photon direction, and the incoming spin is projected onto them. Equation~\eqref{eq:brem-transfer} then gives the final spin, which is stored in laboratory Cartesian components, and the photon's Stokes vector on $(\mathbf a_1,\mathbf a_2)$. The Stokes vector is rotated to the photon's reference axes with Eq.~\eqref{eq:stokes-frame-rotation}, taking $e_1=\mathbf a_1$. Whereas the other processes can also sample definite states (Sec.~\ref{sec:NLCS-NBW-code}), bremsstrahlung assigns only the mean states, and no random numbers are drawn for them. The electron's momentum and spin are updated even when the photon falls below the storage threshold, so the electron's evolution does not depend on that threshold.

The model applies to electrons only and is not combined with the existing plasma-screening correction to the rate. Positron bremsstrahlung must currently be switched off when it is used, so positrons do not lose energy by radiation; Sec.~\ref{sec:val-bh} shows that this lowers the positron polarisation behind a thick target. Each event creates one photon carrying the electron's weight, so that recoil and emission agree event by event.

\paragraph*{Approximations.}
The final electron direction is not drawn from a joint angular kernel. Equation~\eqref{eq:brem-transfer} is integrated over it, yet the mean spin is assigned at the sampled recoil direction. This is consistent at high energy, where all directions lie within angles of order $1/\gamma_i$, but it is not a fully differential prediction. Only mean one-particle states are stored, so electron--photon correlations are lost. The rate is the screened nuclear rate and omits bremsstrahlung on atomic electrons. The model has not yet been compared with a finite-mass Born or Dirac calculation near its lower limit, $\gamma_i=50$.

\begin{figure}[tbp]
\small\hrule\smallskip
\paperalgorithmcaption{Spin- and polarisation-resolved bremsstrahlung step.}
\label{alg:brem-step}
\begin{algorithmic}[1]
\For{each ion species of charge $Z$ and each electron}
  \If{$50\leq\gamma_i\leq10^8$}
    \State Decrement the optical depth by $n_Z\sigma(E_i,Z)c\Delta t$, with
      $\sigma$ from Eq.~\eqref{eq:brem-cross-section}.
  \Else
    \State Decrement the optical depth with the unpolarised rate.
  \EndIf
  \If{the optical depth is negative}
    \If{$50\leq\gamma_i\leq10^8$}
      \State Draw $(y,\varpi)$ by rejection with target density $D$.
      \State Emit the photon at $\sin\theta=u\,mc/p_i$ with uniform azimuth.
      \State Construct $(\mathbf a_1,\mathbf a_2,\hat n)$ and evaluate
        Eq.~\eqref{eq:brem-transfer}.
      \State Assign $\mathbf s_f$ and rotate the photon's Stokes vector to its
        reference axes.
      \State Set the electron momentum along $\mathbf p_i-\mathbf k$ with
        energy $E_i-E_\gamma$.
    \Else
      \State Sample the event with the unpolarised generator.
    \EndIf
    \State Keep the photon if $E_\gamma$ exceeds the storage threshold.
  \EndIf
\EndFor
\end{algorithmic}
\smallskip\hrule
\end{figure}

\section{Code verification and validation}
\label{sec:validation}

This section presents the code verification and validation of the spin and polarisation implementation in EPOCH. The first four parts repeat tests from the validation section (Sec.~3.5) of Qian's thesis~\cite{qian2025thesis}. First, spins precess in prescribed fields as the T-BMT equation requires, to second order in the time step and independently of the number of MPI ranks. Second, leptons radiating in a strong magnetic field polarise themselves (the Sokolov--Ternov effect); EPOCH reproduces the Baier--Katkov--Strakhovenko (BKS) theory of this process to better than $1\%$ from $\chi_e=0.1$ to $3$, for any initial spin. Third, the polarisation of the emitted photons reaches the classical synchrotron result at low $\chi_e$ and agrees with the Monte Carlo code Ptarmigan in a radiation-dominated collision. Fourth, EPOCH reproduces published simulations of polarised electron and positron beams and of polarised QED cascades. The remaining parts validate linear Breit--Wheeler pair production, vacuum birefringence, and Bethe--Heitler pair production and bremsstrahlung. Appendix~\ref{app:errors} describes how the statistical errors are estimated, and Appendix~\ref{app:timing} measures the run time of the emission options.

\subsection{Spin precession (T-BMT)}
\label{sec:tbmt}

\subsubsection{What is being tested}

Between quantum events, the lepton spin $\vs$ precesses as given by the T-BMT equation, Eq.~\eqref{eq:tbmt}~\cite{thomas1927,bargmann1959,jackson1999}. In the QED treatment, electrons and positrons use the field-dependent one-loop moment $a(\chi_e)$~\cite{ritus1970,seipt2023}, which falls from $\alpha/2\pi$ at $\chi_e\to0$ to about half of it at $\chi_e=1$.

To verify that the T-BMT and $\chi_e$-dependent anomalous magnetic moment are implemented correctly, each term of Eq.~\eqref{eq:tbmt} is isolated by one of five configurations (Table~\ref{tab:tbmt}). Every configuration uses uniform fields in a periodic box at negligible density, so that self-fields play no role. The reference solution integrates the Lorentz force and Eq.~\eqref{eq:tbmt} together with an adaptive high-order integrator (relative tolerance $10^{-12}$). Where a closed form exists (constant precession rates in tests 1 and 2), it was checked as well.

\begin{table}[t]
\centering
\caption{The five T-BMT tests. Tests 1--4 use electrons with $\gamma_0=3$, $B=100$\,T or $E=10^{10}$\,V/m, $\Delta t=0.45$\,fs and run for 1.1\,ps (2455 steps). Test 5 uses $\gamma=1000$ and $B=4.4$\,MT ($\chi_e=1$), $\Delta t=0.013$\,fs and runs for 16\,fs. The last column is the largest $|\vs_\mathrm{EPOCH}-\vs_\mathrm{ref}|$ over the run with the Higuera--Cary pusher; $|\vs|=1$ is preserved to $3\times10^{-15}$ in every case.}
\label{tab:tbmt}
\small
\begin{tabularx}{\textwidth}{@{}clLl@{}}
\toprule
& configuration & what it checks & max.\ error \\
\midrule
1 & $\mathbf{v}\perp\vB$ &
  the $(a+1/\gamma)\vB$ term; a spin along $\vB$ must not move &
  $1.2\times10^{-6}$ \\
2 & $\mathbf{v}\parallel\vB$, oblique &
  the $(\vbeta\cdot\vB)\vbeta$ term; with $a=-1$ the spin must not move &
  $3.0\times10^{-5}$\\
3 & $\vB=0$, $\mathbf{v}\parallel\vE$ &
  $\vbeta\times\vE=0$: the spin must not move while $\gamma$ grows &
  $3\times10^{-17}$ \\
4 & $\vB=0$, $\mathbf{v}\perp\vE$ &
  the $\vbeta\times\vE$ term, with $\gamma$ and $\vbeta$ changing in time &
  $2.4\times10^{-6}$\\
5 & $\mathbf{v}\perp\vB$, field-dependent $a(\chi_e)$ &
  the field-dependent moment $a(\chi_e)$ &
  $2.2\times10^{-4}$ \\
\bottomrule
\end{tabularx}
\end{table}

\subsubsection{Results}

\begin{figure}[t]
\centering
\includegraphics[width=\textwidth]{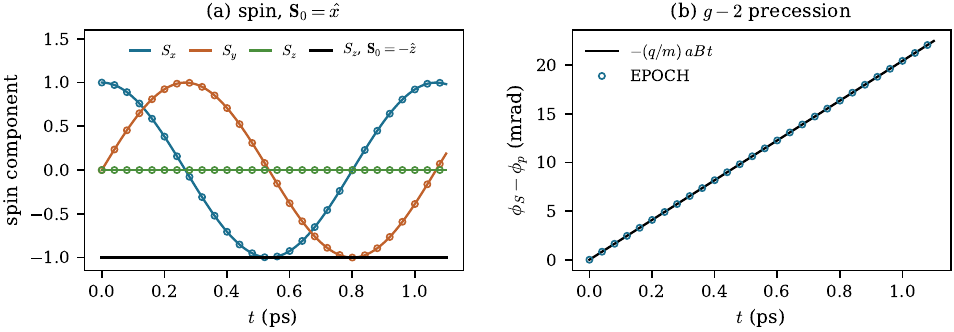}\\[4pt]
\includegraphics[width=0.72\textwidth]{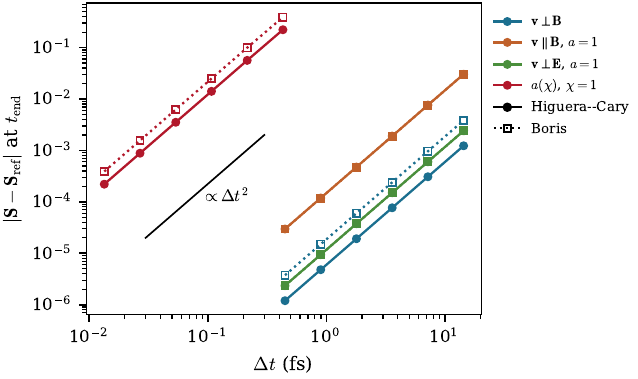}
\caption{Spin precession without quantum events (the T-BMT equation, Eq.~\eqref{eq:tbmt}) in uniform fields. (a, b) Test 1 of Table~\ref{tab:tbmt}: an electron with $\gamma=3$ gyrating in $B=100$\,T along $z$, with $\Delta t=0.45$\,fs. (a) Components of the spin $\mathbf S$ against time; lines: the reference solution; circles: EPOCH. A spin starting along $+x$ turns about $z$ at $\Omega_B=(q/m)(a+1/\gamma)B$, while one starting along $-z$ (black) stays fixed. (b) Angle $\phi_S$ of the spin in the $x$--$y$ plane minus the angle $\phi_p$ of the momentum. The momentum turns at the cyclotron frequency, so the difference isolates the anomalous part of the precession, $-(q/m)aBt$ (line): after 1.1\,ps the spin has gained 22\,mrad on the momentum, and the fitted rate agrees with theory to $2\times10^{-7}$. Bottom: error of the final spin, $|\mathbf S-\mathbf S_{\rm ref}|$, against the time step $\Delta t$ for tests 1, 2, 4, and 5 of Table~\ref{tab:tbmt}, with the Higuera--Cary (filled symbols, solid lines) and Boris (open symbols, dotted lines) pushers; tests 2 and 4 are shown with the anomalous moment set to $a=1$, and test 3, in which the spin does not move, is omitted. All converge as $\Delta t^2$ (fitted slopes $1.995$--$2.001$), so the time step that resolves the orbit also resolves the precession.}
\label{fig:tbmt}
\end{figure}

Figure~\ref{fig:tbmt} presents the simplest case, test 1. The fitted precession rate agrees with the analytic one to $2\times10^{-7}$. The remaining tests are summarised in Table~\ref{tab:tbmt} and show similar results. The null tests (spin along $\vB$ in test 1, $a=-1$ in test 2, test 3) keep the spin fixed up to round-off errors. In test 5, the ratio of the anomalous precession rates of an electron using $a(\chi_e)$ and one keeping $a=\alpha/2\pi$ is $0.48721$, against the one-loop $a(1)/a(0)=0.48719$.

Repeating the tests with time steps from $1\times$ to $32\times$ the default (Fig.~\ref{fig:tbmt}, bottom) shows that the error is second order with both pushers, so the spin update is as accurate as the particle push; the time step that resolves the orbit also resolves the precession. Finally, test 1 was repeated with $10^6$ electrons in a $1024\times1024$ periodic box on 8, 96, and 192 MPI ranks. The deviation from the reference was $1.2\times10^{-6}$ at every rank count, and a randomly polarised species kept its sorted list of $s_z$ values bit for bit, so the result does not depend on the domain decomposition.

\subsection{Radiative polarisation (Sokolov--Ternov)}
\label{sec:st}

\subsubsection{Theory}
We now add the spin-resolved NCS process to the T-BMT precession. A lepton moving in a magnetic field has slightly different emission rates depending on its spin configuration. An initially unpolarised beam therefore becomes polarised along the field: electrons antiparallel to $\vB$ and positrons parallel to it. This is the Sokolov--Ternov effect~\cite{sokolov1964}. For an ultrarelativistic lepton at constant $\gamma$ and $\chi_e$ moving perpendicular to $\vB$, the mean rest-frame spin obeys the BKS equation~\cite{baier1970,qian2025thesis}
\begin{equation}
  \frac{d\vs}{dt} = \vOmega\times\vs
   - P\left[\psi_1\vs + \psi_2(\vs\cdot\hv)\hv - \psi_3\hn\right],
  \qquad P=\frac{\alpha m c^2}{\sqrt3\,\pi\hbar\gamma},
  \label{eq:bks}
\end{equation}
where $\hv$ is the direction of motion, $\hn=\operatorname{sign}(q)\,\hat{\vB}$, and
\begin{equation}
  \psi_1=\int_0^\infty\!u''K_{2/3}(u')\,du,\quad
  \psi_2=\int_0^\infty\!u''\!\int_{u'}^\infty\!K_{1/3}(x)\,dx\,du-\psi_1,\quad
  \psi_3=\int_0^\infty\!u''K_{1/3}(u')\,du,
  \label{eq:psi's}
\end{equation}
with $u''=u^2/(1+u)^3$ and $u'=2u/(3\chi_e)$. The first term of Eq.~\eqref{eq:bks} is the T-BMT precession as in Section~\ref{sec:tbmt}. The second is due to the effect of radiation (NCS). Along $\vB$ the equation closes and has the following solution:
\begin{equation}
  s_B(t) = s_\infty + \left[s_B(0)-s_\infty\right]e^{-t/\tau},\qquad
  s_\infty=\operatorname{sign}(q)\,\frac{\psi_3}{\psi_1},\qquad
  \tau=\frac{1}{P\psi_1}.
  \label{eq:st}
\end{equation}
At low $\chi_e$ this tends to the classic Sokolov--Ternov results, $|s_\infty|=8/(5\sqrt3)=0.924$ and $1/\tau=(5\sqrt3/8)(\alpha mc^2/\hbar)\chi_e^3/\gamma$. Quantum recoil lowers $|s_\infty|$ at larger $\chi_e$ (the scaling with $\chi_e$ can be easily seen from \eqref{eq:psi's} and \eqref{eq:st}).\footnote{The prefactor $P$ printed in Eq.~(3.24) of Ref.~\cite{qian2025thesis} lacks the factor $1/\pi$; with it, the low-$\chi_e$ limits above are recovered and the curves of that reference are reproduced.}

\subsubsection{Simulation setup}

We repeat the tests of Qian's thesis~\cite{qian2025thesis} (Secs.~3.5.1 and 3.5.3 and Fig.~3.10 there). Leptons of 1\,GeV ($\gamma=1957$) move along $+x$ in a uniform field $B=2.26$\,MT along $z$, so that $\chi_e\approx1$. Radiation reaction is switched off, so $\gamma$ and $\chi_e$ stay constant and Eq.~\eqref{eq:st} applies exactly. Photon emission events are still sampled and update the lepton's spin without changing its momentum; the photon macroparticles are discarded. Pair creation is absent.

Four species, each of $4.4\times10^5$ macroparticles, run together in a periodic box for 60\,fs: unpolarised electrons and unpolarised positrons, electrons with $\vs_0=+\hat{z}$, polarised along $\vB$ and so against their equilibrium direction, and electrons with $\vs_0=+\hat{x}$, along their velocity, as in Fig.~3.10 of Ref.~\cite{qian2025thesis}.
The time step, $\Delta t=0.005$\,fs, resolves the emission: the emission probability per step is $W\Delta t\approx0.015$, where $W=3.0\times10^{15}\,\mathrm{s}^{-1}$ is the emission rate at $\chi_e=1$. Final spins are sampled stochastically, as in Qian's thesis. Theory predicts $|s_\infty|=0.8375$ and $\tau=8.21$\,fs.

\subsubsection{Results}

\begin{figure}[t]
\centering
\includegraphics[width=0.66\textwidth]{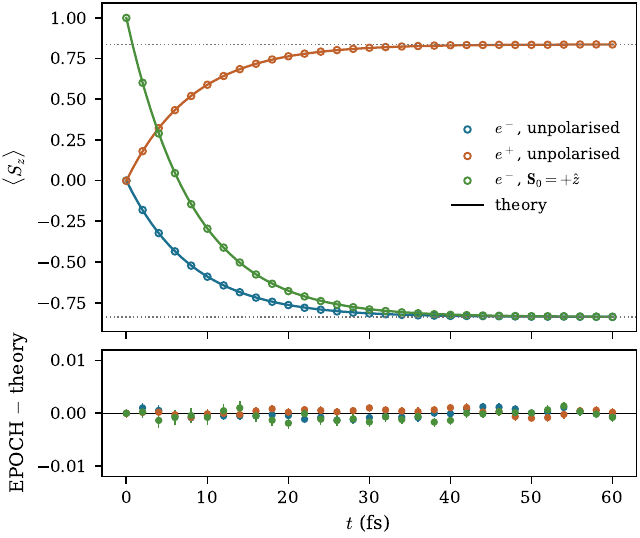}
\caption{Radiative (Sokolov--Ternov) polarisation of leptons in a uniform magnetic field, which tests the spin-dependent NCS emission rate together with the spin flips at emission and the no-emission spin evolution. Beams of $4.4\times10^5$ leptons of 1\,GeV ($\gamma=1957$) move along $x$ in $B=2.26$\,MT along $z$, so that $\chi_e=1$; radiation reaction is off, so $\gamma$ and $\chi_e$ stay constant, and the photons are discarded. Top: mean spin along the field, $\langle S_z\rangle$, against time for unpolarised electrons, unpolarised positrons, and electrons that start polarised along $+z$. Circles: EPOCH; lines: the analytic solution, Eq.~\eqref{eq:st}; dotted: the equilibrium polarisations $\pm0.8375$. Bottom: EPOCH minus theory; error bars: standard errors of the mean spin in each dump ($\approx0.0008$, Appendix~\ref{app:errors}). Electrons polarise against the field and positrons along it, with a relaxation time of $8.21$\,fs, and EPOCH follows theory within $0.002$ at all times. Compare Fig.~3.8 of Ref.~\cite{qian2025thesis}.}
\label{fig:st-relaxation}
\end{figure}

Figure~\ref{fig:st-relaxation} is the analogue of Qian's Fig.~3.8. The unpolarised electrons polarise antiparallel to $\vB$ and the positrons parallel to it, both reaching $|\langle s_z\rangle|\approx0.83$ after about 40\,fs. The electrons that start along $+\hat{z}$ depolarise, cross zero after about 6\,fs and settle at the same equilibrium. All three follow Eq.~\eqref{eq:st} to within $0.002$ at every time. Fitting Eq.~\eqref{eq:st} to each curve gives $|s_\infty|$ within $0.05\%$ and $\tau$ within $0.3\%$ of theory (see Table~\ref{tab:st}).

\begin{table}[t]
\centering
\caption{Equilibrium polarisation $s_\infty$ and relaxation time $\tau$, from fitting Eq.~\eqref{eq:st} to EPOCH's $\langle s_z\rangle(t)$, against theory ($\gamma=1957$). The fit errors are at most $0.0004$ in $s_\infty$ and $0.2\%$ in $\tau$, and should be roughly doubled because successive dumps are correlated (Appendix~\ref{app:errors}). The $\chi_e=0.1$, $0.3$, and $3$ runs use $\Delta t=0.0375$, $0.01$, and $0.0025$\,fs ($W\Delta t\approx0.015$, $0.011$, and $0.018$) and run for at least $7\tau$.}
\label{tab:st}
\small
\begin{tabular}{@{}cccccccc@{}}
\toprule
& \multicolumn{3}{c}{$s_\infty$} & & \multicolumn{3}{c}{$\tau$ (fs)} \\
\cmidrule{2-4}\cmidrule{6-8}
$\chi_e$ & $e^-$ unpol. & $e^+$ unpol. & theory & & $e^-$ unpol.
  & $e^-$, $\vs_0=+\hat z$ & theory \\
\midrule
0.1 & $-0.9040$ & $+0.9050$ & $\mp0.9048$ & & 703 & 707 & 709 \\
0.3 & $-0.8810$ & $+0.8821$ & $\mp0.8818$ & & 64.4 & 64.5 & 64.7 \\
1   & $-0.8374$ & $+0.8378$ & $\mp0.8375$ & & 8.19 & 8.20 & 8.21 \\
3   & $-0.7761$ & $+0.7753$ & $\mp0.7756$ & & 1.94 & 1.93 & 1.93 \\
\bottomrule
\end{tabular}
\end{table}

\paragraph{Other values of $\chi_e$.} Table~\ref{tab:st} repeats the test at $\chi_e=0.1$, $0.3$, and $3$ by changing $B$. The equilibrium polarisation is reproduced to $0.1\%$ and the relaxation time to $1\%$ throughout. The worst case is the unpolarised electron beam at $\chi_e=0.1$, whose $\tau$ is $0.8\%$ short. To separate this from statistical scatter and from the time step, the $\chi_e=0.1$ test was repeated with eight independent copies of each beam at $\Delta t=0.3$, $0.15$, and $0.075$\,fs ($W\Delta t\approx0.12$, $0.06$, and $0.03$), and with the exact two-state decrement of the optical depth. Averaged over the copies, $\tau/\tau_{\rm th}$ lies between $0.995$ and $0.998$ in all twelve cases, with no trend in $\Delta t$, and $s_\infty$ agrees with theory to $3\times10^{-4}$. The $0.8\%$ of the single run is therefore mostly scatter; a shortfall of about $0.3\%$, independent of the time step, remains.

\subsubsection{Arbitrary initial spin}
\label{sec:st-general}

A beam whose spin is not along $\vB$ precesses as well. All three components of $\langle\vs\rangle$ must then follow the full BKS equation~\eqref{eq:bks}, integrated along the particle trajectory.

\begin{figure}[t]
\centering
\includegraphics[width=0.66\textwidth]{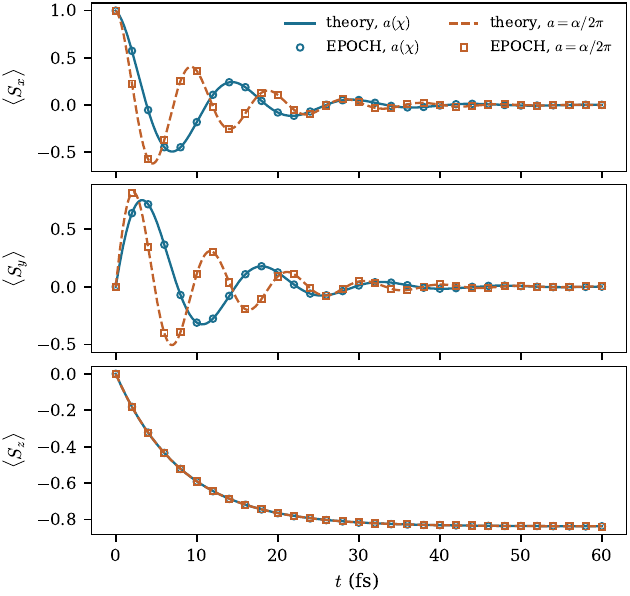}
\caption{Precession and radiative damping of a transverse spin, which tests the spin precession with the field-dependent anomalous moment together with the radiative spin evolution of Fig.~\ref{fig:st-relaxation}. Electrons in the field of Fig.~\ref{fig:st-relaxation} ($\gamma=1957$, $B=2.26$\,MT along $z$, $\chi_e=1$, radiation reaction off) start polarised along their velocity, $\mathbf s_0=+\hat x$. Shown are the three components of the mean spin against time. Lines: the BKS equation~\eqref{eq:bks} with the field-dependent moment $a(\chi_e=1)=0.49\times\alpha/2\pi$, EPOCH's default (solid), and with the constant moment $a=\alpha/2\pi$ (dashed). Symbols: EPOCH with each moment (circles: $4.4\times10^5$ electrons; squares: $2.6\times10^5$). The transverse spin precesses about $\mathbf B$ while radiation damps it and builds up $\langle S_z\rangle$; with the smaller field-dependent moment it turns once every 14.7\,fs rather than every 9.5\,fs. EPOCH follows both solutions within $0.002$, so the precession resolves which moment is used. Compare Fig.~3.10 of Ref.~\cite{qian2025thesis}.}
\label{fig:st-precession}
\end{figure}

An electron beam at $\chi_e=1$ starts polarised along its velocity ($\vs_0=+\hat{x}$; Fig.~\ref{fig:st-precession}). The spin precesses about $\vB$ while radiation damps the transverse components and builds up $s_z$. EPOCH follows the full BKS solution, all three components, to within $0.002$. Because $a(\chi_e=1)$ is about half of $\alpha/2\pi$, the spin turns once every $14.7$\,fs, against $9.5$\,fs with the constant moment. A second run with the constant moment follows that solution to within $0.002$ as well, while the two solutions differ by up to $0.77$, so the precession resolves the moment that is used. This tests the no-emission damping together with the precession of Sec.~\ref{sec:tbmt}.

A field that turns direction was also tested, as in Fig.~3.11 of Qian's thesis. Unpolarised 100\,MeV electrons at $\chi_e=0.10$ move in $B=2.26$\,MT, which turns from $z$ to $y$ at $t_1=528.6$\,fs. EPOCH follows T-BMT and BKS in all three components to within $0.007$ over 1.6\,ps; before the turn, the fit gives $s_\infty=-0.9039$ and $\tau=69.3$\,fs, against $-0.9046$ and $70.1$\,fs predicted, and eight independent copies of the beam give $\tau/\tau_{\rm th}=0.997\pm0.003$.

\subsection{Polarisation of the emitted photons}
\label{sec:photons}

We now test that the emitted photons from NCS have the correct polarisation.

\subsubsection{The classical limit}
\label{sec:sync}

At low $\chi_e$ the polarised photon spectrum must approach classical synchrotron radiation. For an unpolarised lepton, the power radiated with polarisation in the orbit plane ($\sigma$) and perpendicular to it ($\pi$) is~\cite{qian2025thesis}
\begin{equation}
  \frac{dP_{\sigma,\pi}}{dy}=\frac{9\sqrt3}{16\pi}\,P_\mathrm{cl}\,y
  \left[\int_y^\infty K_{5/3}(x)\,dx\pm K_{2/3}(y)\right],
  \qquad y=\frac{\omega}{\omega_c},
  \label{eq:sync}
\end{equation}
with $\hbar\omega_c=\tfrac32\chi_e\gamma mc^2$ and $P_\mathrm{cl}$ the classical radiated power. Integrated over $y$, the degree of linear polarisation in the orbit plane is $75\%$.

\begin{figure}[t]
\centering
\includegraphics[width=0.66\textwidth]{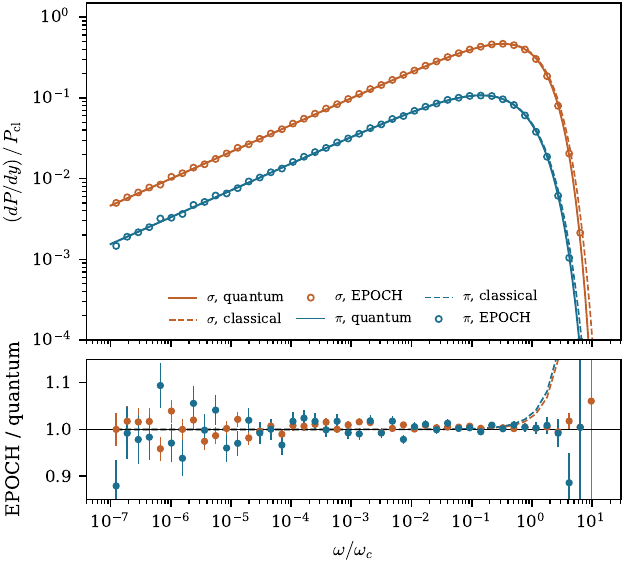}
\caption{Classical limit of the polarised photon emission (NCS). Unpolarised 1\,GeV electrons sit in a uniform magnetic field $B=22.5$\,kT ($\chi_e=0.01$) without moving, precessing, or losing energy, and emit $1.3\times10^6$ photons. Top: power spectra of the photons polarised in the orbit plane ($\sigma$, weight $(1+\xi_1)/2$) and perpendicular to it ($\pi$, weight $(1-\xi_1)/2$), normalised to the classical radiated power $P_{\rm cl}$, against $y=\omega/\omega_c$, with $\hbar\omega_c=\tfrac32\chi_e\gamma mc^2$. Circles: EPOCH; solid lines: the quantum (LCFA) spectra at $\chi_e=0.01$; dashed: the classical spectra, Eq.~\eqref{eq:sync}. Bottom: EPOCH (circles, with standard errors) and the classical spectra (dashed) divided by the quantum ones. EPOCH follows the spectra over eight decades of frequency and, near and above $\omega_c$, where recoil already lowers the quantum spectra, follows the quantum ones. Integrated over the spectrum, the degree of polarisation in the orbit plane is $74.61\pm0.10\%$, against $74.57\%$ from quantum theory and $75\%$ classically. Compare Fig.~3.9 of Ref.~\cite{qian2025thesis}.}
\label{fig:sync}
\end{figure}

In the test setting, unpolarised 1\,GeV electrons sit in a uniform $B=22.5$\,kT ($\chi_e=0.01$) without Lorentz-force motion, spin precession, radiation reaction, or spin changes at emission. The photons' energy is split into its $\sigma$ part, $(1+\xi_1)/2$, and its $\pi$ part, $(1-\xi_1)/2$.

Figure~\ref{fig:sync} shows that both spectra follow Eq.~\eqref{eq:sync} with a frequency range spanning eight orders of magnitude. Near and above $\omega_c$ the quantum spectra already fall below the classical ones at $\chi_e=0.01$, and EPOCH follows the quantum spectra there: every bin agrees with them within the statistical error (at most $2.2$ standard errors). Integrated over the spectrum, the degree of polarisation in the orbit plane is $74.61\pm0.10\%$ (standard error), against $74.57\%$ from quantum theory and $75\%$ classically.

\subsubsection{Comparison with Ptarmigan}
\label{sec:ptarmigan}

The second benchmark of the photon polarisation is the Monte Carlo code Ptarmigan~\cite{blackburn2023}, which resolves the photon polarisation in emission but has no lepton spin. To reproduce this model, EPOCH averages emission over the lepton's spin and leaves that spin unchanged. As in Qian's Sec.~3.5.4, unpolarised 5\,GeV electrons collide head-on with a circularly polarised laser pulse ($a_0=64$ in each component, $\lambda=0.8\,\mu$m, 40\,fs FWHM in intensity). The collision is radiation-dominated: each electron emits about 85 photons, at $\chi_e$ up to 3.8, and keeps only $1.4\%$ of its energy. Both codes use a plane wave; Qian's laser was focused to $w_0=32\,\mu$m on a beam of radius $4.8\,\mu$m, which is close to a plane wave. Ptarmigan~1.6.1 ran $10^5$ electrons and EPOCH 245\,760, in four runs whose electrons draw from different random seeds.

\begin{figure}[t]
\centering
\includegraphics[width=\textwidth]{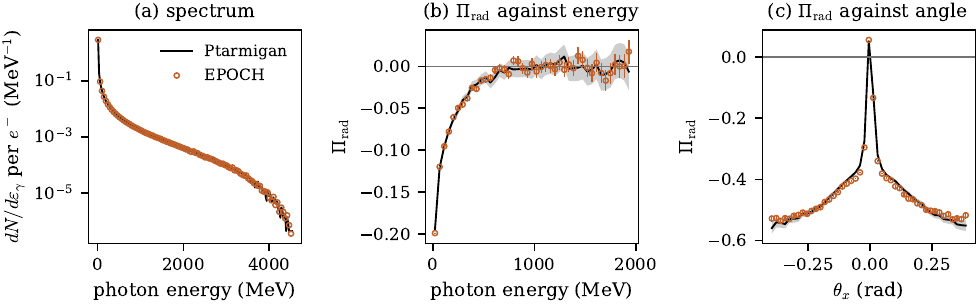}
\caption{Polarisation of the photons emitted in a radiation-dominated collision: EPOCH against the Monte Carlo code Ptarmigan~\cite{blackburn2023}, which resolves the photon polarisation but not the lepton spin. Unpolarised 5\,GeV electrons collide head on with a circularly polarised plane-wave pulse ($a_0=64$ in each component, $\lambda=0.8\,\mu$m, 40\,fs FWHM in intensity); each electron emits about 85 photons, at $\chi_e$ up to $3.8$. (a) Photon energy spectrum per electron. (b, c) Degree of radial linear polarisation $\Pi_{\rm rad}$ of the photons in the strip $|\theta_y|<0.02$\,rad, against photon energy (b) and against $\theta_x$ (c), where $\theta_x$ and $\theta_y$ are the emission angles in the two transverse directions. $\Pi_{\rm rad}$ is the degree of linear polarisation along the radial direction of the photon's transverse momentum: $+1$ for polarisation along it and $-1$ for polarisation along the azimuthal direction. Bins with fewer than 2000 photons in either code are omitted; the error bars are EPOCH's standard errors, $\sqrt{(1-\Pi_{\rm rad}^2)/N}$ for $N$ photons in the bin (App.~\ref{app:errors}), and the grey band is Ptarmigan's. The photon numbers differ by $0.4\%$, and the polarisations agree within $0.034$ in every bin.}
\label{fig:ptarmigan-pol}
\end{figure}

Figure~\ref{fig:ptarmigan-pol} compares the two codes. EPOCH emits $84.66$ photons per electron against Ptarmigan's $84.98$ ($-0.4\%$), with mean energies of $58.3$ and $58.1$\,MeV. The final electrons keep $69.0$ and $68.0$\,MeV. The degree of polarisation agrees against both energy and angle (Fig.~\ref{fig:ptarmigan-pol}b,c): every bin agrees to within $0.02$ plus four standard errors of the difference (the two codes' errors added in quadrature), and within two standard errors in 42 of the 43 energy bins and in 36 of the 45 angle bins. The largest difference is $0.024$ against energy and $0.034$ against angle. Against angle, fewer bins lie within two standard errors than the $95\%$ expected from statistics alone, so a residual difference of up to about $0.03$ cannot be excluded.

\subsection{Benchmarks against published simulations}
\label{sec:published}

The tests so far use idealised fields. Following Qian's thesis (Secs.~3.5.5 and 3.5.6 there), we now repeat simulations of experimentally accessible set-ups, a lepton beam colliding with a laser pulse, from five recent papers. Together they test the spin- and polarisation-resolved emission and pair creation, and their coupling to the spin precession.

\paragraph{Common set-up.} The papers used 3D Monte Carlo particle tracking, except Seipt \emph{et al.} (a kinetic solver). The runs here are 2D, as were Qian's. The laser enters at $x_\mathrm{min}$, runs along $+x$, and is focused (a 2D Gaussian beam) where it meets the centre of the electron beam. The beams are test particles (negligible density) with the stated energy spread and divergence. Pulse durations are FWHM of the intensity, and $a_0=eE_0/(mc\omega)$ refers to each field component. Each paper's other parameters are used as stated.

\paragraph{Errors.} Values quoted with $\pm$, and error bars, are EPOCH's statistical standard errors, which come from the finite number of macroparticles (App.~\ref{app:errors}). They do not include the systematic differences between EPOCH's set-up and a paper's, such as parameters that a paper does not state; the papers quote no errors. A comparison is therefore judged against the likely size of these systematic differences, typically several per cent, and not against the statistical error alone.

\paragraph{Model variants.} Some published models omit particular effects, so the comparison runs reproduce those choices. Where photon polarisation is omitted, emission and pair creation are averaged over it. Emission can leave the lepton spin unchanged while retaining the spin-dependent rate and the no-emission spin evolution~\cite{li2022}, and the anomalous moment can be set to zero ($g=2$).

\subsubsection{Beam splitting by an elliptically polarised laser}
\label{sec:elliptical}

Li \emph{et al.}~\cite{li2019} polarise an electron beam with a slightly elliptical pulse. Electrons are polarised along the rest-frame magnetic field, which is correlated with the half cycle in which they emit, and the ellipticity turns this into a correlation between spin and deflection along the minor axis. The pulse has $a_0=100$ along the major axis, ellipticity $0.05$, $\lambda=1\,\mu$m, a duration of 5 cycles, and $w_0=5\,\mu$m. The 4\,GeV beam has $6\%$ energy spread, $0.3$\,mrad divergence, a radius of $1\,\mu$m, and a length of $5\,\mu$m. The minor axis lies in the simulation plane ($y$), and the beam propagates along $z$.

\begin{figure}[t]
\centering
\includegraphics[width=\textwidth]{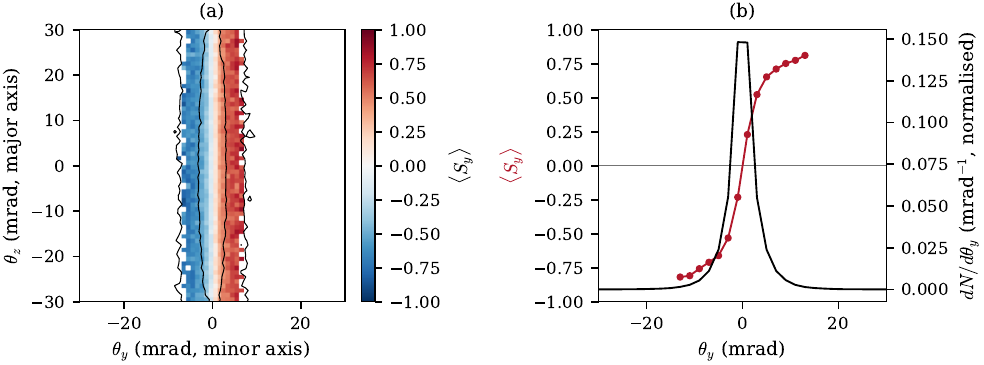}
\caption{Spin-dependent splitting of an electron beam by a slightly elliptically polarised laser, after Li \emph{et al.}~\cite{li2019}. An unpolarised 4\,GeV electron beam ($6\%$ energy spread, $0.3$\,mrad divergence, radius $1\,\mu$m, length $5\,\mu$m) collides head on with a laser pulse of $a_0=100$ along the major axis, ellipticity $0.05$, $\lambda=1\,\mu$m, duration 5 cycles, and waist $w_0=5\,\mu$m. Electrons are polarised along the rest-frame magnetic field when they emit, and the ellipticity turns this into a correlation between spin and deflection along the minor axis. The deflection angles $\theta_y$ and $\theta_z$ are measured from the beam axis along the minor and major axes, and $S_y$ is the spin component along the minor axis. (a) Mean spin $\langle S_y\rangle$ against $\theta_y$ and $\theta_z$, with contours of the electron density at $10^{-2}$ and $10^{-1}$ of its maximum; bins with fewer than 50 electrons are blank. (b) $\langle S_y\rangle$ (red) and the angular distribution $dN/d\theta_y$ (black) against $\theta_y$; bins holding less than $0.2\%$ of the electrons are not shown, and the error bars (standard errors, App.~\ref{app:errors}) are mostly smaller than the symbols. The beam splits by spin: electrons deflected to $\theta_y>0$ and $\theta_y<0$ have $\langle S_y\rangle=+0.38$ and $-0.39$, against $\pm0.34$ from Li \emph{et al.}, while the whole beam stays unpolarised. Compare Fig.~3.15 of Ref.~\cite{qian2025thesis} and Fig.~2 of Ref.~\cite{li2019}.}
\label{fig:elliptical}
\end{figure}

The beam splits by spin (Fig.~\ref{fig:elliptical}): electrons deflected to $\theta_y>0$ and $\theta_y<0$ have $\langle s_y\rangle=+0.38$ and $-0.39$, against $\pm0.34$ reported by Li \emph{et al.}; the whole beam stays unpolarised ($-0.002$). The spin pattern depends on $\theta_y$ only: along the major axis, where the beam spreads much further, it is uniform (Fig.~\ref{fig:elliptical}a). The polarisation grows with $|\theta_y|$ and reaches $0.82$ (Li and Qian: about $0.8$). The outer $10\%$ and $5\%$ of the beam on either side are polarised to $0.69$ and $0.74$, against Li's $0.65$ and $0.71$.

Radiative polarisation, rotated by the anomalous moment, also transfers helicity from a circularly polarised laser to an unpolarised beam~\cite{li2022}. For their parameters ($a_0=100$ in each component, 1\,GeV electrons), EPOCH gives a longitudinal polarisation, the mean component of the rest-frame spin along the momentum, $P_\parallel=\langle\mathbf s\cdot\hat{\mathbf p}\rangle$, of $|P_\parallel|=2.71\pm0.11\%$, against their $2.65\%$. Our laser has positive helicity (its photons' spin points along its direction of propagation), and $P_\parallel$ is negative. Li \emph{et al.} describe their laser as right-handed without giving its field, and report a positive $P_\parallel$. Right-handed means positive helicity in the particle-physics convention but negative helicity in the optics convention, and reversing the helicity reverses $P_\parallel$, by parity. The two results therefore agree if their laser has negative helicity, and we compare only the magnitudes. With $g=2$ it is $0.10\pm0.11\%$, and without spin flips at emission it changes sign, as Li \emph{et al.} find.

\subsubsection{Polarised positrons from polarised electrons}
\label{sec:positrons}

A longitudinally polarised electron beam radiates circularly polarised photons, and in a circularly polarised laser these decay into longitudinally polarised pairs. Li \emph{et al.}~\cite{li2020positron} use $a_0=100$ in each component, $\lambda=1\,\mu$m, a duration of 5 cycles and $w_0=5\,\mu$m, and a 10\,GeV beam fully polarised along its velocity, with $6\%$ energy spread, $0.2$\,mrad divergence, a transverse rms size of $0.6\,\mu$m, and a length of $6\,\mu$m. The run chains the helicity transfer of NCS into NBW.

\begin{figure}[t]
\centering
\includegraphics[width=0.58\textwidth]{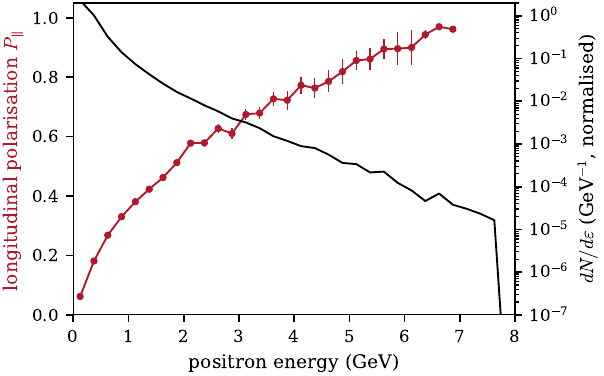}
\caption{Polarised positrons from the helicity transfer of a longitudinally polarised electron beam, after Li \emph{et al.}~\cite{li2020positron}. A 10\,GeV electron beam fully polarised along its velocity ($6\%$ energy spread, $0.2$\,mrad divergence, transverse rms size $0.6\,\mu$m, length $6\,\mu$m) collides head on with a circularly polarised laser ($a_0=100$ in each component, $\lambda=1\,\mu$m, duration 5 cycles, $w_0=5\,\mu$m). The electrons emit circularly polarised photons (NCS), which decay into longitudinally polarised pairs in the laser (NBW). Red: longitudinal polarisation $P_\parallel=\langle\mathbf s\cdot\hat{\mathbf p}\rangle$ of the positrons, the mean component of their rest-frame spin along their momentum, against positron energy; error bars are standard errors of the bin means (App.~\ref{app:errors}). Black (right axis): normalised positron energy spectrum. $P_\parallel$ grows with energy, to $0.89$ on average above 5\,GeV. For positrons selected by angle or by energy, EPOCH's $P_\parallel$ agrees with Li \emph{et al.}'s within $0.01$, except above 6\,GeV, where the difference is $0.03$. Compare Fig.~3.22 of Ref.~\cite{qian2025thesis} and Fig.~2 of Ref.~\cite{li2020positron}.}
\label{fig:positrons}
\end{figure}

The positron polarisation grows with energy and approaches unity at the highest energies (Fig.~\ref{fig:positrons}): it is $0.89$ on average above 5\,GeV. Li \emph{et al.} quote the polarisation of positrons within a cone around the axis; within 5, 10, and 20\,mrad EPOCH gives $0.479\pm0.009$, $0.456\pm0.004$, and $0.389\pm0.002$, against their $48.3\%$, $46.0\%$, and $38.7\%$. They also select by energy: above 2, 4, and 6\,GeV EPOCH gives $P_\parallel=0.633\pm0.005$, $0.815\pm0.013$, and $0.947\pm0.018$, with $0.018$, $0.0017$, and $1.4\times10^{-4}$ positrons per electron, against their $0.625$, $0.819$, and $0.92$, and $0.019$, $0.002$, and $1.5\times10^{-4}$. The total yield is higher, $1.78$ positrons per electron against their $1.17$, and the excess is in positrons below 2\,GeV. The cause of the low-energy excess is not known. The first step of the chain was checked separately against the companion paper~\cite{li2020gamma} ($a_0=50$, linearly polarised laser, no pairs): the $\gamma$ rays have $|\xi_2|=81.5\%\pm0.4\%$, $94.8\%\pm0.4\%$, and $98.6\%\pm0.1\%$ at 6, 8, and 9.5\,GeV, against their $81\%$, $94\%$, and $99\%$ at about 6, 8, and 10\,GeV.

\subsubsection{Polarised QED cascades}
\label{sec:cascades}

Seipt \emph{et al.}~\cite{seipt2021,seipt2022} computed QED cascades in a rotating electric field, $\vE=E_0(\cos\omega t,\allowbreak\sin\omega t,0)$ with $\hbar\omega=1.55$\,eV, with a spin- and polarisation-resolved kinetic solver. The cascade tests the interplay of emission, pair creation, and particle motion over several generations; it is also a test in which photon polarisation changes a growth rate. EPOCH applies the field as an external field. Photons are $\parallel$- or $\perp$-polarised in or perpendicular to the plane of the field. As in their work, we count the spins along $+z$ with ``up'' and ``down'' along and against $+z$.

\begin{figure}[t]
\centering
\includegraphics[width=\textwidth]{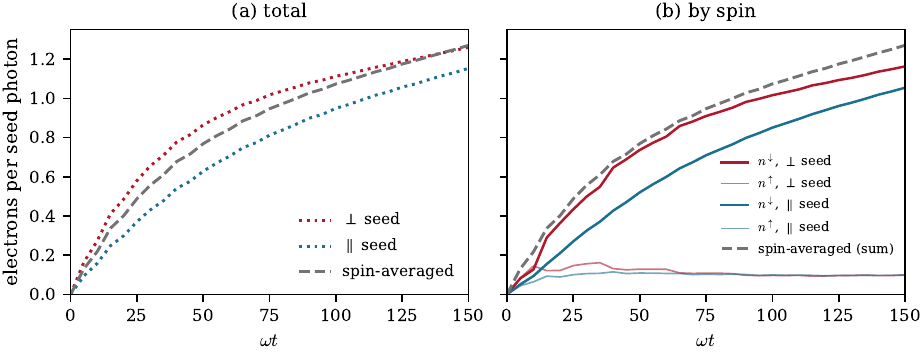}
\caption{QED cascades seeded by polarised photons, after Seipt \emph{et al.}~\cite{seipt2021,seipt2022}. A rotating electric field $\mathbf E=E_0(\cos\omega t,\sin\omega t,0)$, with $\hbar\omega=1.55$\,eV and $a_0=eE_0/(mc\omega)=400$, is applied as an external field to $20\,480$ seed photons of momentum $1000\,mc$, polarised perpendicular ($\perp$, along $z$) or parallel ($\parallel$) to the $x$--$y$ plane of the field. Plotted is the number of electrons created per seed photon against $\omega t$. (a) All electrons, for $\perp$ (red dotted) and $\parallel$ (blue dotted) seeds and for a spin-averaged simulation (grey dashed). (b) Electrons with spin down ($n^\downarrow$, thick) and up ($n^\uparrow$, thin) along $z$, for each seed; dashed: the spin-averaged simulation. Seeds polarised perpendicular to the field plane create pairs faster ($0.58$ against $0.37$ electrons per seed at $\omega t=25$), the difference shrinks as the seeds are used up, and most electrons are created with spin down, all as in Ref.~\cite{seipt2021} within the accuracy of reading its figures. Compare Fig.~5 of Ref.~\cite{seipt2021}, with its right panel corrected in Ref.~\cite{seipt2022}, and Fig.~3.26 of Ref.~\cite{qian2025thesis}.}
\label{fig:cascade-photon}
\end{figure}

The cascade yields carry no error bars: their fluctuations come from whole sub-cascades rather than from independent particles, which the standard error of App.~\ref{app:errors} does not describe. The spread of the fitted growth rates over fitting windows is quoted instead. The paper's \cite{seipt2021} values here and below were read from its figures by eye.

\paragraph{Photon seed.} Figure~\ref{fig:cascade-photon} starts the cascade with 20\,480 photons of 1000\,$mc$, polarised in or perpendicular to the field plane, at $a_0=400$. Photons polarised perpendicular to the plane create pairs faster: at $\omega t=25$ they have produced $0.58$ electrons per seed against $0.37$, as in the paper (about $0.6$ and $0.4$). As the seed photons are used up, the difference shrinks, and at $\omega t=150$ the yields are $1.26$, $1.15$, and $1.27$ for $\perp$, $\parallel$, and spin-averaged, again as in the paper. Resolved by spin, $\perp$ seeds have produced $0.43$ down and $0.15$ up electrons per seed at $\omega t=25$, and $\parallel$ seeds $0.27$ and $0.10$; the paper shows about $0.45$ and $0.15$, and $0.25$ and $0.1$. Later the up electrons settle at $0.10$ per seed for both seeds, again as in the paper.

A cascade seeded by 81\,920 unpolarised electrons at rest at $a_0=600$ tests the growth rate. Fitted over any window within $30\le\omega t\le85$, the spin-averaged cascade grows $9$--$12\%$ faster than the polarised one, against $8\%$ in the paper. Here one in ten emitted photons was retained with ten times its parent's weight. Keeping every photon instead, with 20\,480 seeds, gives $12\%$ ($11$--$14\%$ over the same windows), so this sampling does not cause the difference from the paper's value.

\subsection{Linear Breit--Wheeler}
\label{sec:val-lbw}

To test the polarisation- and spin-resolved LBW (Secs.~\ref{sec:LBW-phys} and~\ref{sec:LBW-code}), we check the polarisation-resolved cross-section, the pair angles and spins, collisions in a moving centre-of-momentum frame, the no-transition evolution of the unconverted photons, and, in a laser--solid interaction, the coupling to photon emission.

\paragraph{Common set-up.} The single-collision and photon-gas tests use a 2D periodic box without fields, with emission and NBW off, the LBW polarisation switched on, and immobile pair species, so that the pairs keep their creation momenta. Unconverted photons get the default no-transition update of Sec.~\ref{sec:LBW-code} unless stated otherwise. The collision-rate amplification is chosen for $10^4$--$10^5$ events per run and changes the photon depletion by at most $0.3\%$. All runs use two MPI ranks.

\subsubsection{Single collisions}

Two monoenergetic photon beams of equal energy collide head on, so the centre-of-momentum frame is the laboratory frame. Five channels are run: unpolarised, linearly polarised parallel and perpendicular, and equal and opposite helicities. For the total cross-section, $C_{\rm LBW}=1.01$--$10$ (45 runs of $1.0$--$2.4\times10^4$ events). Both photon beams fill the periodic box with number density $10^{30}$\,m$^{-3}$, and the cross-section follows from the total weight $W$ of the pairs created in a time $T$: $\sigma=W/(2c\,n_an_b\,A\,T)$, with $A$ the area of the box and $n_an_b$ averaged over the run (the beams are depleted by less than $0.3\%$). For the pair angles and spins, $C_{\rm LBW}=1.4$ and $4$ (16 runs of $3$--$7\times10^5$ pairs), with the pair spins assigned in both the mean and collapse modes. The references are Breit and Wheeler's unpolarised cross-section~\cite{breitwheeler1934}, Eq.~(12) of Song and Sheng~\cite{songsheng2025} for linearly polarised photons, and, from Zhao \emph{et al.}~\cite{zhao2023}, Eqs.~(A4) and (A5) for the helicity terms of the total cross-section, Eq.~(24) for the azimuthal distribution, and Eq.~(11) with Appendix~B for the pair helicities.

\begin{figure}[tbp]
\centering
\includegraphics[width=0.6\textwidth]{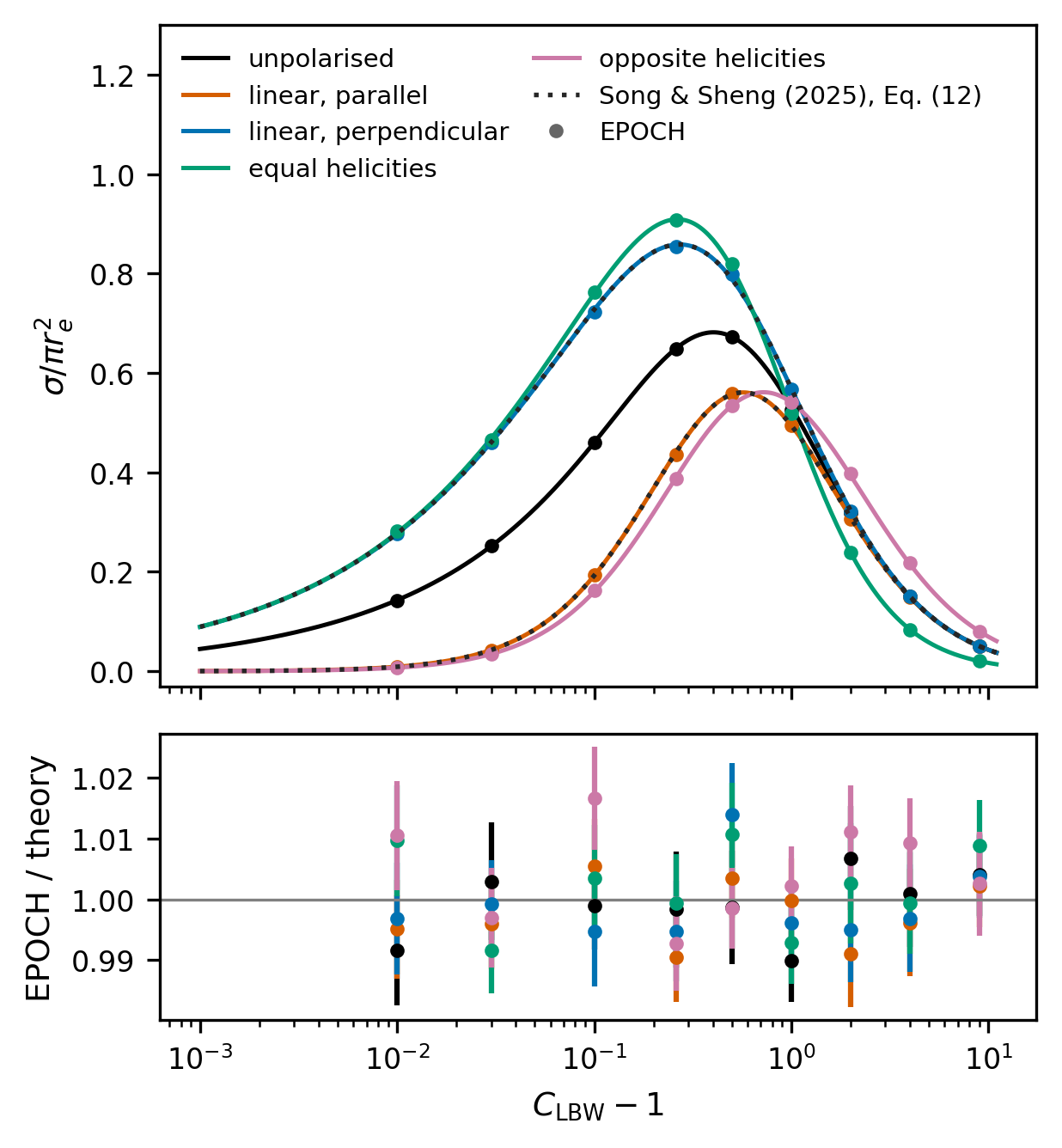}\\
\includegraphics[width=\textwidth]{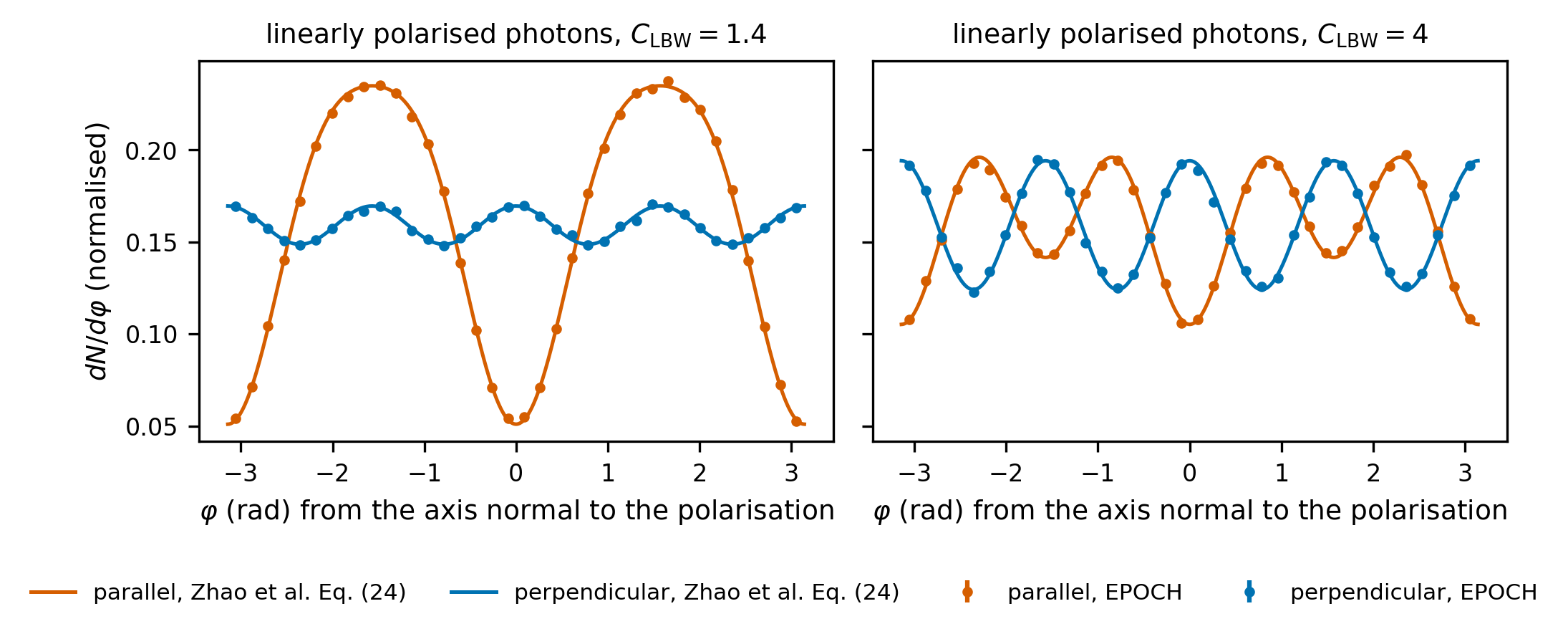}
\caption{Linear Breit--Wheeler (LBW) pair creation in single head-on collisions of two monoenergetic photon beams of equal energy, so that the centre-of-momentum (CM) frame is the laboratory frame; $C_{\rm LBW}mc^2$ is each photon's energy in that frame. Both beams fill a periodic 2D box at a density of $10^{30}\,\mathrm{m^{-3}}$. Top: total cross-section $\sigma/\pi r_e^2$ against $C_{\rm LBW}-1$ for five polarisation channels (unpolarised; linearly polarised, parallel and perpendicular; equal and opposite helicities), and below it the ratio of EPOCH to theory. Circles: EPOCH (45 runs of $1.0$--$2.4\times10^4$ pair-creation events), with standard errors. Solid lines: Eq.~\eqref{eq:lbw-total}, which is Breit and Wheeler's cross-section~\cite{breitwheeler1934} for unpolarised photons and agrees with Zhao \emph{et al.}~\cite{zhao2023} for the two helicity channels. Dotted lines: Eq.~(12) of Song and Sheng~\cite{songsheng2025} for linearly polarised photons, drawn on top of the solid lines for the parallel and perpendicular channels, with which they coincide. All 45 cross-sections agree with theory within $1.7\%$. Bottom: azimuthal distribution $dN/d\varphi$ of the electrons for linearly polarised photons, parallel and perpendicular, at $C_{\rm LBW}=1.4$ (left) and $4$ (right), against Eq.~(24) of Ref.~\cite{zhao2023} ($3$--$7\times10^5$ pairs per run). The azimuth $\varphi$ about the collision axis is measured from the axis normal to the polarisation; the positrons, at $\varphi+\pi$, have the same distribution. As predicted, parallel polarisations give a strong $\cos2\varphi$ modulation at $C_{\rm LBW}=1.4$, while perpendicular ones give only a $\cos4\varphi$ modulation.}
\label{fig:lbw-single}
\end{figure}

\begin{figure}[t]
\centering
\includegraphics[width=\textwidth]{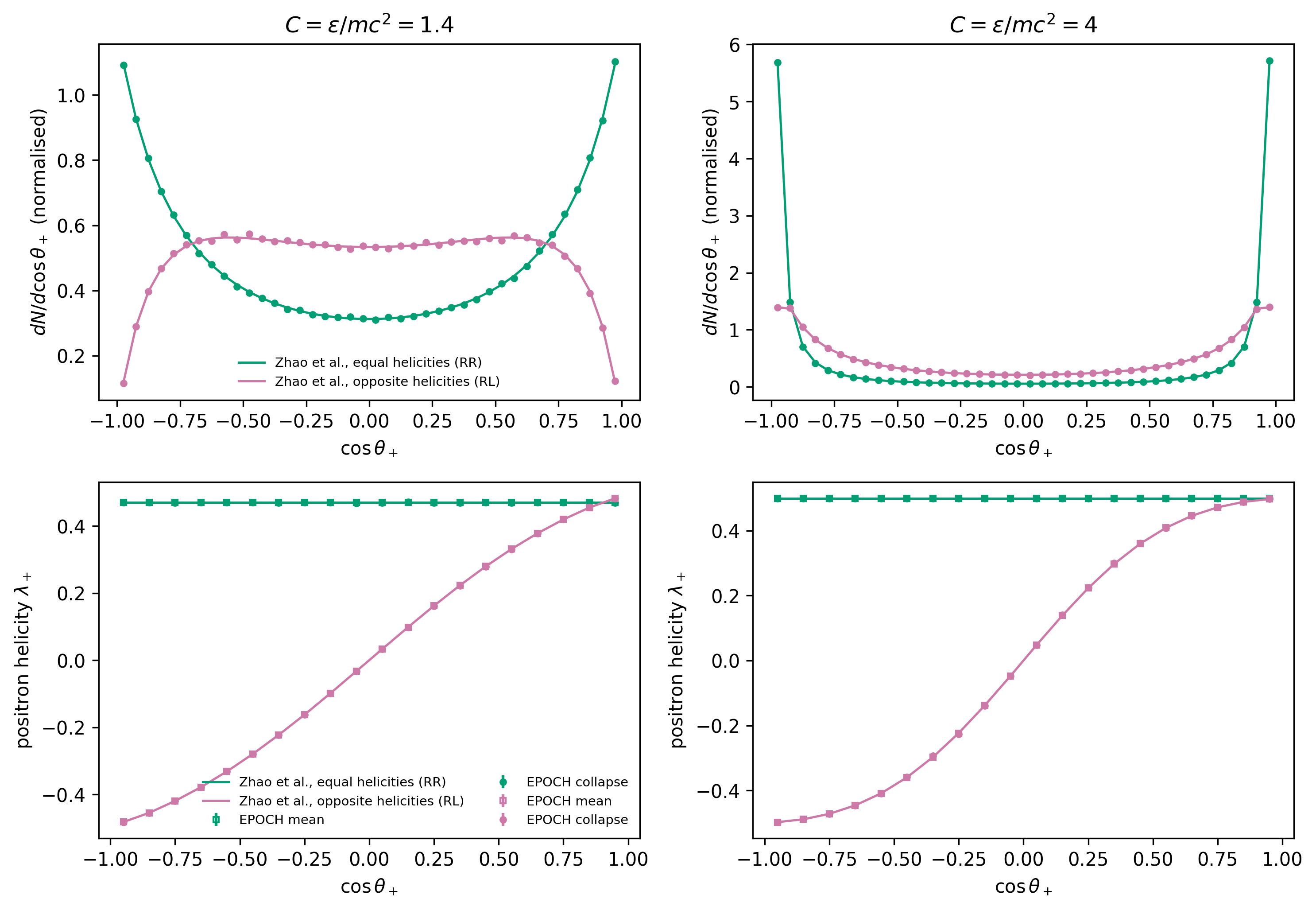}
\caption{Pair angles and positron helicity in LBW for circularly polarised photons of equal (RR) and opposite (RL) helicities, in the head-on collisions of Fig.~\ref{fig:lbw-single}, at $C_{\rm LBW}=1.4$ (left) and $4$ (right); $\varepsilon$ in the panel titles is the photon energy in the centre-of-momentum frame, so $C=C_{\rm LBW}=\varepsilon/mc^2$. Top: distribution $dN/d\cos\theta_+$ of the positron's polar angle $\theta_+$ from the first photon's direction. Bottom: positron helicity $\lambda_+=\tfrac12\langle\mathbf s_+\cdot\hat{\mathbf p}_+\rangle$, half the mean spin component along the positron's momentum, against $\cos\theta_+$, with the pair spins assigned as mean states (squares) or by the collapse scheme (circles, mostly hidden behind the squares). Lines: Zhao \emph{et al.}~\cite{zhao2023}, Appendix~B. Symbols: EPOCH, $3$--$7\times10^5$ pairs per run. Equal helicities concentrate the positrons along the collision axis more strongly and give an almost constant helicity, whereas for opposite helicities the positron helicity changes sign with $\cos\theta_+$. EPOCH follows theory in both distributions and with both spin schemes.}
\label{fig:lbw-circular}
\end{figure}

All 45 cross-sections agree with theory within $1.7\%$ and $2.0$ standard errors, with a chi-square statistic of $\chi^2=30.5$ for 45 runs (Fig.~\ref{fig:lbw-single}, top). Linearly polarised photons modulate the pair azimuth (Fig.~\ref{fig:lbw-single}, bottom): parallel photons give a $\cos2\varphi$ term, with a Fourier amplitude $A_2=-0.578$ at $C_{\rm LBW}=1.4$ as Eq.~(24) of Ref.~\cite{zhao2023} predicts, while perpendicular photons give only $\cos4\varphi$. Over all channels, the amplitudes $A_2$ and $A_4$ have $\chi^2=30$ for 32 values. The polar distributions have $\chi^2=625$ for 640 bins. In mean mode every stored spin equals the analytic mean state to $3\times10^{-12}$; in collapse mode the spins are unit vectors whose averages reproduce the same helicities (largest deviation of a run mean $1.8$ standard errors over 60 values, and $\chi^2=4975$ for 5004 bins; Fig.~\ref{fig:lbw-circular}). Song and Sheng's angular maps (their Fig.~4) are reproduced with $\chi^2=1086$ and $1051$ for about 1080 bins, once their ``1.3\,MeV'' is read as the centre-of-momentum energy ($C_{\rm LBW}=1.272$), the only value at which their figure's ranges match their own formulas.

\paragraph{Moving centre-of-momentum frame.} In the tests above the centre-of-momentum frame is the laboratory frame. To test the transformations between them, two further geometries are run at $C_{\rm LBW}=1.4$ and $4$ with six photon states (unpolarised, two linear, two circular, and a partly polarised pair): head-on photons of $10\,C_{\rm LBW}$ and $C_{\rm LBW}/10$ in units of $mc^2$ ($\gamma_{\rm CM}=5.05$), and an oblique collision of a photon of momentum $20\,mc$ along $x$ with one arriving from $(-1/2,1/2,1/\sqrt2)$, whose polarisation axes are tilted against the boost ($\gamma_{\rm CM}=7.2$ and $2.6$). The reference evaluates the two tree diagrams directly in the laboratory frame, with the photon polarisations and the lepton spins defined there, and integrates over the pair angles; it uses none of EPOCH's frame transformations. The 32 cross-sections, with $\sigma/\sigma_0$ from $0.64$ to $1.37$, agree within $0.35\%$ ($\chi^2=21.0$ for 32 runs), the laboratory energy spectra of the leptons with $\chi^2=586$ for 640 bins, and their laboratory helicities with $\chi^2=573$ for 520 bins (electrons) and $618$ for 600 (positrons). The helicity correlation $\langle h_-h_+\rangle$ in the laboratory frame is the part each scheme keeps (Sec.~\ref{sec:LBW-code} and Fig.~\ref{fig:lbw-correlation}); for unpolarised and linearly polarised photons in the head-on geometry the collapsed spins lie along $\hat N$, normal to both momenta, so EPOCH's $\langle h_-h_+\rangle$ vanishes, against about $-0.6$ for the joint state.

\subsubsection{Dichroism of the unconverted photons}
\label{sec:val-lbw-dichroism}

The no-transition evolution of Eq.~\eqref{eq:no-transition-lbw} has no counterpart in other codes, so it is tested against the radiative-transfer equation for a dichroic medium~\cite{chandrasekhar1960,maisheev1997}. Five thin probe beams (unpolarised, circular, linear at $45^\circ$, and linear parallel and perpendicular to $y$) cross a dense photon beam that is linearly polarised along $y$, at $C_{\rm LBW}=1.1$ ($\sigma_L/\sigma_0=-0.58$), up to a mean optical depth $\tau=4$. The reference integrates the transfer equation with the dense beam's measured Stokes vector. Both the reference and EPOCH omit the coherent part of forward light-by-light scattering (Sec.~\ref{sec:no-transition-phys}), so this is a test of the dichroic filter alone. For a constant, fully polarised dense beam, the coherent part would rotate the Stokes vectors of the circular and $45^\circ$ probes about the $\xi_1$ axis by about $0.86$\,rad at $\tau=4$, mixing $\xi_2$ and $\xi_3$. It would not change the surviving fractions or the other three probes. The default (step) scheme and the candidate scheme of Sec.~\ref{sec:LBW-code} are each run with amplification factors 1 and 50, and once with the update switched off.

\begin{figure}[t]
\centering
\includegraphics[width=\textwidth]{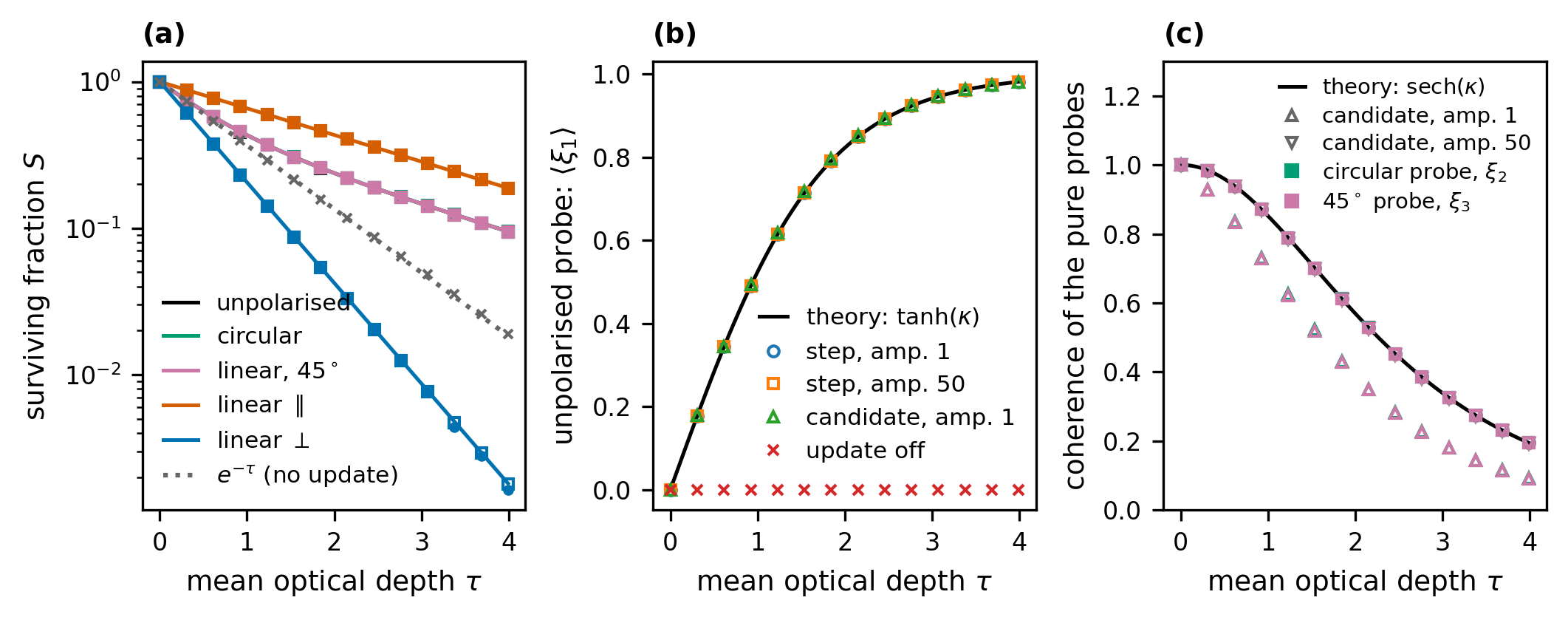}
\caption{Dichroism of photons that have not converted in LBW, which tests the no-transition update. Five thin probe beams (unpolarised, circularly polarised, linearly polarised at $45^\circ$, and linearly polarised parallel and perpendicular to $y$) cross head on a dense photon beam linearly polarised along $y$, at $C_{\rm LBW}=1.1$ ($\sigma_L/\sigma_0=-0.58$), up to a mean optical depth $\tau=4$. All panels are plotted against $\tau$, and $\kappa=|\sigma_L/\sigma_0|\,\tau$. (a) Surviving fraction of the five probes. Lines: the radiative-transfer equation for a dichroic medium. Filled and open symbols: EPOCH with the step scheme at collision-rate amplification factors 1 and 50. The dotted line, $e^{-\tau}$, is the result without the no-transition update, and the crosses are EPOCH's unpolarised probe with the update switched off. (b) Mean Stokes parameter $\langle\xi_1\rangle$ of the unpolarised probe, which polarises as $\tanh\kappa$. (c) Coherence of the pure probes, $\xi_2$ of the circular probe and $\xi_3$ of the $45^\circ$ probe, which decays as $\operatorname{sech}\kappa$; the triangles are the candidate scheme. With the step scheme, EPOCH follows the transfer equation within $0.003$ in the surviving fractions and $1.7\times10^{-4}$ in the Stokes vectors, at both amplification factors. The candidate scheme over-damps the coherences without amplification. The update matters: at $\tau=4$ the unpolarised probe keeps $9.5\%$ of its photons, five times more than without it.}
\label{fig:lbw-dichroism}
\end{figure}

With the step scheme, the surviving fractions agree with the transfer equation within $0.003$ (at most $1.7$ standard errors at amplification 1), the mean Stokes vectors within $1.7\times10^{-4}$ at every dump, and pure probes stay pure to $4\times10^{-13}$ (Fig.~\ref{fig:lbw-dichroism}). The unpolarised probe polarises as $\tanh\kappa$ and the coherences decay as $\operatorname{sech}\kappa$, at both amplifications. The candidate scheme gives the right populations (within $0.004$) but over-damps the coherences without amplification: the circular probe keeps $\xi_2=0.093$ at $\tau=4$, against $0.195$; at amplification 50 it gives $0.193$. With the update switched off the probes decay as $e^{-\tau(1+\mathbf a\cdot\boldsymbol\xi_0/\sigma_0)}$ with their initial Stokes vectors $\boldsymbol\xi_0$ unchanged. The effect is large: the unpolarised probe keeps $9.5\%$ of its photons at $\tau=4$, against $1.9\%$ without the update, an effective opacity $0.59$ times the unpolarised one, as Böttcher pointed out for astrophysical $\gamma\gamma$ absorption~\cite{bottcher2014}.

\subsubsection{Planck photon gas}

An isotropic Planck photon gas tests all collision angles and energies, unequal macroparticle weights, and the pairing within one species. The gas is loaded from a file at temperatures $T=100$\,keV--$10$\,MeV, with $409\,600$ photons at a density of $10^{30}\,\mathrm{m}^{-3}$, so that depletion is negligible. The references are Weaver's rate~\cite{weaver1976} with a direct quadrature, and the lepton spectrum of Böttcher and Schlickeiser~\cite{bottcherschlickeiser1997}, their Eq.~(23).\footnote{Song \emph{et al.}~\cite{song2024} print Weaver's rate, their Eq.~(5), with the factor $1+\delta_{12}$ evaluated with $\delta_{12}=2$; $\delta_{12}=1$, for a single species, reproduces their own Fig.~1.}

\begin{figure}[t]
\centering
\includegraphics[width=\textwidth]{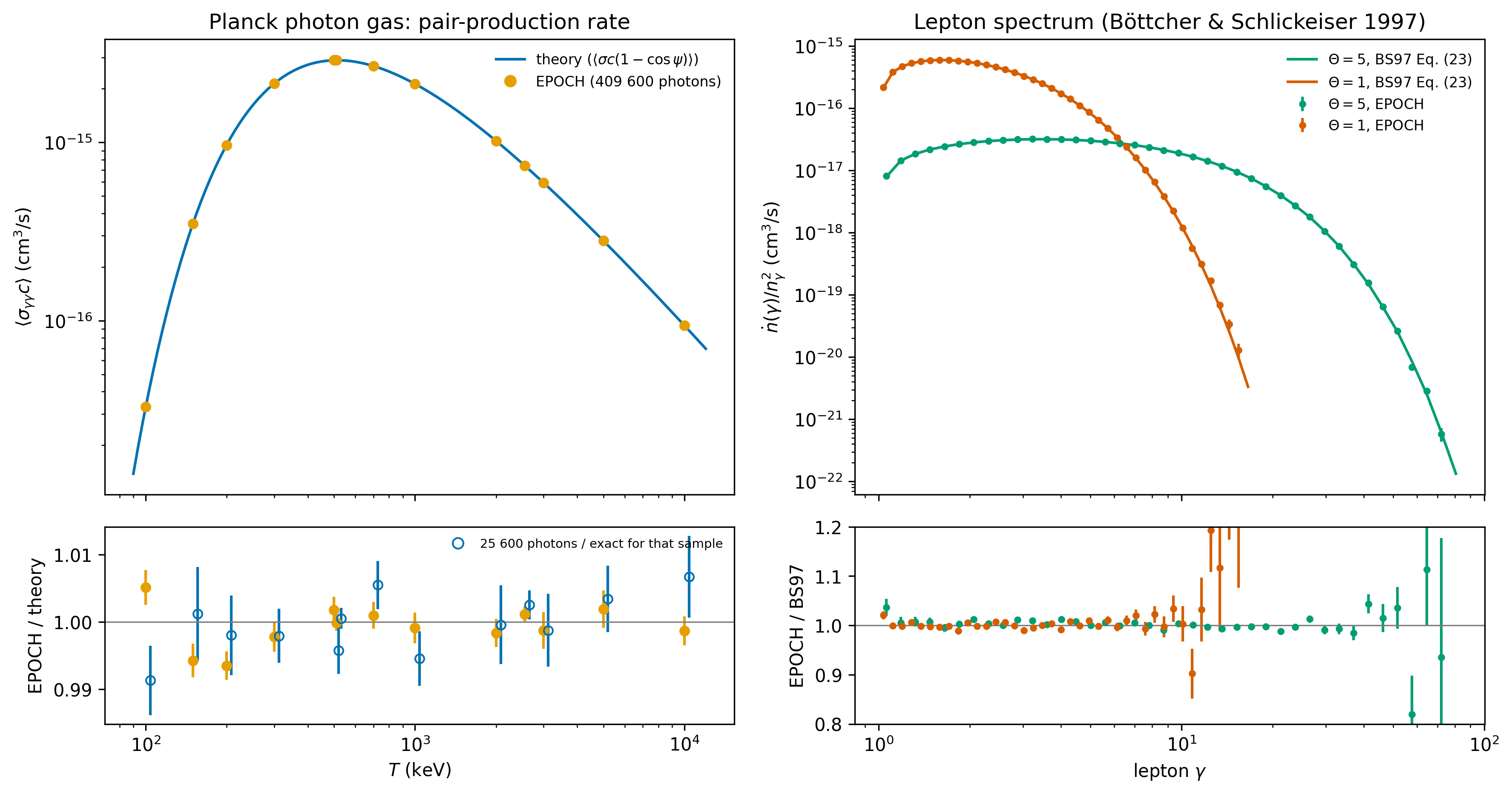}
\caption{LBW pair creation in an isotropic Planck photon gas, which tests all collision angles and energies, unequal macroparticle weights, and the pairing of photons within one species. The gas is loaded with $409\,600$ photons at a density of $10^{30}\,\mathrm{m^{-3}}$ in a periodic 2D box, at temperatures $T$ from 100\,keV to 10\,MeV. Left: pair-production rate coefficient $\langle\sigma_{\gamma\gamma}c\rangle$, the thermal average of $\sigma c(1-\cos\psi)$ over photon pairs with collision angle $\psi$, against $T$: EPOCH (filled circles) against Weaver's rate~\cite{weaver1976} (line); below, the ratio, where the open circles are runs with $25\,600$ photons compared with the exact rate for their own sample. Right: production spectrum of the leptons, $\dot n(\gamma)/n_\gamma^2$, the pair-production rate per unit lepton Lorentz factor $\gamma$ divided by the square of the photon density, at $\Theta=kT/mc^2=1$ and $5$, against Böttcher and Schlickeiser (BS97)~\cite{bottcherschlickeiser1997}, their Eq.~(23); below, the ratio. The rate agrees with theory within $0.65\%$ at all 13 temperatures, and the spectra agree within about $1\%$ wherever a bin holds more than $10^4$ leptons.}
\label{fig:lbw-thermal}
\end{figure}

The rate agrees with theory within $0.65\%$ at all 13 temperatures (largest deviation $3.1$ standard errors), and the lepton spectra at $\Theta=1$ and 5 agree within about $1\%$ wherever a bin holds more than $10^4$ leptons (Fig.~\ref{fig:lbw-thermal}); the excess $\chi^2$ (64 for 36 bins and 70 for 37) comes from the sparse tail. 

\subsubsection{Laser--solid interaction}

The only comparison with another particle-in-cell code is with the laser--solid simulations of Song and Sheng~\cite{songsheng2025}, made with YUNIC. It tests, end to end, polarised photons from NCS feeding LBW in a plasma. A laser linearly polarised in the simulation plane ($\lambda=1\,\mu$m, $a_0=100$, 200, and 300, FWHM duration 5 cycles, which we take in intensity as Ref.~\cite{songsheng2025} does not specify it, waist $3\,\mu$m, focused on the target front) hits fully ionised carbon at $200n_c$, with an exponential preplasma of scale length $L_0=0.5$, 1, or $2\,\mu$m. The box is $15\times15\,\mu$m with $480\times480$ cells, with 36 ions and 100--400 electrons per cell and absorbing boundaries, and runs for 45 laser cycles. Photons above $0.1\,mc^2$ are kept. As in YUNIC, the electrons are unpolarised and emit polarised photons, and only LBW creates pairs (NBW is off). Three settings are simulated: polarised LBW (P), unpolarised LBW (U), and P with the no-transition update switched off (S), which is the model of YUNIC. The amplification factor is $5\times10^4(200/a_0)^3$. The quantity compared is the change of the positron number, $\Delta N_+=N_+^{\rm pol}/N_+^{\rm unpol}-1$. The errors are standard errors over independent seeds, that is, runs of the same set-up that differ only in the seed of the random-number generator and are therefore independent statistical realisations of it: ten per setting at $L_0=0.5\,\mu$m and at $a_0=300$, $L_0=1\,\mu$m, and three elsewhere.

\begin{figure}[t]
\centering
\includegraphics[width=\textwidth]{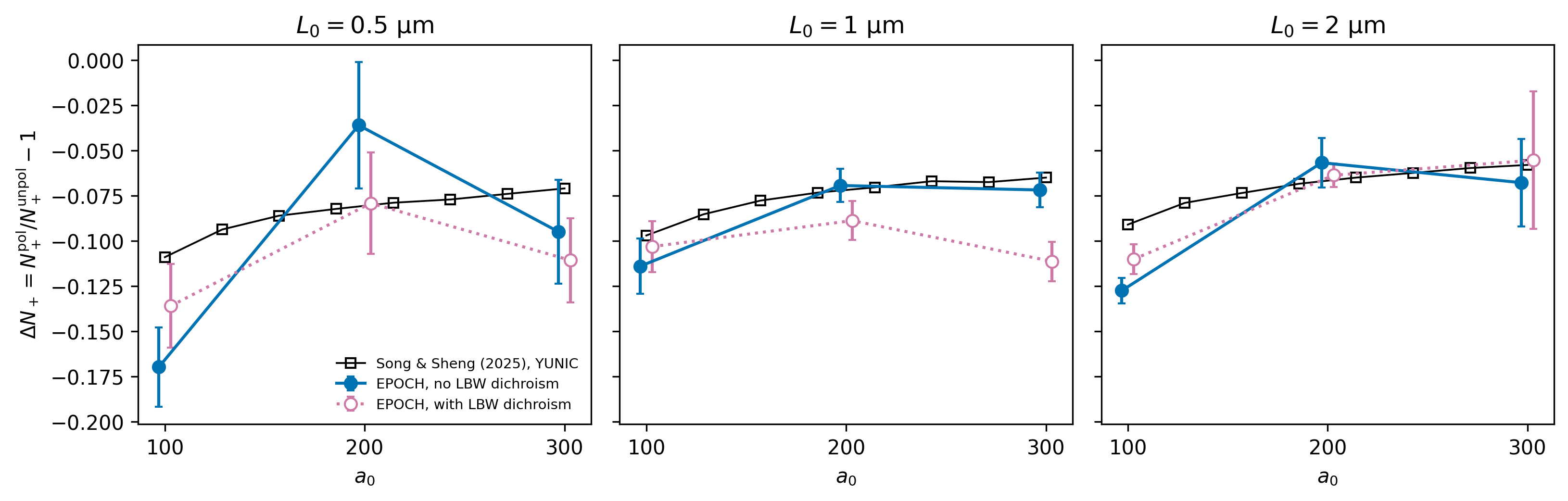}
\caption{Comparison with the particle-in-cell code YUNIC for polarised LBW in a 2D laser--solid interaction. A laser linearly polarised in the simulation plane ($\lambda=1\,\mu$m, FWHM duration 5 cycles, waist $3\,\mu$m) hits fully ionised carbon at $200n_c$ with an exponential preplasma of scale length $L_0=0.5\,\mu$m (left), $1\,\mu$m (middle), or $2\,\mu$m (right). The electrons are unpolarised and emit polarised photons by NCS, and only LBW creates pairs. Plotted is the relative change of the positron number caused by the photon polarisation, $\Delta N_+=N_+^{\rm pol}/N_+^{\rm unpol}-1$, against the laser amplitude $a_0$. Filled circles: EPOCH with polarised LBW but without the no-transition (dichroism) update of the unconverted photons, which is YUNIC's model; open circles: EPOCH with the update. Squares: Song and Sheng's YUNIC results~\cite{songsheng2025}, their Fig.~7(a). Error bars: standard errors over three to ten independent seeds. Polarisation reduces the positron yield by 4--17\%. Without the update, EPOCH agrees with YUNIC at $a_0=200$ and 300 within the errors, but its reduction is larger at $a_0=100$; the update itself changes $N_+$ by a few per cent.}
\label{fig:lbw-yunic}
\end{figure}

Polarisation reduces the pair yield by about 4--17\%, and the reduction is smaller at $a_0=300$ than at $a_0=100$ for every $L_0$, as in Ref.~\cite{songsheng2025} (Fig.~\ref{fig:lbw-yunic}). At $a_0=300$, setting S agrees with Song and Sheng's quoted values at all three $L_0$: $-0.095\pm0.029$, $-0.072\pm0.010$, and $-0.068\pm0.024$ against $-0.07$, $-0.065$, and $-0.058$. At $a_0=200$, where their values are read from their figure, it gives $-0.036\pm0.035$, $-0.069\pm0.009$, and $-0.057\pm0.014$ against $-0.081$, $-0.072$, and $-0.067$. At $a_0=100$ EPOCH's reduction is larger at every $L_0$, by $0.060\pm0.022$, $0.017\pm0.015$, and $0.038\pm0.007$, a systematic difference of about $0.03$--$0.04$. It does not come from the photons: their $\langle\xi_3\rangle$ peaks near $0.80$, $0.76$, and $0.73$ at $a_0=100$, 200, and 300, against Song and Sheng's $0.8$, $0.75$, and $0.72$, and the pairs' $C_{\rm LBW}$ distribution peaks at $1.3$--$1.4$, as theirs does near $1.3$. Nor does it come from the amplification: at $a_0=100$, $L_0=2\,\mu$m, reducing it tenfold gives $-0.126\pm0.008$ against $-0.128\pm0.007$. Song and Sheng's own values carry little noise, because their polarised and unpolarised runs share one random stream. Nor does it come from the longer run time: the early pairs show the larger reduction, so stopping at their 24--28 cycles would increase the difference. As in their Fig.~6, the deficit is larger out of the laser plane at every $a_0$. The no-transition update changes $N_+$ by a few per cent: averaged over $L_0$, by $+0.019\pm0.007$ at $a_0=100$ and $-0.033\pm0.011$ at $a_0=300$, and by $-0.004\pm0.005$ over all nine points.

\begin{figure}[t]
\centering
\includegraphics[width=0.55\textwidth]{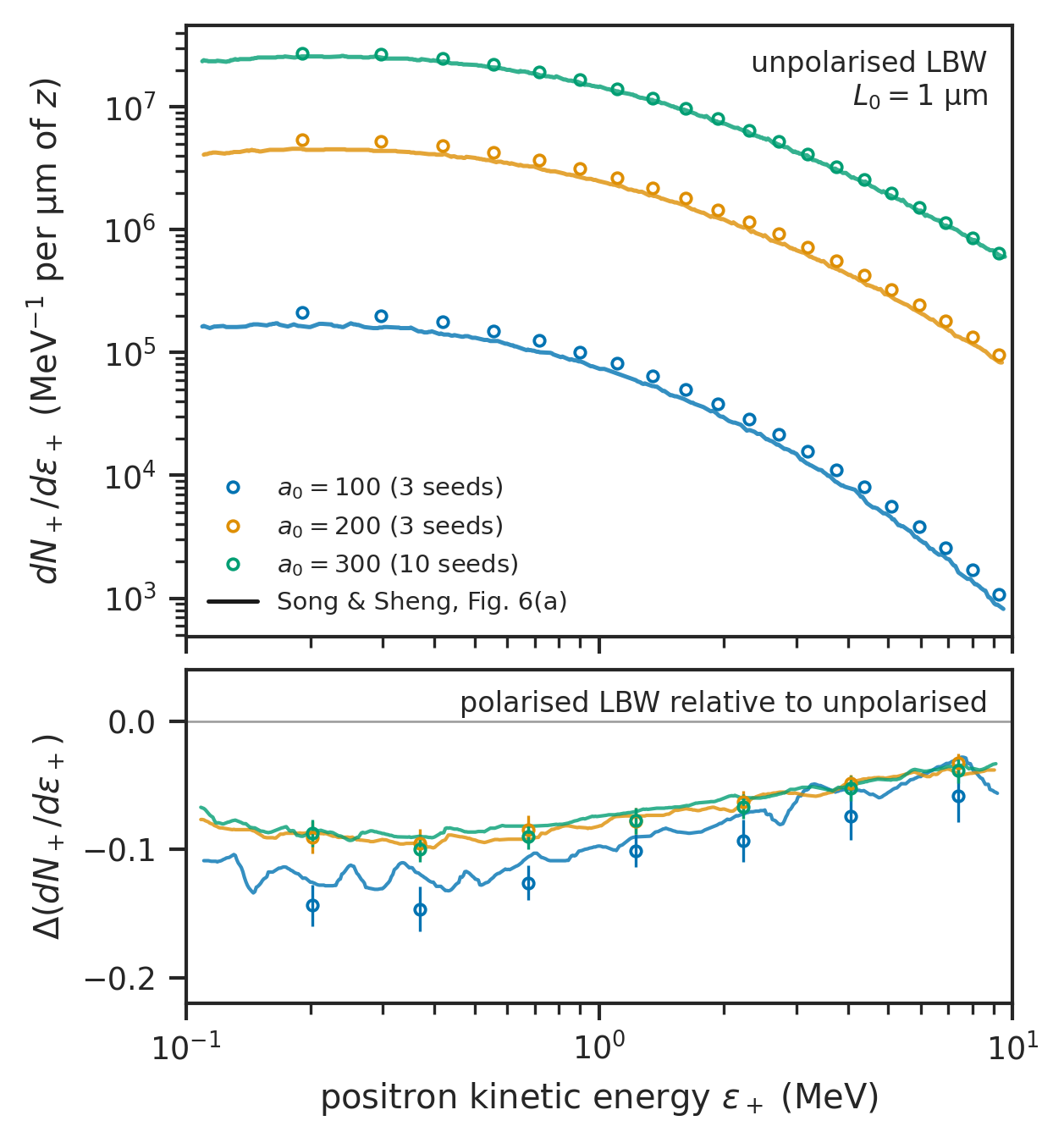}
\caption{Positron spectra in the laser--solid interaction of Fig.~\ref{fig:lbw-yunic} at $L_0=1\,\mu$m, for $a_0=100$, 200, and 300. Top panel: energy spectrum $dN_+/d\varepsilon_+$ of the positrons at creation, per $\mu$m in $z$, against their kinetic energy $\varepsilon_+$, with unpolarised LBW; circles: EPOCH (three seeds at $a_0=100$ and 200, ten at 300); lines: Song and Sheng~\cite{songsheng2025}, their Fig.~6(a). Bottom panel: relative change of the spectrum caused by the photon polarisation, $\Delta(dN_+/d\varepsilon_+)$, with polarised LBW and without the no-transition update (YUNIC's model), relative to unpolarised LBW; circles: EPOCH, with standard errors over the seeds; lines: Song and Sheng. EPOCH's spectra have the same shape as YUNIC's and lie above them by 3--7\% at $a_0=300$ and by up to 30\% at $a_0=100$. The relative change agrees at $a_0=200$ and 300 and is about $0.02$ more negative at $a_0=100$.}
\label{fig:lbw-yunic-spectrum}
\end{figure}

The positron spectra can also be compared directly (Fig.~\ref{fig:lbw-yunic-spectrum}). At $L_0=1\,\mu$m, EPOCH's spectrum has the shape of Song and Sheng's from 0.1 to 10\,MeV, at all three $a_0$, and lies above it by $3$--$7\%$ at $a_0=300$, $13$--$19\%$ at 200, and $20$--$30\%$ at 100, reading their yields per $\mu$m in $z$ and their energies as kinetic, which they do not state. The relative change by energy agrees at $a_0=200$ and 300 and is about $0.02$ more negative at every energy at $a_0=100$. EPOCH's higher yield and its larger reduction both grow as $a_0$ falls. Both point to a difference between the codes in the photon source or in the pairing of photons near threshold, where the two codes choose and accept photon pairs differently: YUNIC shuffles the photons in a cell and pairs each once per step~\cite{song2024}, following Ref.~\cite{higginson2019}, whereas EPOCH tests a random subset of disjoint pairs against a common maximum probability (Sec.~\ref{sec:LBW-code}); the polarised cross-section itself was checked against the formulas above.

\subsection{Vacuum birefringence}
\label{sec:val-vb}

The birefringence phase (Sec.~\ref{sec:VB-code}) is tested together with the NBW survivor update, which supplies the dichroism. The reference integrates the one-loop eigenvalues of Appendix~\ref{app:vacuum-birefringence-kernel} along each photon's path. The Stokes vectors are given in the local field basis. These runs contain no leptons.

\subsubsection{Plane wave}

A Gaussian plane-wave pulse enters EPOCH2D from $x_{\min}$, with $\lambda=0.8\,\mu$m, $a_0=150$, and 25\,fs FWHM, comparable to the ELI-NP laser, and probe photons travel head-on through it in a thin periodic box. The grid has 64 cells per wavelength. Four tests are run. Test P1 sends six probes of 140\,MeV photons (peak $\chi_\gamma=0.25$) with different Stokes vectors, with pair creation off. Test P2 uses 1.4\,GeV photons ($\chi_\gamma=2.49$), $10^4$ per probe, with NBW and its survivor update on. Test P3 scans the peak $\chi_\gamma$ from $0.1$ to $20$ for the phase alone, and P4 repeats P1 and P2 with 16--256 cells per wavelength and with $\Delta t$ halved.

\begin{figure}[t]
\centering
\includegraphics[width=\textwidth]{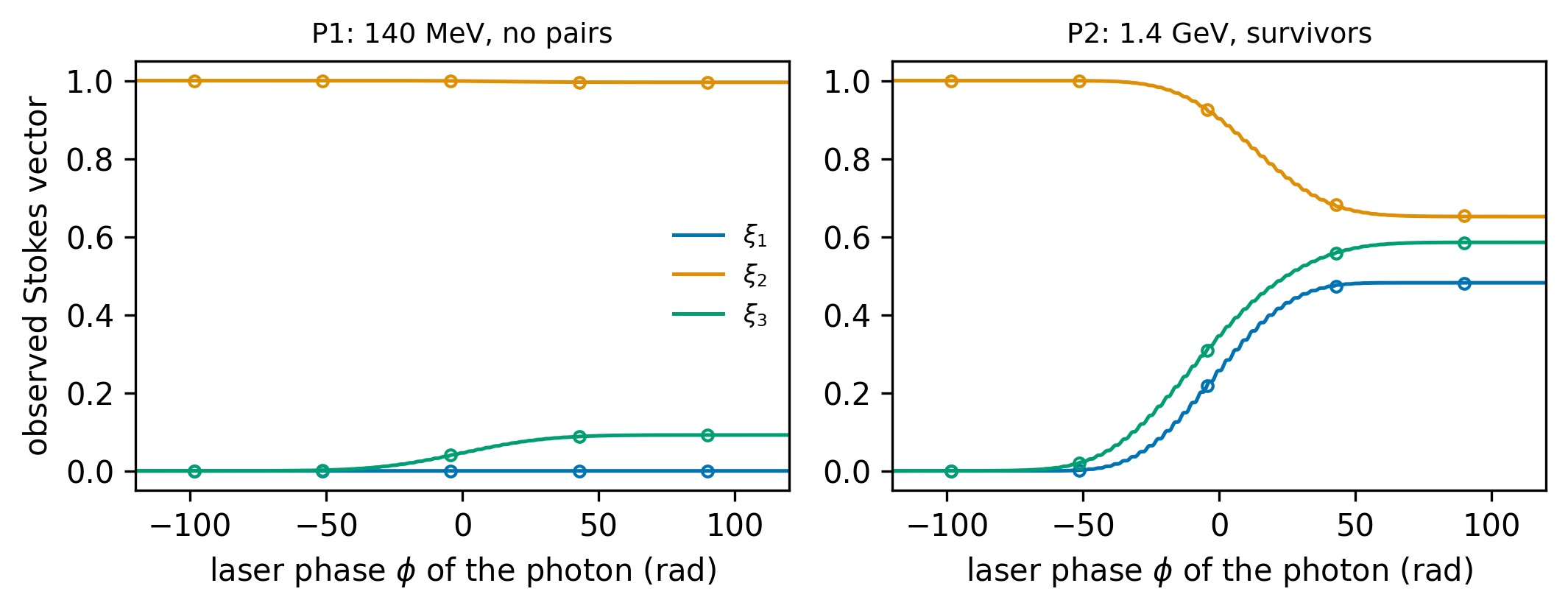}\\
\includegraphics[width=0.49\textwidth]{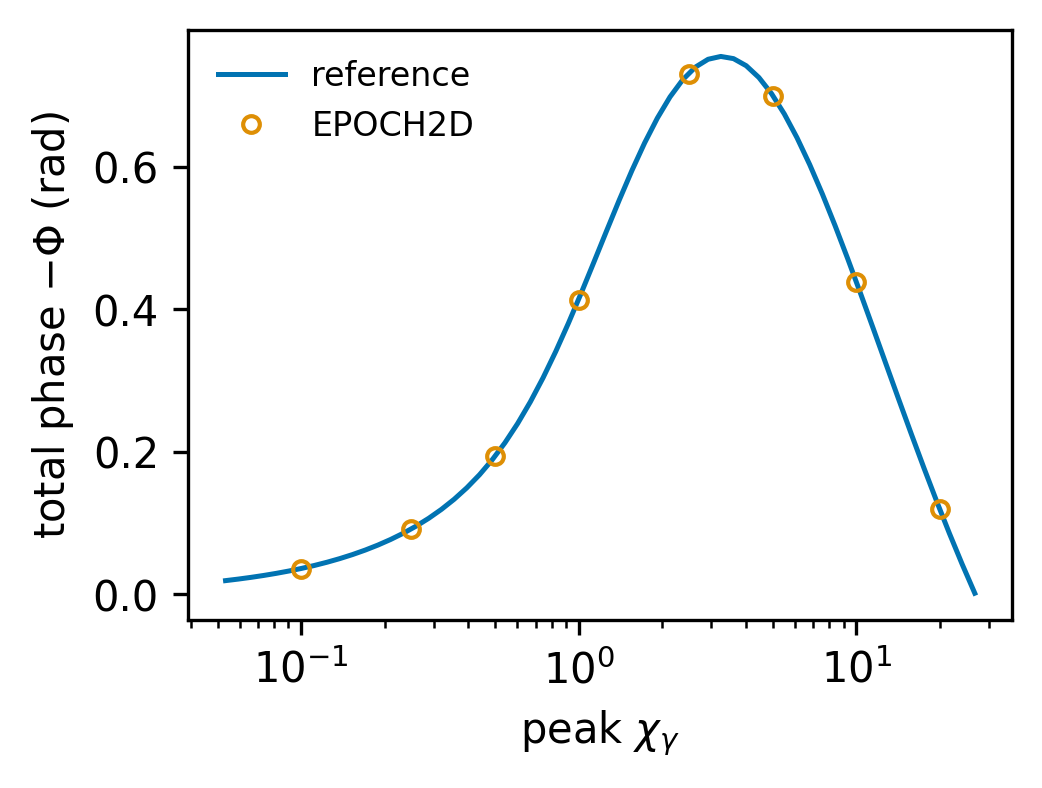}\hfill
\includegraphics[width=0.49\textwidth]{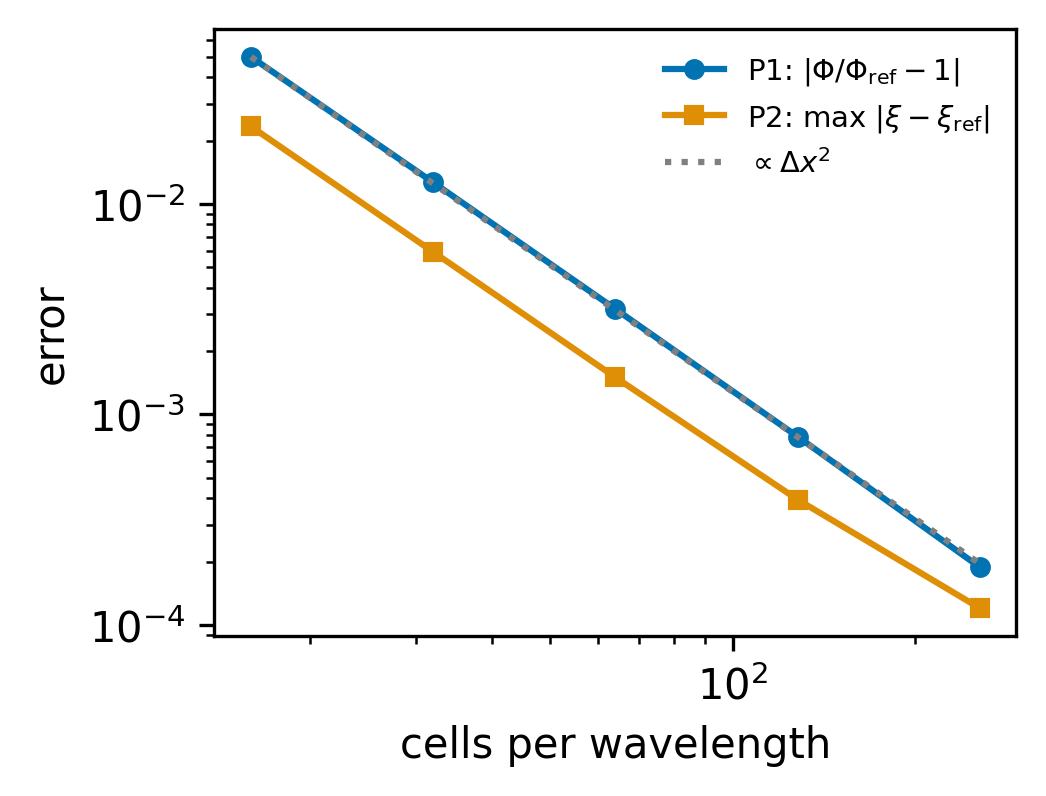}
\caption{Vacuum birefringence in a plane wave, which tests the birefringence phase alone and together with the polarisation-dependent decay of the photons into pairs (NBW). Probe photons cross head on a linearly polarised Gaussian plane-wave pulse in EPOCH2D ($a_0=150$, $\lambda=0.8\,\mu$m, 25\,fs FWHM in intensity, comparable to the ELI-NP laser), on a grid of 64 cells per wavelength. Top: Stokes vector of a probe that starts circularly polarised, $\boldsymbol\xi=(0,1,0)$, in the basis of the local field ($\xi_1$: linear along or perpendicular to the laser's electric field; $\xi_2$: circular; $\xi_3$: linear at $45^\circ$), against the laser phase that the photon has crossed (labelled $\phi$ in the figure, not to be confused with the birefringence phase). Circles: EPOCH; lines: the reference, which integrates the one-loop eigenvalues along the photon's path. Left (test P1): 140\,MeV photons (peak $\chi_\gamma=0.25$) without pair creation, where only the phase acts and turns $\xi_2$ into $\xi_3$. Right (P2): the surviving 1.4\,GeV photons (peak $\chi_\gamma=2.49$) with NBW and its survivor update, where the faster decay of one linear mode also builds up $\xi_1$. Bottom left (P3): total birefringence phase $-\Phi$ accumulated by a photon, against the peak $\chi_\gamma$; it falls at large $\chi_\gamma$ because the eigenvalue difference changes sign at $\chi_\gamma\simeq11.5$. Bottom right (P4): relative error of the P1 phase and largest error of the P2 Stokes vector against the number of cells per wavelength, both falling as $\Delta x^2$ (dotted). The final Stokes vectors agree with the reference to $3\times10^{-4}$ (P1) and $1.5\times10^{-3}$ (P2), and the phase agrees within $0.33\%$ from $\chi_\gamma=0.1$ to 20.}
\label{fig:vb-plane}
\end{figure}

In P1 the circular probe ends with $\boldsymbol\xi=(0,0.9958,0.0915)$, against $(0,0.9958,0.0918)$ (Fig.~\ref{fig:vb-plane}), and every photon at every one of 24 dumps follows the reference at its own laser phase to $4.7\times10^{-4}$. Probes polarised along an eigenaxis ($\xi_1=\pm1$) and unpolarised probes are unchanged, exactly. In P2 the surviving photons end with $(0.4797,0.6540,0.5850)$, against $(0.4812,0.6525,0.5854)$, and the survival probabilities of all six probes agree within $1.9$ standard errors. The total phase agrees within $0.33\%$ from $\chi_\gamma=0.1$ to 20 (P3). The error is second order in $\Delta x$: the P1 phase error falls from $5.0\times10^{-2}$ at 16 cells per wavelength to $1.9\times10^{-4}$ at 256, and Richardson extrapolation recovers the reference to $10^{-5}$; halving $\Delta t$ changes the error by $2\times10^{-4}$ of itself (P4). At 64 cells per wavelength the grid acts on the photons as an amplitude of $0.9985\,a_0$, the attenuation $1-(k\Delta x)^2/6$ of a sampled sinusoid by the cubic B-spline.

Table~\ref{tab:vb-published} compares these runs, and two more, with published values and, for P6, with the weak-field limit. P5 is a longer, weaker pulse ($a_0=50$, 150\,fs) with 430\,MeV photons. P6 tests the weak-field limit, where the polarisation flip of a circular probe is given by the Heisenberg--Euler result~\cite{king2023birefringence}.

\begin{table}[t]
\centering
\caption{Vacuum birefringence of an initially circular probe: EPOCH against Bragin \emph{et al.}~\cite{bragin2017} and, for the polarisation flip $(1-\xi_2)/2$ of P6, the Heisenberg--Euler limit~\cite{king2023birefringence}. For P2, $P(1,|\xi_3|,|\xi_2|,\xi_1)$ is the probe's survival probability $P$ times $1$ and the components of the survivors' mean Stokes vector, which corresponds to $(S_0,|S_1|,|S_2|,S_3)$ in Ref.~\cite{bragin2017}. The values from Ref.~\cite{bragin2017} follow from its Eq.~(11): for P1 and P5 they are $S_1$ in the ELI-NP and ELI-BL rows of its Table~I ($\chi_\gamma=0.25$, where $P\approx1$), and for P2 they are the final Stokes parameters that its text gives for ELI-NP at $\chi_\gamma=2.5$. The P6 values are $|\mathsf S_{+-}|^2$ with the weak-field amplitude of Eq.~(21) of Ref.~\cite{king2023birefringence}, which we evaluate for our Gaussian pulses.}
\label{tab:vb-published}
\small
\begin{tabular}{@{}llll@{}}
\toprule
case & quantity & EPOCH & reference \\
\midrule
P1, 140\,MeV & $\xi_3$, circular probe & 0.0915 & 0.09~\cite{bragin2017} \\
P2, 1.4\,GeV & $P(1,|\xi_3|,|\xi_2|,\xi_1)$ & (0.19, 0.11, 0.12, 0.09) & (0.18, 0.11, 0.12, 0.09)~\cite{bragin2017} \\
P5, 430\,MeV, $a_0=50$ & $\xi_3$, circular probe & 0.1867 & 0.18~\cite{bragin2017} \\
P6, 10\,MeV, $a_0=150$ & $(1-\xi_2)/2$ & $1.043\times10^{-5}$ & $1.0494\times10^{-5}$~\cite{king2023birefringence} \\
P6, 50\,MeV, $a_0=20$ & $(1-\xi_2)/2$ & $8.24\times10^{-8}$ & $8.291\times10^{-8}$~\cite{king2023birefringence} \\
\bottomrule
\end{tabular}
\end{table}

In a circularly polarised background, the LCFA gives a small change of the Stokes vector, $\Delta\xi\approx5\times10^{-4}$, which EPOCH reproduces to $6\times10^{-6}$. The locally monochromatic approximation gives a different result there~\cite{king2023birefringence}; this is a limitation of the LCFA, not of the implementation.

\subsubsection{Focused pulse in three dimensions}

In a focused pulse every photon sees a different peak field. A linearly polarised paraxial Gaussian pulse enters EPOCH3D from $x_{\min}$, with $a_0=150$, $\lambda=800$\,nm, a duration of 50\,fs, and $w_0=4\,\mu$m ($z_R=62.8\,\mu$m); these are the laser parameters of Dai \emph{et al.}~\cite{dai2024}, which does not state how the duration is defined, and we take it as the FWHM in intensity. Six photon species of about 29\,000 photons each, at 0.6, 1.1, and 1.6\,GeV, either linear at $45^\circ$, $\boldsymbol\xi=(0,0,1)$, or circular, $\boldsymbol\xi=(0,1,0)$, start in a slab with $|y|,|z|<6\,\mu$m and cross the focus head on; the peak $\chi_\gamma$ on axis is 1.07, 1.96, and 2.85. NBW with its survivor update and the birefringence phase are on, and emission is off. The grid has 64 cells per wavelength along $x$ and $\lambda/8$ across, $8448\times260\times260$ cells in total.

We calculate the plane-wave reference solution along a straight path at each photon's distance $r$ from the laser axis, with the field amplitude of the focused pulse. With $\vartheta$ the laser phase along the path, $d\vartheta=2\omega_L\,dt$, the photon experiences
\begin{equation}
 \chi_\gamma(r,\vartheta)
 =\frac{2\hbar\omega_LE_\gamma}{m^2c^4}\,a_0\,
  \frac{w_0}{w(x)}\,e^{-r^2/w^2(x)}\,
  e^{-(\vartheta/\Delta\vartheta)^2}\,|\sin\vartheta|,
 \qquad
 w(x)=w_0\sqrt{1+\frac{(x-x_f)^2}{z_R^2}},
 \label{eq:vb-focused-chi}
\end{equation}
where $\omega_L$ is the laser frequency, $w_0$ is the radius at which the field at the focus falls to $1/e$ of its value on axis, and $\Delta\vartheta=\omega_L\tau_{\rm FWHM}/\sqrt{2\ln2}$ with $\tau_{\rm FWHM}=50$\,fs. The photon is at $x-x_f=-0.48\,\mu\mathrm{m}-c\vartheta/(2\omega_L)$, because it meets the centre of the pulse at $x=x_f-0.48\,\mu$m, where $x_f$ is the position of the focus. The Gouy phase and the phase from the wavefront curvature are neglected. The field axis is fixed, so Eq.~\eqref{eq:vb-survival} holds with its rates integrated along the path, and a photon with initial Stokes parameter $\xi_1$ survives with probability
\begin{equation}
 P(r)=\exp\left(-\int\overline W_{\rm NBW}\,dt\right)
  \left[\cosh\kappa(r)+\xi_1\sinh\kappa(r)\right],
 \qquad
 \kappa(r)=\int\overline W_{\rm NBW}A_{\rm NBW}\,dt,
 \label{eq:vb-focused-survival}
\end{equation}
where $\overline W_{\rm NBW}$ and $A_{\rm NBW}$ are evaluated at $\chi_\gamma(r,\vartheta)$. The birefringence phase does not affect the survival. Both probes start with $\xi_1=0$, so $P(r)$ is the same for both. The Stokes vector follows from Eq.~\eqref{eq:vb-combined-map} with $\kappa$ and $\phi$ integrated in the same way. The survival reference uses the nominal $a_0=150$. The reference for the Stokes vectors also includes the grid attenuation measured in 2D on the same grid ($0.99854\,a_0$). Both use the nominal $w_0$ and place the beam axis at $y=+\Delta y/2$, where EPOCH's laser boundary centres it.

\begin{figure}[t]
\centering
\includegraphics[width=\textwidth]{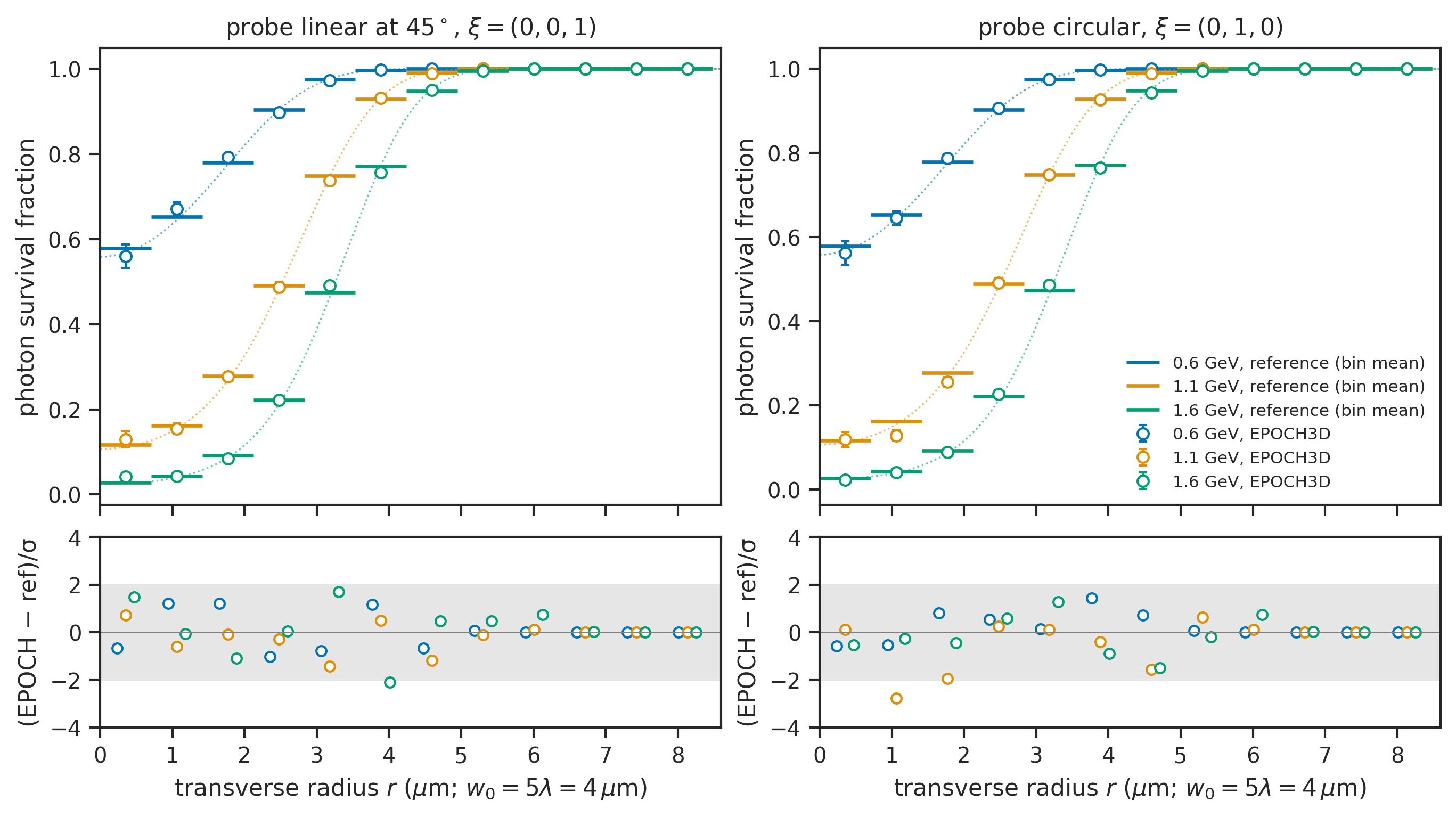}
\caption{Vacuum birefringence and pair creation in a focused pulse in EPOCH3D, where each photon sees a different peak field. A linearly polarised paraxial Gaussian pulse ($a_0=150$, $\lambda=0.8\,\mu$m, 50\,fs FWHM in intensity, waist $w_0=4\,\mu$m) crosses head on a slab of probe photons of 0.6, 1.1, and 1.6\,GeV ($|y|,|z|<6\,\mu$m; about $29\,000$ photons per energy and polarisation), with NBW and the birefringence phase on. Shown is the photon survival probability against the photon's transverse distance $r$ from the laser axis, for probes linearly polarised at $45^\circ$ to the field (left, $\boldsymbol\xi=(0,0,1)$) and circularly polarised (right, $\boldsymbol\xi=(0,1,0)$); both start with $\xi_1=0$, so they have the same reference. Each photon either survives or converts, so EPOCH3D's survival probability is measured as the surviving fraction of the photons in radial bins $0.71\,\mu$m wide (circles). The reference survival probability $P(r)$ of a photon at radius $r$ (dotted; Eq.~\eqref{eq:vb-focused-survival} with $a_0=150$) varies across a bin, so the comparison is with $P(r)$ averaged over the photons in the same bin (bars); the dotted curve is shown only as a guide. Bottom: circle minus bar, in standard errors $\sigma$; the grey band is $\pm2\sigma$. EPOCH3D agrees with the reference within $2.8$ standard errors in every bin, with $\chi^2=48$ for the 60 bins in which $P<1$.}
\label{fig:vb-focused}
\end{figure}

Over about 24\,000 surviving photons per species, the largest deviation of a photon's Stokes vector from its reference is between $1.4\times10^{-3}$ (0.6\,GeV) and $2.0\times10^{-3}$ (1.1\,GeV), and the rms deviation is about $2\times10^{-4}$. The survival probability against radius agrees within $2.8$ standard errors for all six species, with $\chi^2=48$ for the 60 bins in which it is not exactly 1 (Fig.~\ref{fig:vb-focused}). The transverse momentum of the photons stays exactly zero. At this level of agreement, the reference for the Stokes vectors must include both the grid attenuation and the half-cell offset of the axis: the largest deviations are $3.4$--$4.5\times10^{-3}$ without the attenuation, and $1.3$--$2.0\times10^{-2}$ without the offset. The attenuation changes $P(r)$ by at most $1.9\times10^{-3}$, and the survival comparison does not distinguish between the two amplitudes.

\subsection{Bethe--Heitler pair production and bremsstrahlung}
\label{sec:val-bh}

The polarised Bethe--Heitler (BH) pair production and bremsstrahlung of Secs.~\ref{sec:BH-processes-phys} and~\ref{sec:BH-processes-code} are tested against published formulas, a measurement, and a Geant4 simulation.

\paragraph{Common set-up.} The box has $8\times8$ periodic cells of $10\,\mu$m, no fields, and a uniform, immobile, neutral aluminium or tungsten target. The target is uniform, so running for a time $L/c$ is equivalent to crossing a slab of thickness $L$: beam electrons move at nearly $c$ along $x$, while photons are held fixed but accumulate optical depth as if they travelled at $c$. The pair species are immobile. Positron bremsstrahlung is off, as the polarised mode requires, and there is no ionisation loss or multiple scattering. The thin-target runs use an artificial density that gives an optical depth of about $0.3$ in one step. All runs use EPOCH2D on two MPI ranks unless stated otherwise.

\subsubsection{Thin-target bremsstrahlung}

Electrons of 100\,MeV, 1\,GeV, and 10\,GeV kinetic energy, fully polarised along their velocity, cross Al and W for one step ($4\times10^5$ electrons per run, and $4\times10^6$ in a repeat at 1\,GeV on W); photons above 1\,MeV are counted. The reference for the rate and the spectrum is the nuclear part of Tsai's screened formula, Eq.~(3.82) of Ref.~\cite{tsai1974},
\begin{equation}
 \begin{split}
 \frac{d\sigma}{dy}=\frac{Z^2\alpha r_e^2}{y}
 \Bigl\{&\bigl(\tfrac43-\tfrac43y+y^2\bigr)
 \bigl[\phi_1(\delta)-\tfrac43\ln Z-4f(Z)\bigr]\\
 &+\tfrac23(1-y)\bigl[\phi_1(\delta)-\phi_2(\delta)\bigr]\Bigr\},\qquad
 \delta=\frac{136\,Z^{-1/3}}{\gamma_i}\frac{y}{1-y},
 \end{split}
 \label{eq:brem-tsai-screened}
\end{equation}
with the Thomas--Fermi screening functions $\phi_{1,2}$ of Butcher and Messel~\cite[Eqs.~(5)--(7)]{butchermessel1960} and the Coulomb correction $f(Z)$ of Davies, Bethe, and Maximon~\cite{daviesbethemaximon1954}. The reference for the photon polarisation is Olsen and Maximon's leading-logarithm transfer of the electron's helicity to the photon's circular polarisation, $y(4-y)/(4-4y+3y^2)$~\cite[Eq.~(8.11)]{olsenmaximon1959}.

\begin{figure}[t]
\centering
\includegraphics[width=0.8\textwidth]{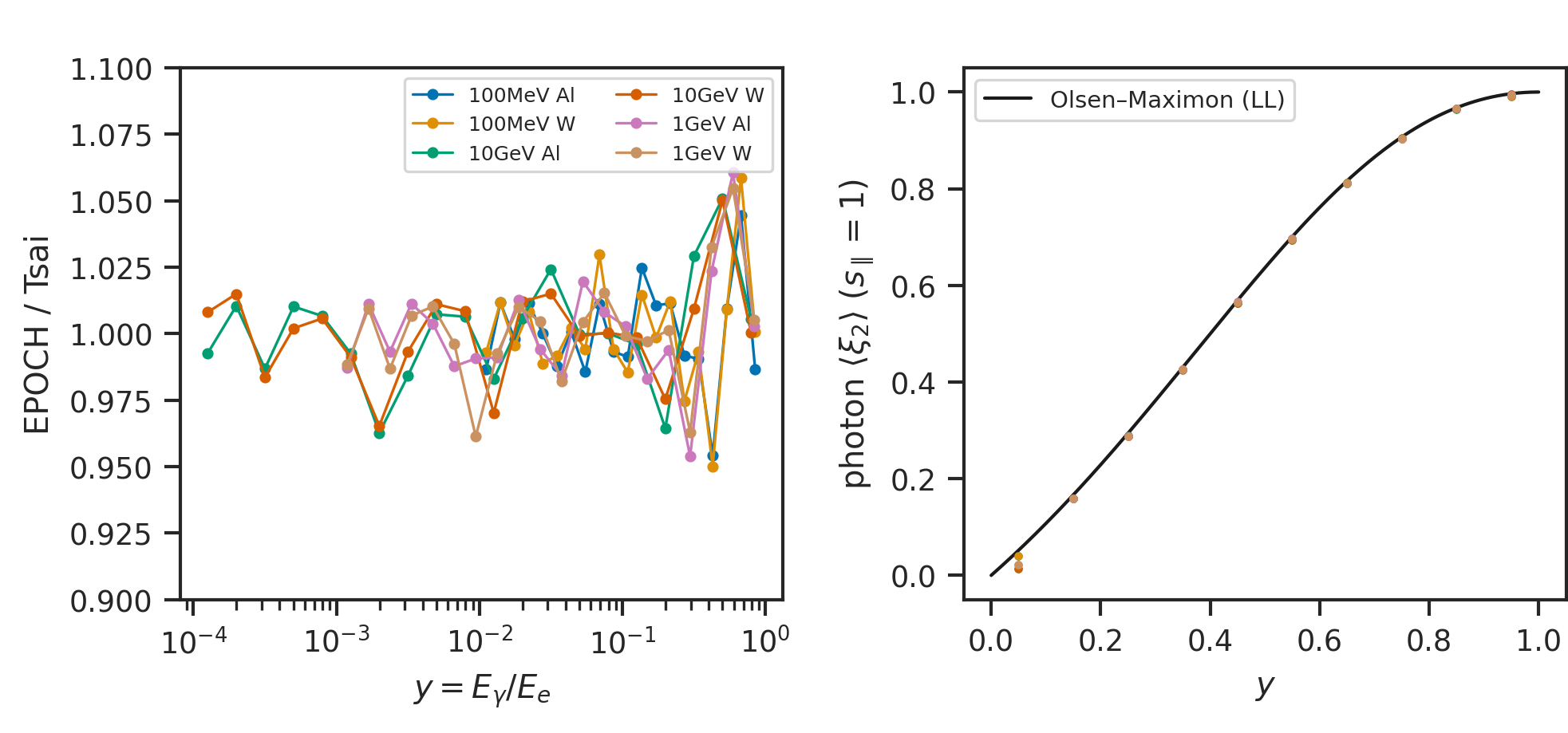}
\caption{Bremsstrahlung of longitudinally polarised electrons on a thin target, which tests the rate, the photon spectrum, and the transfer of the electron's helicity to the photon's circular polarisation. Electrons of 100\,MeV, 1\,GeV, and 10\,GeV kinetic energy, fully polarised along their velocity ($s_\parallel=1$), cross aluminium or tungsten in one time step at an optical depth of about $0.3$ ($4\times10^5$ electrons per run); photons above 1\,MeV are counted. Left: EPOCH's photon spectrum divided by the nuclear part of Tsai's screened spectrum, Eq.~\eqref{eq:brem-tsai-screened}, against the photon energy fraction $y=E_\gamma/E_e$, for the six runs. Right: mean circular polarisation $\langle\xi_2\rangle$ of the photons against $y$ for all six runs (symbols, which lie on top of one another), with Olsen and Maximon's leading-logarithm transfer $y(4-y)/(4-4y+3y^2)$~\cite[Eq.~(8.11)]{olsenmaximon1959} (line). The total rate agrees with Tsai's within $0.3\%$ and the spectra within the statistical scatter of each bin, and the polarisation agrees within $0.01$ in every bin; the hardest photons carry the full helicity of the electron.}
\label{fig:bh-brem}
\end{figure}

The total rate agrees with Tsai's within $0.3\%$ in all seven runs (ratios $0.9987$--$1.0028$, at most $1.5$ standard errors), and the spectra in 20 bins of $\ln y$ have $\chi^2=24$--$38$ for 19 degrees of freedom; the run with $4\times10^6$ electrons gives $\chi^2=24.5$ (Fig.~\ref{fig:bh-brem}). The photons' circular polarisation agrees with the leading-logarithm transfer within the larger of three standard errors and $0.01$ in every bin and at every energy, and within $0.002$ in the large run; the hardest photons carry the full helicity. The angular distribution agrees with Schiff's formula (formula 2BS of Ref.~\cite{kochmotz1959}) for Al within $2.2\%$, both in the fraction of photons with $\gamma\theta<1$ and in the median $\gamma\theta$. For W it is 1--5\% below Schiff's, because Schiff's formula has no Coulomb correction: without it, the model reproduces Schiff's formula to $0.1\%$. The linear polarisation of the photons is checked only against the Olsen--Maximon kernel itself, because no independent published result integrated over the lepton direction was found.

\subsubsection{Thin-target pair production}

Photons of helicity $+1$ at 50\,MeV, 100\,MeV, 1\,GeV, and 10\,GeV cross Al and W for one step, with $4\times10^5$ photons per run and mean pair spins. The helicity correlation of the pair is measured in collapse mode for 1\,GeV photons on W, on one rank so that the electron and positron of each pair can be matched by their order in the particle lists (41\,603 pairs, matched exactly in energy). The references are Tsai's screened pair spectrum (the nuclear part of Eq.~(3.9) of Ref.~\cite{tsai1974}) and his complete-screening total cross-section, including the atomic electrons (Eq.~(3.61) of Ref.~\cite{tsai1974}), and Olsen and Maximon's helicities and correlation~\cite{olsenmaximon1959}, evaluated with Tsai's screening functions, $\psi_i=\phi_i(\delta)-\tfrac43\ln Z-4f(Z)$ with the Thomas--Fermi $\phi_i$ of Butcher and Messel~\cite[Eqs.~(5)--(7)]{butchermessel1960}, at each pair's own screening parameter $\delta\propto1/[E_\gamma x_+(1-x_+)]$, and averaged over each bin with Tsai's spectrum. This reduces to their unscreened result for $\delta>1$ and to their complete-screening result for $\delta\to0$.

\begin{figure}[t]
\centering
\includegraphics[width=\textwidth]{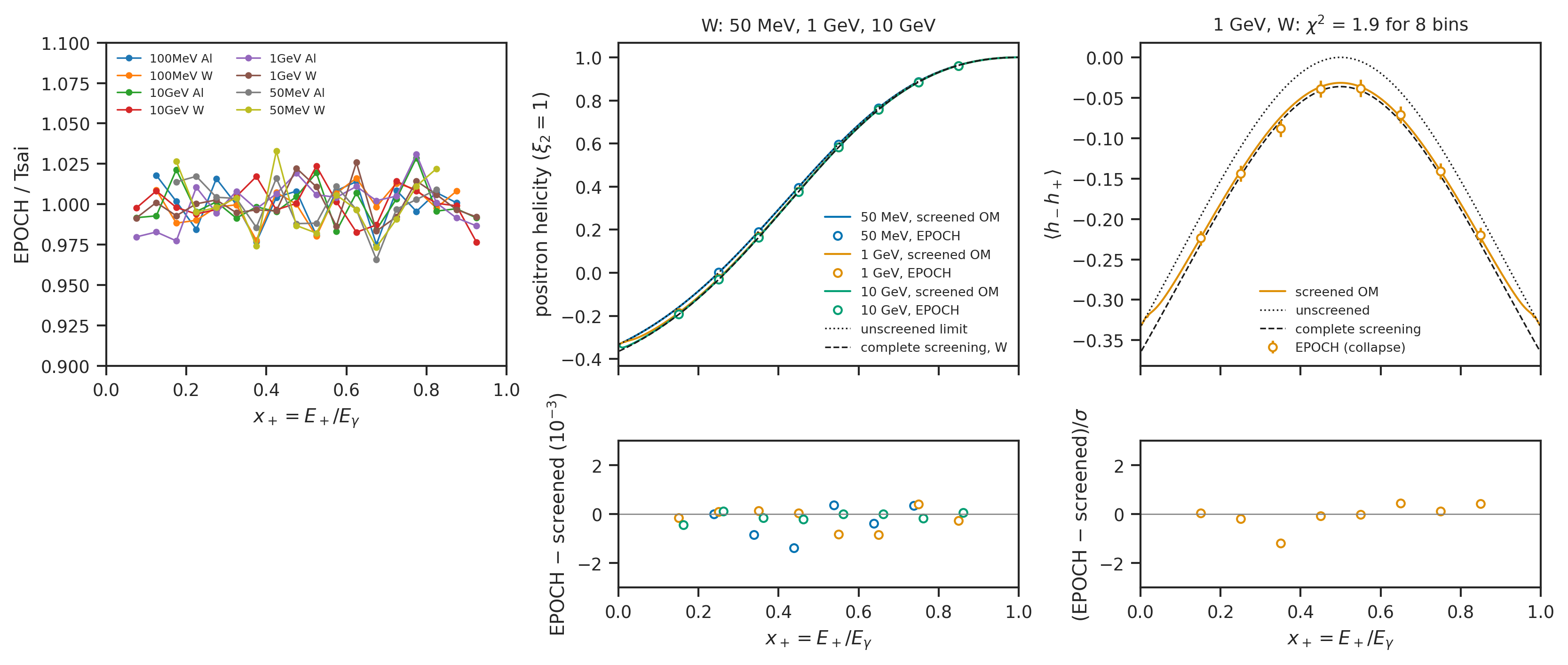}
\caption{Bethe--Heitler pair creation by circularly polarised photons on a thin target, which tests the pair spectrum, the transfer of the photon's helicity to the positron, and the helicity correlation of the pair. Photons of helicity $+1$ ($\xi_2=1$) at 50\,MeV, 100\,MeV, 1\,GeV, and 10\,GeV cross aluminium or tungsten in one time step ($4\times10^5$ photons per run). Left: EPOCH's positron spectrum divided by Tsai's screened spectrum (the nuclear part of his Eq.~(3.9)~\cite{tsai1974}), against the positron energy fraction $x_+=E_+/E_\gamma$. Middle: positron helicity against $x_+$ for 50\,MeV, 1\,GeV, and 10\,GeV photons on tungsten, with the pair spins assigned as mean states. Lines: Olsen and Maximon's (OM) result~\cite{olsenmaximon1959} at each pair's own screening (solid), and its unscreened (dotted) and complete-screening (dashed) limits, which lie close to the solid curves. Below: EPOCH minus the screened result, in units of $10^{-3}$. Right: helicity correlation $\langle h_-h_+\rangle$ of the pair, where $h_\pm$ is each lepton's spin component along its own momentum, for 1\,GeV photons on tungsten with the spins assigned by the collapse scheme ($41\,603$ matched pairs), with the same three OM curves; below: EPOCH minus the screened result in standard errors $\sigma$. Only bins in which both leptons have at least $10\,mc^2$, the range of the polarised model, are shown. The spectra agree within the statistical scatter, the helicities agree with the screened result within $1.4\times10^{-3}$ in every bin, and the correlation agrees only with the screened result ($\chi^2=1.9$ for 8 bins, against $74.6$ and $5.1$ for the two limits).}
\label{fig:bh-pairs}
\end{figure}

The spectra have $\chi^2=8$--$20$ for 13--17 bins (Fig.~\ref{fig:bh-pairs}). The total rate at 10\,GeV is $0.986$ (Al) and $0.992$ (W) of Tsai's complete-screening value. The positron helicities agree with the screened result to within $1.4\times10^{-3}$ in every bin of all eight runs, while its two limits are $0.026$--$0.033$ apart: at 50--100\,MeV it is within $0.004$ of the unscreened limit and at 10\,GeV within $0.0015$ of complete screening. The correlation $C_{zz}$ gives $\chi^2=1.9$ for 8 bins against the screened result, against $74.6$ and $5.1$ for the unscreened and complete-screening limits, and in collapse mode each lepton's spin is a unit vector along its momentum. The upstream sampler of the energy split had the wrong sign of $\Phi_2$ in $F_2$ (Sec.~\ref{sec:BH-code}); these spectra use the corrected sampler. Bins in which one lepton has less than $10\,mc^2$, outside the polarised model's range, are left out: there Tsai's formula itself is not valid.

\subsubsection{Comparison with experiment and with Geant4}

At KEK-ATF, Omori \emph{et al.}~\cite{omori2006} converted circularly polarised Compton $\gamma$ rays in 1\,mm of tungsten and measured the polarisation of the positrons that passed their separation magnet: $0.73\pm0.15\,(\mathrm{stat})\pm0.19\,(\mathrm{sys})$, against $0.77$ from their own Monte Carlo. The positron momentum was not measured; their Monte Carlo gives a mean energy of 36\,MeV with an rms spread of 8\,MeV. We model the $\gamma$ rays as linear Compton scattering of a 532\,nm laser of helicity $+1$ on 1.28\,GeV electrons~\cite{ginzburg1984}, with photon species in 1\,MeV bins from 20 to 56\,MeV, each weighted by the spectrum and carrying the bin's mean helicity. EPOCH gives $|P_+|=0.623$ for positrons of 28--44\,MeV ($0.544$ with a Gaussian weight of mean 36\,MeV and rms width 8\,MeV), within the measurement's error. The acceptance of the magnet and the photon collimation are not published, so the measured error dominates the comparison. Of the positrons in this window, $17.7\%$ come from pairs whose partner has less than $10\,mc^2$, which the model leaves unpolarised (Sec.~\ref{sec:BH-code}); this lowers the value. With the lepton limit lowered to $\gamma\geq2$, as in the diagnostic below, EPOCH gives $0.729$, close to Omori \emph{et al.}'s Monte Carlo value of $0.77$.

Habet, Ushakov, and Voutier~\cite{habet2024} computed with Geant4 the positron polarisation from 120\,MeV electrons, polarised along their velocity, in 4\,mm of tungsten, the design of a polarised positron source for CEBAF. This tests the whole chain, polarised bremsstrahlung followed by polarised pair production, in one target. We run $2\times10^5$ electrons on four ranks, with a pair-event weighting of 10, and do not store photons below 15\,MeV, which cannot make the positrons of interest. Table~\ref{tab:bh-habet} compares the positron polarisation at their six momenta, in bins of $\pm5\%$.

\begin{table}[t]
\centering
\caption{Positron polarisation from 120\,MeV polarised electrons in 4\,mm of W, against momentum: Geant4~\cite{habet2024} and EPOCH. ``Unpolarised share'' is the fraction of positrons in the bin that come from pairs outside the polarised model's range, which are left unpolarised. The last column is a diagnostic run, outside the model's range, with the lepton limit lowered to $\gamma\geq2$ and positron bremsstrahlung switched on (see text). Statistical errors are at most $0.002$.}
\label{tab:bh-habet}
\small
\begin{tabular}{@{}ccccc@{}}
\toprule
$p_+$ (MeV/$c$) & Geant4 & EPOCH & unpolarised share & diagnostic \\
\midrule
17.2 & 0.294 & 0.124 & 22.5\% & 0.335 \\
33.0 & 0.509 & 0.333 & 16.0\% & 0.537 \\
41.0 & 0.599 & 0.437 & 14.1\% & 0.627 \\
44.1 & 0.662 & 0.473 & 13.9\% & 0.652 \\
55.2 & 0.762 & 0.600 & 12.3\% & 0.757 \\
60.0 & 0.793 & 0.642 & 12.4\% & 0.792 \\
\bottomrule
\end{tabular}
\end{table}

EPOCH is $0.15$--$0.19$ below Geant4. The difference is not numerical: halving or quartering the time step, or quadrupling the number of particles, changes these polarisations and the KEK-ATF value by at most $0.005$. To find its causes, we relaxed each limit of the polarised model in turn in diagnostic builds, outside the range in which the Olsen--Maximon kernels hold. Two causes account for it. Lowering the lepton limit from $10\,mc^2$ to $\gamma\geq2$ raises the polarisation by $0.03$--$0.09$, most at high momentum, where the partner of a hard positron is soft and the pair is left unpolarised. Switching on positron bremsstrahlung, which the polarised mode excludes, raises it by $0.04$--$0.12$, most at low momentum: a positron of given final momentum was then often created with more energy, and so is more polarised. With both, EPOCH is within $0.04$ of Geant4 at every momentum (last column of Table~\ref{tab:bh-habet}); the remaining excess at low momentum is in the expected direction, since radiating positrons keep their spin and ionisation loss is absent. Lowering the photon threshold of the pair model from 20 to 4\,MeV changes only the 17\,MeV/$c$ point, by $0.02$, and extending polarised bremsstrahlung down to $\gamma_i=20$ changes nothing. Experiments at lower energies, such as PEPPo~\cite{abbott2016}, lie below the polarised model's range and are not simulated.

\subsection{Summary}
\begin{itemize}
  \item \textbf{Spin precession} follows the T-BMT equation term by term in prescribed fields without QED, with second-order accuracy in $\Delta t$, with both particle pushers, and independently of the MPI decomposition. With QED on, the field-dependent anomalous moment $a(\chi_e)$ is applied correctly; the precession step is unchanged, but it is applied separately from the no-emission spin filter, so the combined spin evolution between emissions is first order in $\Delta t$ (Sec.~\ref{sec:step-order}).
  \item \textbf{Radiative polarisation} reproduces the Sokolov--Ternov effect and the full BKS dynamics to $0.1\%$ in the equilibrium polarisation and $1\%$ in the relaxation time from $\chi_e=0.1$ to $3$, independently of the time step, for spins in any initial direction and for a field that turns.
  \item \textbf{Photon polarisation} reaches the classical synchrotron spectra at $\chi_e=0.01$ and agrees with Ptarmigan, in energy and angle, in a radiation-dominated collision.
  \item \textbf{Published simulations:} beam splitting by an elliptical laser, helicity transfer through the anomalous moment, circularly polarised $\gamma$ rays, and longitudinally polarised positrons from polarised electrons agree with the papers in the polarisations to within about $12\%$; the total positron yield is about $50\%$ higher than Li \emph{et al.}'s, an excess at low energy (Sec.~\ref{sec:positrons}). The cascades follow the paper, and the polarised cascade grows $9$--$12\%$ more slowly than a spin-averaged one, and $12\%$ with every emitted photon kept (the paper: $8\%$).
  \item \textbf{Linear Breit--Wheeler:} the polarisation-resolved cross-section, the pair angles, and the pair spins agree with published formulas within the statistical error, also in a moving centre-of-momentum frame; the pair-spin correlation is the part the chosen spin scheme keeps (Sec.~\ref{sec:LBW-code}); the no-transition update reproduces the dichroic transfer equation; the rate and lepton spectrum of a photon gas agree within about $1\%$; and in a laser--solid interaction the polarisation reduces the pair yield as in YUNIC, in agreement at $a_0=200$ and 300 and by about $0.03$--$0.04$ more at $a_0=100$, with positron spectra of the same shape and absolute yields $3$--$30\%$ higher.
  \item \textbf{Vacuum birefringence} follows the path-integrated one-loop result to $5\times10^{-4}$ in a plane wave, with second-order convergence in $\Delta x$, reproduces the published values, and agrees to $2\times10^{-3}$ per photon in a focused 3D pulse.
  \item \textbf{Bethe--Heitler:} the bremsstrahlung and pair spectra agree with Tsai's within the statistical error, the helicity transfer in both processes with Olsen and Maximon's (for pairs, at the actual screening, to $10^{-3}$), and the positron polarisation with the KEK-ATF measurement. Against Geant4, a thick target gives a positron polarisation $0.15$--$0.19$ lower; diagnostic runs trace the difference to the model's lower limit on the lepton energy and to the positron energy loss that the polarised mode omits, and with both relaxed EPOCH agrees within $0.04$.
  \item \textbf{Three dimensions:} the T-BMT, Sokolov--Ternov, and photon-polarisation tests and the published benchmarks other than the cascades were repeated with EPOCH3D and agree with the 2D results (not shown). The LBW and BH tests were run with EPOCH2D only, and the focused birefringence test with EPOCH3D.
  \item \textbf{Run time:} the emission sub-steps and the exact two-state decrement of the optical depth cost at most $15\%$ up to $W\Delta t=0.15$, and their cost then grows linearly with $W\Delta t$ (App.~\ref{app:timing}).
\end{itemize}

\section{Discussion and conclusion} \label{sec:discussion}
We have described a spin and polarisation package for the PIC code EPOCH. Leptons carry their rest-frame spin vector and photons their Stokes vector. Spins precess according to the T-BMT equation with the field-dependent anomalous moment, and NCS and NBW use the fully spin- and polarisation-resolved LCFA rates, broadly following the algorithm of Qian \emph{et al.}~\cite{qian2025}. Furthermore, we have added polarised LBW pair production, polarised BH pair production and bremsstrahlung, and vacuum birefringence, together with the evolution of every particle that does not undergo an event, derived from a single density-matrix equation (Sec.~\ref{sec:no-transition-phys}). The validation in Sec.~\ref{sec:validation} shows that each part reproduces its reference: spin precession is second-order accurate in the time step; the Sokolov--Ternov equilibrium polarisation and relaxation time agree with theory to $0.1\%$ and $1\%$ for $\chi_e=0.1$--$3$; the photon polarisation agrees with the synchrotron limit and with Ptarmigan; published simulations of polarised beams and cascades are reproduced; the polarised LBW cross-sections agree with theory within $1.7\%$; vacuum birefringence follows the one-loop result to $2\times10^{-3}$ per photon in a focused 3D pulse; and the BH helicity transfer agrees with Olsen and Maximon's result to $10^{-3}$ and with a KEK-ATF measurement. Two results go beyond verification. The no-event update of photons that cross a polarised photon population without converting changes their transmission considerably, from $1.9\%$ to $9.5\%$ at optical depth 4 in our test, so it should be included whenever LBW acts on polarised photons. The polarised BH module makes it possible to follow polarisation through the bremsstrahlung--pair cascade of a solid target within a PIC simulation.

The package has limitations that users should keep in mind; most follow from the theory it uses rather than from the implementation in EPOCH itself. NCS, NBW, and vacuum birefringence use the LCFA, which requires $a_0\gg1$ and misses finite-pulse and interference effects that the locally monochromatic approximation retains~\cite{king2023birefringence,blackburn2023}; the one-loop rates also cease to apply when $\alpha\chi_e^{2/3}$ or $\alpha\chi_\gamma^{2/3}\gtrsim1$, the so-called Ritus--Narozhny regime~\cite{fedotov2023}. For a Ti:sapphire laser of $a_0=100$ and $\lambda=800$~nm, this corresponds to an electron beam of 1.35~TeV, well beyond current and planned laser--electron-beam experiments. 

Emitted particles are collinear with their parent. Ref.~\cite{SamueleDiPiazza2026Collinearity}  showed that once emission angles, spins, and photon polarisation are resolved together, a local, instantaneous LCFA distribution is not positive definite, even in a constant crossed field, because the emission builds up over a formation region in which the electron turns through about the angle of the radiation cone. Their remedy integrates over the formation region and predicts angle-dependent circular photon polarisation and a helicity bias of the recoiling electrons, which the collinear model misses. Our angle-integrated kernels are positive, but they omit these spin--angle correlations.

Spin does not act back on the orbit (there is no Stern--Gerlach force), and radiation reaction acts on the spin only through the quantum emission events, not through a semi-classical term~\cite{seipt2023}. The BH and bremsstrahlung kernels are the high-energy, angle-integrated results of Olsen and Maximon, used only for photons above $20\,$MeV with both leptons above $10\,mc^2$, and for electrons with $50\leq\gamma\leq10^8$; outside this range particles are produced unpolarised, and spin--angle correlations are not modelled. In the polarised mode positrons also do not radiate. Diagnostic runs show that the lepton limit and this missing positron energy loss together account for the difference from the Geant4 simulation of a thick target (Sec.~\ref{sec:val-bh}). BH and NBW are treated as independent processes, which by our estimate fails when $\chi_\gamma x(1-x)\gtrsim1$, where the Coulomb and laser fields act together; the total BH cross section already changes by about $10\%$ at $\chi_\gamma=0.25$~\cite{dipiazzamilstein2012}. The no-event update for LBW assumes that the incoming photon states are uncorrelated. It includes dichroism but not the coherent part of forward light-by-light scattering, which can be comparable to the dichroism or larger and remains below the pair threshold~\cite{kotkinserbo1997} (Sec.~\ref{sec:no-transition-phys}).

A more fundamental limitation is shared by every code in Table~\ref{tab:codes}. Each particle stores one spin or Stokes vector, so the joint state of a pair cannot be represented in full. The collapse sampling method retains the correlation along the axis on which the electron spin is sampled. This reproduces the mean spins and, for BH pairs, the helicity correlation, but other correlations are lost or distorted: for NBW pairs from circularly polarised photons, the helicity correlation is $0.33$ instead of $0.07$ at an equal energy split (Fig.~\ref{fig:nbw-correlation}); for BH pairs created by circularly polarised photons, which are entangled (Sec.~\ref{sec:bethe-heitler-phys}), no assignment of two separate vectors can reproduce the state. Studying pair entanglement or Bell-type correlations would require storing the joint density matrix of each pair, or at least of selected pairs. Finally, the extra computational cost of spin-resolved QED is moderate, $12$--$19\%$ for emission in our tests (Appendix~\ref{app:timing}), but the cost of the LBW, birefringence, and BH modules has not yet been measured.

Including the spin extends the phase space from 6 to 9 dimensions. Li \emph{et al.}~\cite{Li20219dpusher} showed that, for $a_0$ of order 100 and above, the Boris and Higuera--Cary pushers need time steps of $10^{-2}\,\omega^{-1}$ or less for converged trajectories, and that a spin advanced along an inaccurate trajectory inherits its error. Their analytic pusher, which advances the momentum and spin exactly in a locally constant field, converges at time steps several to twenty times larger when the position is advanced by leapfrog, as in a PIC code. In uniform fields the spin step is as accurate as the orbit step (Sec.~\ref{sec:tbmt}), so in strong laser fields the accuracy of both is set by the orbit push, and the time step should be checked for convergence. An analytic momentum and spin pusher would relax this constraint and is left for future work.

These limitations set the directions for further work. Processes that are not yet spin-resolved could be added: pair annihilation, for which a prototype is under development; the strong-field one-step trident process; and spin- and polarisation-resolved linear Compton scattering, which EPOCH does not yet model and which SLIPs includes~\cite{dou2026fireball}. Linear Compton scattering can transfer helicity to photons that later convert through LBW~\cite{dou2026}, so it matters wherever polarised LBW does. Adding the coherent part of forward light-by-light scattering would complete the LBW no-event evolution of uncorrelated photons at order $\alpha^2$, provided that photons already represented by the grid fields are not counted twice. Rates in the locally monochromatic approximation would extend the package to $a_0\sim1$. A fully differential, screened BH kernel, which to our knowledge has not been worked out in a form suitable for sampling, would add the spin--angle correlations, and storing joint pair states would open the study of entanglement in laser-driven pair production.

With this paper as the reference for the physics and its implementation, and the EPOCH user manual for its use, the package can be applied directly to the production of polarised electron, positron, and $\gamma$-ray beams, to polarised QED cascades and pair plasmas, and to proposals for detecting vacuum birefringence and polarised photon--photon collisions. 

\begin{acknowledgments}
The authors would like to thank the Science and Technology Facilities Council (STFC) and the Engineering and Physical Sciences Research Council (EPSRC) for their funding towards this project, and the continued support of research into QED laser--plasma physics. Z.C. is supported by a studentship from the EPSRC Centre for Doctoral Training in Fusion Power (grant EP/Y035062/1), jointly funded by the Ada Lovelace Centre on behalf of STFC. All simulations within this paper were conducted on the Viking HPC supercomputer cluster at the University of York. The authors are grateful for computational support from the University of York High-Performance Computing Service, Viking and the Research Computing team.
\end{acknowledgments}

\section*{Declaration of the use of AI in preparing this manuscript}

During the preparation of this work, the authors used Claude Code (Anthropic), with the Claude Opus 5.5 model, to aid EPOCH development, prepare inputs for preliminary code testing, visualise the simulation output, and improve the language use and formatting of the manuscript. After using this tool, the authors reviewed and edited the content as needed and take full responsibility for the final publication.

\section*{Code and data availability}
\label{sec:availability}
The version of EPOCH described in this paper, with the spin and polarisation package, is archived on Zenodo~\cite{zenodo_epochspin} (\href{https://doi.org/10.5281/zenodo.24679572}{doi:10.5281/zenodo.24679572}). Its development version is available at \url{https://github.com/ZheyuanChen/epoch_dev}, and the main EPOCH distribution at \url{https://github.com/epochpic/epoch}. The input options are documented in the EPOCH user manual. The input decks of the tests in Sec.~\ref{sec:validation}, the reduced data, and the scripts that produce the figures are archived in the same Zenodo record.

\appendix

\section{Spin- and polarisation-resolved LCFA kernels}
\label{app:sfqed}

We list the nonlinear Compton scattering (NCS) and nonlinear Breit--Wheeler (NBW) kernels in the spin and Stokes conventions of Sec.~\ref{sec:conventions}. The completely resolved LCFA rates are available from Seipt and King~\cite{seiptking2020}, Chen et al.~\cite{chen2022}, and Torgrimsson~\cite{torgrimsson2021}; the expressions below use our convention conversion and agree with those results.

For comparison with Torgrimsson~\cite{torgrimsson2021}, write $q_s=-1$ for electron emission and $q_s=+1$ for positron emission. His field axes and spin labels convert to the physical components used here as
\begin{equation}
\begin{array}{ll}
 \mathrm{NCS}:&\hat E=q_s\hat\varepsilon,\quad
 \hat B=q_s\hat\beta,\quad n_0=\mathbf s_i,\quad n_1=\mathbf s_f,\\[2pt]
 \mathrm{NBW}:&\hat E=-\hat\varepsilon,\quad
 \hat B=-\hat\beta,\quad n_2=\mathbf s_-,\quad n_3=-\mathbf s_+.
\end{array}
\label{eq:sfqed-source-axes}
\end{equation}
The minus sign in $n_3$ converts the positron spinor label to physical positron spin. The local photon Stokes vector is $n_\gamma=\xi_1\varepsilon_E+\xi_2\varepsilon_2+ \xi_3\varepsilon_{EB}$, where $\xi_1$ is linear along $\hat E$, $\xi_2$ is helicity, and $\xi_3$ is diagonal linear polarisation. These are local components, related to the stored components by Eq.~\eqref{eq:stokes-frame-rotation}.

The three-particle tensor contractions follow the block subscripts:
\begin{equation}
 R_{\gamma01,ijk}n_{\gamma i}n_{0j}n_{1k},\qquad
 R_{\gamma23,ijk}n_{\gamma i}n_{2j}n_{3k}.
\end{equation}
Torgrimsson's $P_{\gamma10}$ therefore corresponds to $R_{\gamma01,ikj}$, including the common integral and prefactor. The transpose matters for antisymmetric correlations.

Use $\hbar=c=1$. The components of each physical lepton Bloch vector
are on $(\hat\varepsilon,\hat\beta,\hat v)$, and
$\boldsymbol\xi=(\xi_1,\xi_2,\xi_3)$ is the photon Stokes vector in
the local basis. Put
\begin{equation}
 R_1(z)=\frac{K_{1/3}(z)}{K_{2/3}(z)},\qquad
 R_2(z)=\frac{\int_z^\infty K_{1/3}(t)\,dt}{K_{2/3}(z)}.
 \label{eq:sfqed-bessel-ratios}
\end{equation}
For NCS let $\lambda=E_\gamma/E_{\ell,i}$,
$r=1-\lambda$, $\kappa=r+r^{-1}$, and
$z=2\lambda/(3\chi_e r)$. The charge sign $q_s=-1$ for an electron
and $+1$ for a positron. The differential kernel rate, before the
final-state projector factors, is
\begin{equation}
 \frac{dW_{\rm C}}{d\lambda\,dt}
 =\frac{\alpha m^2}{\sqrt3\pi E_{\ell,i}}K_{2/3}(z)
 \mathcal P_C,\qquad
 \mathcal P_C=F_0+\xi_1F_1+\xi_2F_2+\xi_3F_3.
 \label{eq:sfqed-nlcs-rate}
\end{equation}
The coefficients are
\begin{equation}\label{eq:sfqed-28}
\begin{aligned}
F_0&=\kappa-R_2+q_s\lambda R_1\Big(s_{i\beta}+\frac{s_{f\beta}}{r}\Big)
+(2-R_2)(s_{i\varepsilon}s_{f\varepsilon}+s_{i\beta}s_{f\beta})
+\Big(\kappa-\frac{\lambda+r^2}{r}R_2\Big)s_{iv}s_{fv},\\
F_1&=1+q_s\lambda R_1\Big(\frac{s_{i\beta}}{r}+s_{f\beta}\Big)
+\frac12\Big(\kappa-\frac{\lambda^2R_2}{r}\Big)s_{i\varepsilon}s_{f\varepsilon}
+\frac12\Big(\kappa+\frac{\lambda^2R_2}{r}\Big)s_{i\beta}s_{f\beta}
+s_{iv}s_{fv},\\
F_2&=\lambda\Big(\frac{2-\lambda}{r}-R_2\Big)s_{iv}
+\frac{\lambda(2-\lambda-R_2)}{r}s_{fv}
+q_s\lambda R_1\Big(\frac{s_{iv}s_{f\beta}}{r}-s_{i\beta}s_{fv}\Big),\\
F_3&=-q_s\lambda R_1\Big(\frac{s_{i\varepsilon}}{r}+s_{f\varepsilon}\Big)
+\frac{\lambda}{2r}\big[(2-\lambda-\lambda R_2)s_{i\beta}s_{f\varepsilon}
-(2-\lambda+\lambda R_2)s_{i\varepsilon}s_{f\beta}\big].
\end{aligned}
\end{equation}

For NBW put $x_-=E_-/E_\gamma$, $x_+=1-x_-$,
$\kappa'=x_-/x_+ + x_+/x_-$, and
$z=2/(3\chi_\gamma x_-x_+)$. Here $\chi_\gamma$ is the standard
photon quantum parameter, equal to twice EPOCH's photon parameter.
With physical electron and positron spin components $s_{-a}$ and
$s_{+a}$, the differential kernel rate is
\begin{equation}
 \frac{dW_{\rm B}}{dx_-\,dt}
 =\frac{\alpha m^2}{\sqrt3\pi E_\gamma}K_{2/3}(z)
 \mathcal P_B,\qquad
 \mathcal P_B=G_0+\xi_1G_1+\xi_2G_2+\xi_3G_3.
 \label{eq:sfqed-nbw-rate}
\end{equation}
The coefficients are
\begin{equation}\label{eq:sfqed-29}
\begin{aligned}
G_0&=\kappa'+R_2+R_1\Big(\frac{s_{+\beta}}{x_+}-\frac{s_{-\beta}}{x_-}\Big)
+(R_2-2)(s_{-\varepsilon}s_{+\varepsilon}+s_{-\beta}s_{+\beta})\\
&\quad
+\Big[\Big(\frac1{x_-x_+}-1\Big)R_2-\kappa'\Big]s_{-v}s_{+v},\\
G_1&=-1+R_1\Big(\frac{s_{-\beta}}{x_+}-\frac{s_{+\beta}}{x_-}\Big)
+\frac12\Big(\kappa'-\frac{R_2}{x_-x_+}\Big)s_{-\varepsilon}s_{+\varepsilon}
+\frac12\Big(\kappa'+\frac{R_2}{x_-x_+}\Big)s_{-\beta}s_{+\beta}
+s_{-v}s_{+v},\\
G_2&=\Big(\frac{R_2-1}{x_-}+\frac1{x_+}\Big)s_{-v}
+\Big(\frac{R_2-1}{x_+}+\frac1{x_-}\Big)s_{+v}
+R_1\Big(\frac{s_{-v}s_{+\beta}}{x_+}-\frac{s_{-\beta}s_{+v}}{x_-}\Big),\\
G_3&=R_1\Big(\frac{s_{+\varepsilon}}{x_-}-\frac{s_{-\varepsilon}}{x_+}\Big)
+\frac{(x_+ - x_- - R_2)s_{-\varepsilon}s_{+\beta}
-(x_+ - x_- + R_2)s_{-\beta}s_{+\varepsilon}}{2x_-x_+}.
\end{aligned}
\end{equation}

The final-state vectors in the polynomials ($\mathbf s_f$ and
$\boldsymbol\xi$ for NCS, $\mathbf s_\pm$ for NBW) are analysers:
they specify the final state whose probability is wanted, through the
projector $\tfrac12(1+\boldsymbol\sigma\cdot\mathbf s)$ for a lepton
and its analogue for the photon. We write each projector doubled, as
$1+\boldsymbol\sigma\cdot\mathbf s$, so that a zero vector sums over
the two final states. Setting all final-state vectors to zero
therefore gives the spin-summed NCS and NBW spectra, which for an
unpolarised incoming particle are
$\mathcal P_C=\kappa-R_2$ and $\mathcal P_B=\kappa'+R_2$. For a
polarised incoming particle they are
$\mathcal P_C=\kappa-R_2+q_s\lambda R_1s_{i\beta}$ and
$\mathcal P_B=\kappa'+R_2-\xi_1$. The rates of leptons with
$\zeta=q_ss_{i\beta}=\pm1$ and of photons with $\xi_1=\pm1$ (linearly
polarised along $\hat E$ and $\hat B$) are therefore
\begin{equation}
\begin{aligned}
 W_{\uparrow,\downarrow}&=\frac{\alpha m^2}{\sqrt3\pi E_{\ell,i}}
  \int_0^1d\lambda\,K_{2/3}(z)\,(\kappa-R_2\pm\lambda R_1),\\
 W_{E,B}&=\frac{\alpha m^2}{\sqrt3\pi E_\gamma}
  \int_0^1dx_-\,K_{2/3}(z)\,(\kappa'+R_2\mp1),
\end{aligned}
\label{eq:sfqed-inclusive-rates}
\end{equation}
where the upper signs are for $W_\uparrow$ and $W_E$, and $z$ is that
of the respective process. Each
process has two final-state particles, so the probability of a
definite pure final state is $1/4$ of the polynomial.
The linear and bilinear spin terms of $F_0$ and
$\mathcal P_B$ give the conditional final-state coefficients
used in Sec.~\ref{sec:NLCS-NBW-code}.

\section{Polarised linear Breit--Wheeler angular kernels}
\label{app:lbw-kernels}

The resolved differential cross section is given here in EPOCH's local photon Stokes convention. We derived it from the tree-level amplitudes and checked every coefficient numerically against explicit Dirac traces with spin projectors, for mixed photon states, partly polarised leptons, and random orientations. Zhao et al.\ give the fully polarised LBW cross section~\cite{zhao2022} and its angle dependence with the pair spins resolved~\cite{zhao2023}, in a different Stokes basis. After the basis conversion, our spin-summed kernel agrees with Eq.~(A3) of Ref.~\cite{zhao2023}, and our two one-lepton mean-spin numerators and two of the nine entries of the correlation matrix agree with its Eq.~(10) and Appendix~B, to $10^{-13}$. The other seven correlation coefficients printed there differ from ours. As printed, they are not symmetric under charge conjugation and give negative probabilities for some pair-spin states, whereas our matrix satisfies both conditions; we therefore attribute the difference to the printed expressions.

Work in the centre-of-momentum frame, with photon $i$ along $+z$ and photon $j$ along $-z$. Let $C_{\rm LBW}=E_\gamma/m=(1-\beta^2)^{-1/2}$, $\mu=\cos\theta$, $\nu=\sin\theta\geq0$, and $D=1-\beta^2\mu^2$. The electron's direction is $\hat L=\nu\hat x+\mu\hat z$; set $\hat T=\mu\hat x-\nu\hat z$ and $\hat N=\hat y$. Both outgoing spins use these common $T,N,L$ axes, even though the positron travels opposite to $\hat L$. The photon Stokes vectors $\boldsymbol\xi_i$ and $\boldsymbol\xi_j$ refer to right-handed transverse bases about each photon's own direction. Rotation from the stored axes into these collision bases is understood.

For compactness define five scalar functions:
\begin{equation}\label{eq:lbw-helicity-17-6}
\begin{gathered}
L=\frac{2(1+\beta)}{C_{\rm LBW}D},\quad
M=-\frac{2(1-\beta)}{C_{\rm LBW}D},\quad
U=\frac{2\beta\nu^2}{C_{\rm LBW}D},\\
V=-\frac{2\beta\nu(1+\mu)}{D},\quad
W=-\frac{2\beta\nu(1-\mu)}{D}.
\end{gathered}
\end{equation}

Also set $q=2\beta^2\nu^2/D$ and $B=2(1+\beta^2\mu^2)/D$.

The spin-summed angular kernel is
\begin{equation}\label{eq:lbw-helicity-17-9}
\mathcal K(\boldsymbol\xi_i,\boldsymbol\xi_j)=K_{00}+K_{10}(\xi_{i1}+\xi_{j1})+K_{11}\xi_{i1}\xi_{j1}
  +K_{22}\xi_{i2}\xi_{j2}+K_{33}\xi_{i3}\xi_{j3},
\end{equation}
\begin{equation}\label{eq:lbw-helicity-17-10}
\begin{gathered}
K_{00}=B+1-(1-q)^2,\qquad K_{10}=q(2-q),\\
K_{11}=-1-(1-q)^2,\qquad K_{22}=B(1-q),\\
K_{33}=2(1-q).
\end{gathered}
\end{equation}

The electron and positron one-spin numerators, in the common $(T,N,L)$ basis, are
\begin{equation}\label{eq:lbw-helicity-17-12}
\begin{aligned}
g_-^T={}&\tfrac12U(V+W)(\xi_{i2}-\xi_{j2})
 +\tfrac12(LW+MV)\xi_{i2}\xi_{j1}-\tfrac12(LV+MW)\xi_{i1}\xi_{j2},\\
g_-^N={}&-\tfrac12(LW-MV)\xi_{i2}\xi_{j3}
 +\tfrac12(LV-MW)\xi_{i3}\xi_{j2},\\
g_-^L={}&\tfrac14(L^2-M^2+V^2-W^2)\xi_{i2}
 +\tfrac14(L^2-M^2-V^2+W^2)\xi_{j2}
 +\tfrac12U(L-M)(\xi_{i2}\xi_{j1}+\xi_{i1}\xi_{j2}),
\end{aligned}
\end{equation}
\begin{equation}\label{eq:lbw-helicity-17-13}
\begin{aligned}
g_+^T={}&\tfrac12U(V+W)(\xi_{i2}-\xi_{j2})
 +\tfrac12(LV+MW)\xi_{i2}\xi_{j1}-\tfrac12(LW+MV)\xi_{i1}\xi_{j2},\\
g_+^N={}&\tfrac12(LV-MW)\xi_{i2}\xi_{j3}
 -\tfrac12(LW-MV)\xi_{i3}\xi_{j2},\\
g_+^L={}&-\tfrac14(L^2-M^2-V^2+W^2)\xi_{i2}
 -\tfrac14(L^2-M^2+V^2-W^2)\xi_{j2}\\
&-\tfrac12U(L-M)(\xi_{i2}\xi_{j1}+\xi_{i1}\xi_{j2}).
\end{aligned}
\end{equation}

For the joint-spin terms put $Q_\xi=1+\xi_{i1}\xi_{j1}-\xi_{i2}\xi_{j2}+\xi_{i3}\xi_{j3}$ and $H_\xi=\xi_{i1}\xi_{j3}-\xi_{i3}\xi_{j1}$. The nine entries of the correlation matrix $\mathsf C$ are
\begin{align}
\mathsf C_{TT}={}&\tfrac12(LM+U^2+VW)
+\tfrac12U(L+M)(\xi_{i1}+\xi_{j1})\notag\\
&+\tfrac14(L^2+M^2+2U^2-V^2-W^2)\xi_{i1}\xi_{j1}\notag\\
&+\tfrac12(LM-U^2-VW)\xi_{i2}\xi_{j2}\notag\\
&+\tfrac14(-L^2-M^2+2U^2-V^2-W^2)\xi_{i3}\xi_{j3},\label{eq:lbw-c-tt}\\
\mathsf C_{NN}={}&K_{11}+K_{10}(\xi_{i1}+\xi_{j1})+K_{00}\xi_{i1}\xi_{j1}
-K_{33}\xi_{i2}\xi_{j2}-K_{22}\xi_{i3}\xi_{j3},\label{eq:lbw-c-nn}\\
\mathsf C_{LL}={}&-\tfrac14(L^2+M^2+2U^2-V^2-W^2)
-\tfrac12U(L+M)(\xi_{i1}+\xi_{j1})\notag\\
&-\tfrac12(LM+U^2+VW)\xi_{i1}\xi_{j1}\notag\\
&-\tfrac14(L^2+M^2-2U^2+V^2+W^2)\xi_{i2}\xi_{j2}\notag\\
&+\tfrac12(LM-U^2-VW)\xi_{i3}\xi_{j3}.\label{eq:lbw-c-ll}
\end{align}
\begin{align}
\mathsf C_{TN}={}&\tfrac14(L^2-M^2-V^2+W^2)\xi_{i1}\xi_{j3}
+\tfrac14(L^2-M^2+V^2-W^2)\xi_{i3}\xi_{j1}\notag\\
&+\tfrac12U(L-M)(\xi_{i3}+\xi_{j3}),\label{eq:lbw-c-tn}\\
\mathsf C_{NT}={}&-\tfrac14(L^2-M^2+V^2-W^2)\xi_{i1}\xi_{j3}
-\tfrac14(L^2-M^2-V^2+W^2)\xi_{i3}\xi_{j1}\notag\\
&-\tfrac12U(L-M)(\xi_{i3}+\xi_{j3}),\label{eq:lbw-c-nt}\\
\mathsf C_{TL}={}&\tfrac12(LV-MW)\xi_{i1}
+\tfrac12(MV-LW)\xi_{j1}+\tfrac12U(V-W)Q_\xi,\label{eq:lbw-c-tl}\\
\mathsf C_{LT}={}&\tfrac12(MV-LW)\xi_{i1}
+\tfrac12(LV-MW)\xi_{j1}+\tfrac12U(V-W)Q_\xi,\label{eq:lbw-c-lt}\\
\mathsf C_{NL}={}&-\tfrac12(LV+MW)\xi_{i3}
+\tfrac12(LW+MV)\xi_{j3}+\tfrac12U(V+W)H_\xi,\label{eq:lbw-c-nl}\\
\mathsf C_{LN}={}&-\tfrac12(LW+MV)\xi_{i3}
+\tfrac12(LV+MW)\xi_{j3}+\tfrac12U(V+W)H_\xi.\label{eq:lbw-c-ln}
\end{align}

For outgoing spin analysers $\mathbf s_-$ and $\mathbf s_+$, the fully resolved differential cross section is
\begin{equation}\label{eq:lbw-helicity-resolved}
b(\mathbf s_-,\mathbf s_+,\boldsymbol\xi_i,\boldsymbol\xi_j)
=\tfrac14\left[\mathcal K(\boldsymbol\xi_i,\boldsymbol\xi_j)+\mathbf g_-\cdot\mathbf s_-
+\mathbf g_+\cdot\mathbf s_+
+\mathbf s_-^{\rm T}\mathsf C\mathbf s_+\right],
\end{equation}
\begin{equation}
 \frac{d\sigma}{d\Omega}
 =\frac{r_e^2\beta}{8C_{\rm LBW}^2}
 b(\mathbf s_-,\mathbf s_+,\boldsymbol\xi_i,\boldsymbol\xi_j),
 \qquad r_e=\frac{\alpha}{m}.
 \label{eq:lbw-differential-cross-section}
\end{equation}

The signs of $\mathbf g_\pm$ and $\mathsf C$ follow from the amplitude-level contraction and are confirmed by the Dirac-trace check above. The positron's longitudinal component on the common axes is the negative of its helicity component, a convention relevant when comparing with Ref.~\cite{zhao2023}.

\section{Spin- and polarisation-resolved Bethe--Heitler kernel}
\label{app:bh-kernel}

We give an amplitude-level kernel for ordinary nuclear Bethe--Heitler conversion.  It retains both outgoing spin labels and all incident Stokes components, and can be evaluated without expanding a lengthy set of angular polynomials.  This is the first Born, one-photon-exchange result for a spinless target; screening and Coulomb corrections require a specified target model~\cite{betheheitler1934,olsenmaximon1959}.

\subsection{Amplitude and kinematics}

Use $\hbar=c=1$, metric $(+---)$, and $e^2=4\pi\alpha$.  Write $\gamma(k)+Z(P)\to e^-(p_-)+e^+(p_+)+Z(P')$, with $q=P'-P=k-p_--p_+$ and $q^2<0$.  For a spinless target of mass $M_Z$ and elastic form factor $F_Z(q^2)$, define its current $J_Z^\mu=(P+P')^\mu F_Z(q^2)$.  With outgoing lepton helicities $h_-,h_+=\pm1$ and incident photon helicity $\lambda=\pm1$, the two coherent diagrams give
\begin{align}
 {\cal M}^{h_-h_+}_{\lambda}
 &=\frac{Ze^3}{q^2}J_{Z\mu}\,
 \bar u_{h_-}(p_-)\,{\cal B}^{\mu\nu}
 v_{h_+}(p_+)\,\epsilon_{\lambda\nu}(k),
 \label{eq:bh-amp}\\
 {\cal B}^{\mu\nu}
 &=\gamma^\nu
 \frac{\slashed p_--\slashed k+m}{-2p_-\cdot k}\gamma^\mu
 +\gamma^\mu
 \frac{\slashed k-\slashed p_++m}{-2p_+\cdot k}\gamma^\nu .
 \label{eq:bh-bis}\end{align}
The two terms must be added before forming the kernel.  A direct check is $k_\nu\bar u{\cal B}^{\mu\nu}v=0$; the target current obeys $q_\mu J_Z^\mu=0$.  The heavy, stationary nucleus limit replaces the current by its Coulomb component, $J_Z^\mu\simeq2M_Z\delta^\mu_0$, while $q^0\simeq0$.  Its $1/|\boldsymbol q|^4$ cross-section enhancement is then explicit.  Retaining $P'$ in Eq.~\eqref{eq:bh-amp} also covers finite recoil.  Multiplying by an atomic screening form factor is a model-dependent modification of the exchanged potential.

Use the stored photon axes $(r_1,r_2)$ of Eq.~\eqref{eq:photon-reference-axes}, which are right-handed, $r_1\times r_2=\hat n$, and $\epsilon_\lambda=(0,r_1+i\lambda r_2)/\sqrt2$. The incident density matrix in the $(+,-)$ helicity basis is
\begin{equation}
 \rho^\gamma_{\lambda\lambda'}(\boldsymbol\xi)
 =\frac12\begin{pmatrix}
 1+\xi_2&\xi_1+i\xi_3\\
 \xi_1-i\xi_3&1-\xi_2
 \end{pmatrix}_{\lambda\lambda'}.
 \label{eq:bh-rho}
\end{equation}
Here $\xi_2$ is EPOCH's circular component and $\xi_1$ is linear along $r_1$; a linear state at angle $\psi$ from $r_1$ towards $r_2$ has $(\xi_1,\xi_3)=P_L(\cos2\psi,-\sin2\psi)$, so these are EPOCH's stored components and no rotation is needed. For each lepton, $h=+1$ denotes spin along its \emph{own} momentum.

\subsection{Joint-spin and differential cross-section kernels}

At fixed final momenta, regard ${\cal M}_\lambda$ as a four-component column in the ordered pair basis $(h_-,h_+)=(++,+-,-+,--)$.  The complete unnormalised joint-spin kernel is
\begin{equation}
 {\cal R}_{ab,a'b'}(p_-,p_+;\boldsymbol\xi)
 =\sum_{\lambda\lambda'}
 {\cal M}^{ab}_{\lambda}\,
 \rho^\gamma_{\lambda\lambda'}(\boldsymbol\xi)\,
 {\cal M}^{a'b'\,*}_{\lambda'},
 \qquad a,b,a',b'=\pm.
 \label{eq:bh-joint-kernel}
\end{equation}
This $4\times4$ matrix contains the single-lepton spins and their correlations.  To exhibit every Stokes and spin coefficient without fixing a particular angular parametrisation, set $\tau_0=I_2$, $\tau_i=\sigma_i$ in the outgoing helicity bases and $X_0=I_2$, $X_1=\sigma_x$, $X_2=\sigma_z$, $X_3=-\sigma_y$ in the incident helicity basis.  Then $\rho^\gamma=\tfrac12\sum_{\mu=0}^3\xi_\mu X_\mu$ with $\xi_0=1$. Define the real, momentum-dependent coefficients
\begin{equation}
 C_{ij\mu}=\frac12
 \sum_{\lambda\lambda'}(X_\mu)_{\lambda\lambda'}
 {\cal M}_{\lambda'}^\dagger
 (\tau_i\otimes\tau_j){\cal M}_{\lambda},
 \qquad i,j,\mu=0,1,2,3.
 \label{eq:bh-coefficients}
\end{equation}
The ordering of the helicity indices in this expression follows Eq.~\eqref{eq:bh-joint-kernel}; equivalently, it is obtained by taking $\operatorname{Tr}[{\cal R}(\tau_i\otimes\tau_j)]$ and reading off the coefficient of $\xi_\mu$.  The spin-summed kernel and the probability for specified outgoing spin analysers $\mathbf s_\pm$ are
\begin{align}
 {\cal K}_{\rm BH}(\boldsymbol\xi)
 &=\operatorname{Tr}{\cal R}
   =\sum_{\mu=0}^3\xi_\mu C_{00\mu},
 \label{eq:bh-spin-summed}\\
 {\cal K}_{\rm BH}(\boldsymbol\xi,
                    \mathbf s_-,\mathbf s_+)
 &=\operatorname{Tr}\!\left[{\cal R}
   \frac{I+\mathbf s_-\cdot\boldsymbol\sigma}{2}
   \otimes
   \frac{I+\mathbf s_+\cdot\boldsymbol\sigma}{2}\right]
 =\frac14\sum_{ij\mu}
 s_{-,i}s_{+,j}\xi_\mu C_{ij\mu},
 \label{eq:bh-resolved}
\end{align}
where $s_{\pm,0}=1$.  In particular, $\langle\sigma_i^-\rangle=
\sum_\mu\xi_\mu C_{i0\mu}/{\cal K}_{\rm BH}$ and
$\langle\sigma_i^-\sigma_j^+\rangle=
\sum_\mu\xi_\mu C_{ij\mu}/{\cal K}_{\rm BH}$.
The $C_{ij\mu}$ therefore provide a complete, evaluable angular kernel, including the spin--spin terms that two independently sampled mean spins would lose.  For spin axes other than helicity, rotate the two Pauli bases before taking the traces.

With relativistically normalised states, the differential cross section for a fixed incident density matrix and unobserved final spins is
\begin{equation}
 d\sigma_{\rm BH}=
 \frac{{\cal K}_{\rm BH}(\boldsymbol\xi)}{4k\cdot P}
 (2\pi)^4\delta^{(4)}(k+P-p_--p_+-P')
 \frac{d^3p_-}{(2\pi)^3 2E_-}
 \frac{d^3p_+}{(2\pi)^3 2E_+}
 \frac{d^3P'}{(2\pi)^3 2E_{P'}}.
 \label{eq:bh-phase-space}
\end{equation}
Replace ${\cal K}_{\rm BH}$ by Eq.~\eqref{eq:bh-resolved} when both spins are analysed.  The spin-summed differential kernel can depend on $\xi_1$ and $\xi_3$ through the pair azimuth; rotational symmetry of an unpolarised target removes those terms only after full angular integration.  The $\xi_2$ term vanishes in the spin-summed Born kernel, but enters the spin-resolved coefficients and helicity transfer ~\cite{olsenmaximon1959}.  The high-energy, angle-integrated kernel of Appendix~\ref{app:bh-om}, which EPOCH uses, is a useful check; it does not determine the full angular coefficients.

\subsection{Angle-integrated high-energy kernel}
\label{app:bh-om}

\paragraph*{Joint spin kernel.}
Olsen and Maximon integrate the high-energy, small-angle cross section over both lepton directions while keeping both spins and the photon's polarisation vector $\mathbf e$~\cite[Eq.~(10.8)]{olsenmaximon1959}. With $E_\gamma=E_-+E_+$, the $z$ axis along $\hat n$, and $\mathbf s_\mp$ the electron and positron spin vectors,
\begin{equation}
\begin{split}
 d\sigma\propto{}&(E_-^2+E_+^2)\psi_1
   +\tfrac23E_-E_+\psi_2
   -(E_-^2+E_+^2)\psi_d\,s_{-z}s_{+z}\\
 &+2E_-E_+\bigl[(\psi_1-\tfrac13\psi_2)
     \mathbf s_{-\perp}\!\cdot\mathbf s_{+\perp}
     +\tfrac13\psi_2s_{-z}s_{+z}\bigr]
   -\tfrac13E_\gamma^2\psi_2\bigl(\mathbf s_{-\perp}\!\cdot
     \mathbf s_{+\perp}
     -2\operatorname{Re}\{\mathbf s_-\!\cdot\mathbf e\,
                          \mathbf s_+\!\cdot\mathbf e^*\}\bigr)\\
 &+E_\gamma\psi_1(E_-\mathbf s_-+E_+\mathbf s_+)
   \cdot(i\mathbf e\times\mathbf e^*)
   -E_\gamma\psi_d(E_+\mathbf s_-+E_-\mathbf s_+)
   \cdot(i\mathbf e\times\mathbf e^*),
\end{split}
\label{eq:bh-om-joint}
\end{equation}
where $\psi_d=\psi_1-\tfrac23\psi_2$. For a mixed photon state, $i\mathbf e\times\mathbf e^*\to\xi_2\hat n$. On the stored axes $(r_1,r_2)$ of Eq.~\eqref{eq:photon-reference-axes}, a linear state at angle $\psi$ from $r_1$ has $(\xi_1,\xi_3)=P_L(\cos2\psi,-\sin2\psi)$. Then
\begin{equation}
 2\operatorname{Re}\{\mathbf s_-\!\cdot\mathbf e\,
                     \mathbf s_+\!\cdot\mathbf e^*\}
 =\mathbf s_{-\perp}\!\cdot\mathbf s_{+\perp}
  +\xi_1(s_{-1}s_{+1}-s_{-2}s_{+2})
  -\xi_3(s_{-1}s_{+2}+s_{-2}s_{+1}),
\end{equation}
with components on $(r_1,r_2)$. The $\mathbf s_\perp\cdot\mathbf s_\perp$ terms cancel in the $E_\gamma^2\psi_2$ bracket, which is therefore purely a linear-polarisation term. Dividing by $E_\gamma^2$ and writing $x_\mp=E_\mp/E_\gamma$ gives the normalised pair state
\begin{equation}
\begin{split}
 \rho\propto{}&1+P_-s_{-z}+P_+s_{+z}+C_{zz}s_{-z}s_{+z}
 +C_\perp\mathbf s_{-\perp}\!\cdot\mathbf s_{+\perp}\\
 &+\frac{\psi_2}{3d}\bigl[\xi_1(s_{-1}s_{+1}-s_{-2}s_{+2})
  -\xi_3(s_{-1}s_{+2}+s_{-2}s_{+1})\bigr],
\end{split}
 \label{eq:bh-om-state}
\end{equation}
with $P_\mp$, $C_{zz}$, and $d$ from Eqs.~\eqref{eq:bh-spectrum} and \eqref{eq:bh-longitudinal}, and $C_\perp=2x_-x_+(\psi_1-\tfrac13\psi_2)/d$.

We note that
\begin{enumerate}[nosep]
 \item Eq.~\eqref{eq:bh-om-state} is a non-negative density matrix for all $x_-$ and photon states tried.
 \item It reproduces Olsen and Maximon's separately printed single-spin and unpolarised-photon correlation results~\cite[Eqs.~(10.9)--(10.11)]{olsenmaximon1959}.
 \item For $\psi_1=\psi_2$ it gives Eq.~\eqref{eq:bh-helicity-transfer} and $C_{zz}=(4x_-x_+-1)/(3-4x_-x_+)$.
 \item At $x_-=1$ with $\xi_2=1$ the electron is fully polarised, $P_-=1$. The state must then be a product, so $C_{zz}=P_-P_+=P_+$, which Eq.~\eqref{eq:bh-longitudinal} satisfies identically for any screening.
\end{enumerate}
For circular photons the partial transpose~\cite{peres1996} of Eq.~\eqref{eq:bh-om-state} has a negative eigenvalue at every $x_-$; it is most negative at $x_-=1/2$, about $-0.11$ with complete screening. With screening it is also slightly negative near $x_-=1/2$ for unpolarised photons.

\paragraph*{Screening functions.}
The functions $\psi_{1,2}$ are integrals of the screening function $\Gamma(\varpi)$ over the variable $\varpi=1/(1+u^2)$ (their $\xi$), with $u=p_\perp/mc$~\cite[Eq.~(8.6)]{olsenmaximon1959}:
\begin{equation}
 \psi_1=6+4\int_0^1\Gamma\,d\varpi,\qquad
 \psi_2=6+24\int_0^1\varpi(1-\varpi)\Gamma\,d\varpi .
 \label{eq:bh-om-psi}
\end{equation}
For complete screening, $\Gamma=\ln(111Z^{-1/3}/\varpi)-2-f(Z)$, so $\psi_1=4\ln(183Z^{-1/3})-4f(Z)$ and $\psi_2=\psi_1-\tfrac23$. Here $f(Z)$ is the Coulomb correction of Davies, Bethe, and Maximon~\cite{daviesbethemaximon1954}. EPOCH's BH sampler, adapted from Geant4~\cite{agostinelli2003}, parametrises the same functions as
\begin{equation}
 \psi_i=\Phi_i(\delta)-\tfrac12F(Z),\qquad
 \delta=\frac{136\,Z^{-1/3}mc^2}{E_\gamma\,x_-x_+},
 \label{eq:bh-geant4-psi}
\end{equation}
with Butcher and Messel's fits $\Phi_{1,2}(\delta)$ to the Thomas--Fermi screening functions~\cite[Eqs.~(5)--(7)]{butchermessel1960}. The screening term is $F(Z)=\tfrac83\ln Z$, plus $8f(Z)$ above 50~MeV. At complete screening, $\Phi_1(0)-F/2=4\ln(184.33Z^{-1/3})-4f$, which agrees with Olsen and Maximon's normalisation to within the fit. The spin kernel needs only ratios of $\psi_1$ and $\psi_2$, but the azimuthal asymmetry below needs their absolute values.

\paragraph*{Azimuthal asymmetry.}
When one lepton's direction is integrated out and the spins are summed, Olsen and Maximon's Eq.~(10.1) is proportional to
\begin{equation}
 \tfrac12(E_-^2+E_+^2)(3+2\Gamma)+E_-E_+
 +8E_-E_+\varpi^2\Gamma\,|\mathbf u\cdot\mathbf e|^2,
\end{equation}
where $\mathbf u$ is the observed lepton's transverse momentum in units of $mc$. For a partly linearly polarised photon, $|\mathbf u\cdot\mathbf e|^2=\tfrac12u^2[1+P_L\cos2(\varphi-\psi)]$, and $\varpi^2u^2=\varpi(1-\varpi)$. Integrating over $\varpi$ with Eq.~\eqref{eq:bh-om-psi} turns the $\varphi$-independent part into $d(x_-)/4$, the spectrum of Eq.~\eqref{eq:bh-spectrum}, and the modulated part into $\tfrac16x_-x_+(\psi_2-6)P_L\cos2(\varphi-\psi)$. Writing $P_L\cos2(\varphi-\psi)=\xi_1\cos2\varphi-\xi_3\sin2\varphi$ gives Eq.~\eqref{eq:bh-azimuth}. The formula is symmetric in the two leptons. As $\psi_{1,2}\to\infty$ at $x_-=1/2$, $A\to1/4$. A numerical integration of Eq.~(10.1) with the complete-screening $\Gamma$ reproduces the closed form for $A$ to $10^{-6}$.

\section{Spin- and polarisation-resolved bremsstrahlung kernel}
\label{app:bh-brem-kernel}

This appendix lists the bremsstrahlung kernel of Secs.~\ref{sec:bh-brem-phys} and~\ref{sec:BH-brem-code}. It is Olsen and Maximon's high-energy, small-angle result with screening and the Coulomb correction~\cite[Eqs.~(5.7), (6.29)--(6.32), and (7.2)]{olsenmaximon1959}, integrated over the final electron direction.

\subsection{Variables and screening function}

Energies are in units of $mc^2$. With incident Lorentz factor $\gamma_i$, photon energy fraction $y=E_\gamma/E_i$, $r=1-y$, and $u=|\mathbf p_i\times\hat n|/(mc)$, define
\begin{equation}
 \varpi=\frac{1}{1+u^2},\qquad
 \delta=\frac{y}{2\gamma_i(1-y)} .
\end{equation}
Here $\delta$ is the minimum momentum transfer in units of $mc$, and $\varpi$ is Olsen and Maximon's $\xi$. Olsen and Maximon use Moli\`ere's three-exponential approximation to the Thomas--Fermi atomic potential, with $(\alpha_1,\alpha_2,\alpha_3)=(0.10,0.55,0.35)$ and $(b_1,b_2,b_3)=(6.0,1.20,0.30)$. With $\beta_l=Z^{1/3}b_l/121$ and $B_l=(\beta_l\varpi/\delta)^2$, the screening function is
\begin{equation}
 \Gamma=\ln\frac1\delta-2-f(Z)
 -\frac12\sum_l\alpha_l^2\ln(1+B_l)
 +\sum_{l\neq l'}\alpha_l\alpha_{l'}\left[
 \frac{1+B_{l'}}{B_l-B_{l'}}\ln(1+B_{l'})+\frac12\right].
 \label{eq:brem-gamma}
\end{equation}
The two screening sums vanish for $B_l\to0$ (no screening): the pair $(l,l')$, $(l',l)$ cancels. They are never positive, so $\Gamma\leq\ln(1/\delta)-2-f(Z)$. The Coulomb correction is the Davies--Bethe--Maximon function~\cite{daviesbethemaximon1954}, in the same parametrisation as for pair production,
\begin{equation}
 f(Z)=a\left[\frac1{1+a}+0.20206-0.0369a+0.0083a^2-0.002a^3\right],
 \qquad a=(\alpha Z)^2 .
 \label{eq:brem-coulomb}
\end{equation}

\subsection{Cross section and its angular measure}

The spin- and polarisation-summed cross section is Eq.~\eqref{eq:brem-cross-section}, with $D=(1+r^2)(3+2\Gamma)-2r(1+4u^2\varpi^2\Gamma)$ and $u^2\varpi^2=\varpi(1-\varpi)$. The measure $d\varpi=\varpi^2\,d(u^2)$ (in magnitude) is that of Schiff's screened angular distribution as collected by Koch and Motz~\cite{kochmotz1959}, written in $\varpi$. Two independent limits fix it.
\begin{enumerate}[nosep]
 \item \emph{Spectrum.} For $\Gamma\gg1$ independent of $\varpi$, $\int_0^1D\,d\varpi\simeq2\Gamma[(1+r^2)-\tfrac23r]=2\Gamma[\tfrac43(1-y)+y^2]$, the leading-logarithm Bethe--Heitler spectrum. With the full $\Gamma$ of Eq.~\eqref{eq:brem-gamma} at $\gamma_i=10^4$ and $Z=79$, the integral agrees with Tsai's complete-screening spectrum, Eq.~\eqref{eq:brem-tsai}, to $2\times10^{-4}$ at $y=0.01$ and $0.3$, $2\times10^{-3}$ at $y=0.7$, and $1.5\times10^{-2}$ at $y=0.95$.
 \item \emph{Helicity transfer.} The same leading-logarithm integral of the circular-transfer numerator $L_bD$ below gives $2\Gamma y(1+r/3)$, so the angle-integrated transfer is $y(4-y)/(4-4y+3y^2)$, Olsen and Maximon's result~\cite[Eq.~(8.11)]{olsenmaximon1959}.
\end{enumerate}
By contrast, a measure $\varpi^2d\varpi$ would fail both tests: it gives the spectrum shape $(1+r^2)/3-r/5$ and, with the full $\Gamma$, a rate 3.5--3.8 times too small for gold between 100~MeV and 5~GeV. Because the tail of $D\,d\varpi$ falls only as $u^{-3}du$, the cut $u\leq u_{\max}$ removes a fraction of roughly $u_{\max}^{-2}$ times a logarithm of the rate: $2.6$--$4.6\,\%$ for $u_{\max}=8$, and at most $1.8\times10^{-3}$ for $u_{\max}=50$ ($Z\leq79$, $60\leq\gamma_i\leq10^5$).

\subsection{Conditional spin and Stokes coefficients}

On the event axes~\eqref{eq:brem-event-axes}, let $(s_{ix},s_{iy},s_{iz})$ be the incoming spin components. The coefficients of Eq.~\eqref{eq:brem-transfer} are
\begin{equation}
 \begin{aligned}
 D_b&=\frac{8ru^2\varpi^2\Gamma}{D}, &
 T_b&=\frac{4yr\varpi u(2\varpi-1)\Gamma}{D}, \\
 L_b&=\frac{y\bigl[(1+r)(3+2\Gamma)-2r(1+4u^2\varpi^2\Gamma)\bigr]}{D}, &
 M_b&=\frac{4r(1+\Gamma-2u^2\varpi^2\Gamma)}{D}, \\
 E_b&=\frac{4y\varpi u(2\varpi-1)\Gamma}{D}, &
 F_b&=\frac{4ry\varpi u(1-2\varpi)\Gamma}{D}, \\
 P_b&=\frac{y^2\bigl[1+8\Gamma(\varpi-\tfrac12)^2\bigr]}{D}. &&
 \end{aligned}
 \label{eq:brem-coefficients}
\end{equation}
The photon Stokes vector is $(\xi_1,\xi_2,\xi_3)=(-D_b,\,T_bs_{ix}+L_bs_{iz},\,0)$ on $(\mathbf a_1,\mathbf a_2)$, in EPOCH's component order of Sec.~\ref{sec:conventions}. The coefficients follow from tracing Eq.~(5.7) of Ref.~\cite{olsenmaximon1959} over the final electron spin or the photon polarisation, and dividing by the common positive $D$. The following properties check these expressions.
\begin{itemize}[nosep]
 \item An independent evaluation of Eq.~(5.7), traced over the unobserved states, agrees with Eq.~\eqref{eq:brem-coefficients} to $2\times10^{-12}$, and the resulting states lie inside the Bloch ball. This was checked for $y=0.04$--$0.9$, $u=0$--$50$, and polarised and unpolarised incoming spins.
 \item Soft limit: as $y\to0$, $D\to4(1+\Gamma-2u^2\varpi^2\Gamma)$, so $M_b\to1$ and $E_b,F_b,P_b\to0$; a soft photon leaves the spin unchanged.
 \item Hard limit: as $y\to1$, $D\to3+2\Gamma$ and $L_b\to1$; the hardest photons carry the full longitudinal polarisation.
 \item Parity and the absence of terms odd under naive time reversal: $\xi_3=0$, and neither $\boldsymbol\xi$ nor the in-plane spin components depend on $s_{iy}$, the component normal to the emission plane. Only $s_{iy}$ itself is rescaled, by $M_b$.
 \item Forward emission: at $u=0$, $D_b=T_b=E_b=F_b=0$; the emission plane is then undefined, and the photon's reference axis is used instead, $\mathbf a_1=r_1$.
\end{itemize}
The event-plane Stokes vector is rotated to the stored reference axes $(r_1,r_2)$ of Eq.~\eqref{eq:photon-reference-axes} with the inverse of Eq.~\eqref{eq:stokes-frame-rotation}, taking $e_1=\mathbf a_1$; $\xi_2$ is unchanged.

\section{Loop corrections and the no-event evolution}
\label{app:vacuum-birefringence-kernel}

This appendix supplements Sec.~\ref{sec:no-transition-phys}. It shows how the optical theorem relates the loop diagrams to the event rates, gives the spin-dependent part of the lepton loop and the polarisation-dependent part of the photon loop in a locally constant crossed field (LCFA), and then states EPOCH's birefringence phase and combined no-event map. The loop kernels describe forward scattering, not the production of real final states. Their use in a finite pulse is local; for the photon, it does not include nonlocal frequency effects~\cite{dinu2014,king2023birefringence}. We take $\hbar=c=1$ and $e^2=4\pi\alpha$, except where physical units are stated.

\subsection{Optical theorem with spin and polarisation}
\label{app:optical-theorem}

We follow the standard treatment of the optical theorem and of the cutting of loop diagrams in Sec.~7.3 of Peskin and Schroeder~\cite{peskin1995}, and keep the spin and polarisation indices. Write the scattering operator as $S=1+iT$. Unitarity, $S^\dagger S=1$, gives $-i(T-T^\dagger)=T^\dagger T$. Take both sides between one-particle states of the same momentum, with spin or polarisation indices $s$ and $s'$, and insert a complete set of final states $f$. With the common normalisation factors removed,
\begin{equation}
 -i\,(T-T^\dagger)_{s's}=\sum_f T_{fs'}^{*}\,T_{fs}.
 \label{eq:optical-theorem}
\end{equation}
The left-hand side is the absorptive part of the forward amplitude. For a matrix in spin or polarisation this means its anti-Hermitian part; for a single diagonal element it is $2\operatorname{Im}T_{ss}$. At leading order, it comes from the one-loop diagrams of Sec.~\ref{sec:no-transition-phys}. On the right-hand side, the final states at order $\alpha$ are a lepton and a photon (NCS) or an electron--positron pair (NBW); one-particle final states contribute only at order $\alpha^2$. In terms of diagrams, cutting the loop and putting the cut lines on shell gives the NCS or NBW amplitude times its conjugate. Both processes are kinematically forbidden in vacuum and become possible in the background field, which dresses the cut lepton lines. The same relation holds for the forward amplitudes of LBW, with a second photon, and of BH pair production and bremsstrahlung, with a nucleus. There, $s$ and $s'$ label the spin or polarisation states of the incoming particles, and the leading absorptive part that corresponds to each process comes from the cut described in Sec.~\ref{sec:no-transition-phys}.

To obtain rates, consider a time $\Delta t$ that is long compared with the formation time, but short enough that the field is nearly constant and the state changes little. The no-event amplitude is then $S\simeq1-iK\Delta t$ with $K=H-i\Gamma/2$, so that $T=-K\Delta t$. The left-hand side of Eq.~\eqref{eq:optical-theorem} becomes $i(K-K^\dagger)\Delta t=\Gamma\Delta t$, and the right-hand side is $\Delta t\int d\Phi\,J^\dagger J$. This gives
\begin{equation}
 \Gamma=\int d\Phi\,J^\dagger J,
 \label{eq:optical-theorem-rate}
\end{equation}
which is Eq.~\eqref{eq:no-transition-rate-operator} for one process. The same matrix $\Gamma$ therefore sets the event rate, $W=\operatorname{tr}(\rho\Gamma)$, and the filter on the particles without an event. $H$ cancels, so the optical theorem does not determine the coherent part. That requires the real part of the loop itself, or a dispersion relation, which relies on causality and may need subtractions. The theorem also gives only rates summed over the final states; spectra and final spins require the resolved kernels of Appendix~\ref{app:sfqed}.

\subsection{Lepton self-energy: no-emission filter and anomalous moment}
\label{app:lepton-loop}

Let $E_\ell=\gamma m$ be the lepton energy, $z=[\lambda/(\chi_e(1-\lambda))]^{2/3}$ as in Eq.~\eqref{eq:amm-chi}, and
\begin{equation}
 f(z)=\operatorname{Ai}(z)-i\operatorname{Gi}(z),
 \label{eq:airy-scorer}
\end{equation}
where $\operatorname{Gi}$ is the Scorer function. The absorptive part follows from the optical theorem. The spin-dependent rate is the integral of the term $q_s\lambda R_1s_{i\beta}$ of $F_0$ in Eq.~\eqref{eq:sfqed-28}. With $K_{1/3}(\tfrac23z^{3/2})=\sqrt3\,\pi\operatorname{Ai}(z)/\sqrt z$, it is
\begin{equation}
 \overline W_CA_C
 =\frac{\alpha m^2}{\sqrt3\,\pi E_\ell}\int_0^1d\lambda\,
   \lambda K_{1/3}\bigl(\tfrac23z^{3/2}\bigr)
 =\frac{\alpha m^2}{E_\ell}\int_0^1d\lambda\,
   \frac{\lambda\operatorname{Ai}(z)}{\sqrt z}.
 \label{eq:lepton-absorptive}
\end{equation}
The anomalous moment of Eq.~\eqref{eq:amm-chi} is the same integral with $\operatorname{Gi}$ in place of $\operatorname{Ai}$, up to its prefactor. The spin-dependent parts of $H_\ell^{\rm NCS}$ and $\Gamma_\ell^{\rm NCS}$ in Eq.~\eqref{eq:no-event-lepton-generator} therefore combine into
\begin{equation}
 \Bigl(H_\ell^{\rm NCS}-\frac i2\Gamma_\ell^{\rm NCS}\Bigr)_{\rm spin}
 =-\frac{i\alpha m^2}{2E_\ell}\int_0^1d\lambda\,
   \frac{\lambda f(z)}{\sqrt z}\;\mathbf n_C\cdot\boldsymbol\sigma .
 \label{eq:lepton-complex-kernel}
\end{equation}
Since $if=\operatorname{Gi}+i\operatorname{Ai}$, the Scorer function gives the anomalous moment and the Airy function the spin asymmetry of the NCS rate.

\subsection{Photon polarisation operator: dichroism and birefringence}
\label{app:photon-loop}

The standard photon quantum parameter is $\chi_\gamma=e\sqrt{-(F^{\mu\nu}k_\nu)^2}/m^3$. Let the local linear axes $(E,B)$ be the effective electric axis $\hat E$ and $\hat B=\hat E\times\hat n$, as in Sec.~\ref{sec:conventions}. Let $\mu_E^2$ and $\mu_B^2$ be the renormalised, on-shell polarisation-operator eigenvalues. They change the dispersion relations of the two modes to $\omega^2=\mathbf k^2+\mu_{E,B}^2$. At fixed $\mathbf k$, the energies shift by $\mu_{E,B}^2/(2\omega)$, which are the eigenvalues of $H_\gamma^{\rm NBW}-i\Gamma_\gamma^{\rm NBW}/2$ in Eq.~\eqref{eq:no-event-photon-generator}. The $E$ and $B$ modes thus acquire the amplitude factors $\exp[-i\mu_{E,B}^2\Delta t/(2\omega)]$, respectively. The real parts determine the phase; the negative imaginary parts give positive NBW rates, $W_{E,B}=-\operatorname{Im}\mu_{E,B}^2/\omega$. $\Gamma_\gamma^{\rm NBW}$ is diagonal in this basis because the NBW kernel summed over the pair spins, $\kappa'+R_2-\xi_1$ (Appendix~\ref{app:sfqed}), contains neither $\xi_2$ nor $\xi_3$. The common, polarisation-independent part of the eigenvalues does not enter the normalised Stokes update.

The difference has a particularly short Airy--Scorer form.  Set $x\in(0,1)$, the momentum fraction of the virtual electron (as $x_-$ for NBW), and $z=[\chi_\gamma x(1-x)]^{-2/3}$. With $f$ of Eq.~\eqref{eq:airy-scorer}, in the causal one-loop prescription, the eigenvalue difference is
\begin{equation}
 \boxed{\displaystyle
 \Delta\mu^2(\chi_\gamma)
 \equiv\mu_B^2-\mu_E^2
 =2i\alpha m^2\int_0^1dx\,\frac{f'(z)}{z}.}
 \label{eq:vb-complex-kernel}
\end{equation}
This has the same structure as Eq.~\eqref{eq:lepton-complex-kernel}, with $f'$ in place of $f$. It is the polarisation-dependent part of the crossed-field photon self-energy; it can also be obtained by sewing the two NBW helicity vertices with a causal virtual-pair propagator.  The vacuum subtraction is implicit in the renormalised eigenvalues and cancels in their difference.  An equivalent representation of the crossed-field forward amplitude, as an integral over relative light-front time and, in the locally constant approximation, in terms of Airy and Scorer functions, is given in Eqs.~(45) and (46) of Ref.~\cite{dinu2014}.  Explicitly,
\begin{align}
 \operatorname{Re}\Delta\mu^2
 &=2\alpha m^2\int_0^1dx\,
                \frac{\operatorname{Gi}'(z)}{z},
 \label{eq:vb-real-kernel}\\
 \operatorname{Im}\Delta\mu^2
 &=2\alpha m^2\int_0^1dx\,
                \frac{\operatorname{Ai}'(z)}{z}.
 \label{eq:vb-imag-kernel}
\end{align}
The second line can be checked with the optical theorem. The $E$ and $B$ modes have $\xi_1=\pm1$, respectively, so the NBW kernel gives
\begin{equation}
 W_B-W_E
 =\frac{2\alpha m^2}{\sqrt3\,\pi\omega}\int_0^1dx\,
   K_{2/3}\bigl(\tfrac23z^{3/2}\bigr)
 =-\frac{2\alpha m^2}{\omega}\int_0^1dx\,
   \frac{\operatorname{Ai}'(z)}{z}
 =-\frac{\operatorname{Im}\Delta\mu^2}{\omega},
 \label{eq:photon-absorptive}
\end{equation}
where $\operatorname{Ai}'(z)=-zK_{2/3}(\tfrac23z^{3/2})/(\sqrt3\,\pi)$. The two integrands agree at every $x$. This is a property of these LCFA expressions; the optical theorem requires only the integrals to agree. Since $\operatorname{Ai}'(z)<0$ for $z>0$, $W_B>W_E$ under the mode labelling used here.

For $\chi_\gamma\ll1$, the Euler--Heisenberg limit gives
\begin{equation}
 \frac{\operatorname{Re}\mu_E^2}{\alpha m^2}
 \simeq-\frac{8\chi_\gamma^2}{90\pi},\qquad
 \frac{\operatorname{Re}\mu_B^2}{\alpha m^2}
 \simeq-\frac{14\chi_\gamma^2}{90\pi},\qquad
 \frac{\operatorname{Re}\Delta\mu^2}{\alpha m^2}
 \simeq-\frac{\chi_\gamma^2}{15\pi}.
 \label{eq:vb-weak-field}
\end{equation}
This fixes the relative sign, not just the magnitude.

\subsection{EPOCH phase and combined no-event map}
\label{app:vb-epoch-map}

In physical units let $\epsilon_\gamma=E_\gamma/(mc^2)$ and $\tau_C=\hbar/(mc^2)$. 
Define the table function
\begin{equation}
 G(\chi_\gamma)=
 \frac{\operatorname{Re}\Delta\mu^2(\chi_\gamma)}
      {\alpha m^2c^4}
 =2\int_0^1dx\,\frac{\operatorname{Gi}'(z)}{z},
 \qquad z=[\chi_\gamma x(1-x)]^{-2/3}.
 \label{eq:vb-table-kernel}
\end{equation}
The relative phase of Eq.~\eqref{eq:vacuum-birefringence-stokes} in a step of duration $\Delta t$ is then
\begin{equation}
 \phi=\delta_E-\delta_B
 =\frac{\alpha\Delta t}{2\tau_C\epsilon_\gamma}
   G(\chi_{\gamma}).
 \label{eq:vb-epoch-phase}
\end{equation}
The dimensionless function $G$ is signed: in particular, its weak-field limit is $-\chi_\gamma^2/(15\pi)$, so interpolation should preserve possible zero crossings rather than take the logarithm of $G$.

The combined map follows from the amplitudes of Eq.~\eqref{eq:vacuum-birefringence-jones}. As in Sec.~\ref{sec:no-transition-phys}, put $\kappa=\overline W_{\rm NBW}A_{\rm NBW}\Delta t=(W_B-W_E)\Delta t/2$ and $T=\tanh\kappa$, and let $D=1+T\xi_1$. For fixed local eigenaxes and rates, the normalised survivor Stokes map is
\begin{equation}
 \xi_1'=\frac{\xi_1+T}{D},\qquad
 \begin{pmatrix}\xi_3'\\\xi_2'\end{pmatrix}
 =\frac{\sqrt{1-T^2}}{D}
 \begin{pmatrix}\cos\phi&-\sin\phi\\
                 \sin\phi&\cos\phi\end{pmatrix}
 \begin{pmatrix}\xi_3\\\xi_2\end{pmatrix},
 \label{eq:vb-combined-map}
\end{equation}
and its survival probability is
\begin{equation}
 P_{\rm surv}=e^{-(W_E+W_B)\Delta t/2}
  \left[\cosh\kappa
       +\xi_1\sinh\kappa\right].
 \label{eq:vb-survival}
\end{equation}
For $\phi=0$, Eq.~\eqref{eq:vb-combined-map} is the dichroic filter, the finite-step solution of Eq.~\eqref{eq:no-transition-nbw}; for $T=0$, it is the birefringent rotation of Eq.~\eqref{eq:vacuum-birefringence-stokes}. It holds for fixed axes; changing field axes require a rotation into the new local basis before the next step. EPOCH supplies this phase from a table of $G$ in the polarised-photon propagation model of Sec.~\ref{sec:VB-code}.

\section{How the errors are estimated}
\label{app:errors}

Emission and pair creation are sampled at random, so every average over EPOCH's macroparticles has a statistical error. For a quantity $x_i$ carried by macroparticles of weight $w_i$ (a spin component, a Stokes parameter, $P_\parallel$), we quote the weighted mean $\bar x=\sum_iw_ix_i/\sum_iw_i$ and its standard error $\sigma_{\bar x}=(V/N_{\rm eff})^{1/2}$, where $V=\sum_iw_i(x_i-\bar x)^2/\sum_iw_i$ and $N_{\rm eff}=(\sum_iw_i)^2/\sum_iw_i^2$ is the effective number of macroparticles; for equal weights this is the usual standard deviation divided by $\sqrt N$. Spectra have Poisson errors, and a degree of polarisation $\Pi$ from $N$ photons has the error $[(1-\Pi^2)/N]^{1/2}$. These estimates treat the macroparticles as independent. Particles with a common history, such as the two leptons of a pair or a cascade branch, are not, so cascade yields carry no error bars, and runs that compare two settings take their errors from the scatter of independent seeds. The fitted $s_\infty$ and $\tau$ of Sec.~\ref{sec:st} come from successive dumps of the same particles; eight independent copies of the $\chi_e=0.1$ beams show that their fit errors should be roughly doubled. The T-BMT and plane-wave birefringence tests involve no random numbers, and their ``errors'' are deviations from the reference solution. Values read by eye from published figures, marked ``about'' in the text, are good to $10$--$20\%$ on a logarithmic axis and to a few hundredths on a linear one.

\section{Run time of the emission options}
\label{app:timing}

Two options change the cost of the emission step: the emission sub-steps (on by default) follow several emissions within one time step, and the exact two-state decrement (off by default) uses the exact survival probability of the two spin states in the optical depth. Both do more work when a lepton emits often within one step. Table~\ref{tab:timing} gives their cost.

\begin{table}[t]
\centering
\caption{Ratios of the time per step between the emission modes, against $\chi_e$ and the mean number of emissions per electron per step, $W\Delta t$. 1\,GeV electrons gyrate in a uniform magnetic field with radiation reaction off, in a $256\times256$ periodic box with $4.19\times10^6$ electrons, for 2000 steps of 0.05\,fs on 32 ranks; emissions change the spins but create no photons. Errors are the standard errors of three repeats. Modes: L, legacy step (at most one emission per step); S, sub-steps; 1 and 2, linear and exact two-state decrement of the optical depth; U and UL, spin-averaged QED with and without sub-steps. S1/L1: cost of the sub-steps; S2/S1: cost of the exact decrement with sub-steps; S2/L1: both options against neither; U/UL: sub-steps with spin-averaged QED; L1/UL: spin QED against spin-averaged QED.}
\label{tab:timing}
\small
\begin{tabular}{@{}ccccccc@{}}
\toprule
$\chi_e$ & $W\Delta t$ & S1/L1 & S2/S1 & S2/L1 & U/UL & L1/UL \\
\midrule
0.1 & 0.019 & $1.05\pm0.05$ & $1.07\pm0.07$ & $1.13\pm0.07$
  & $1.02\pm0.05$ & $1.19\pm0.04$ \\
0.3 & 0.053 & $0.99\pm0.06$ & $1.06\pm0.05$ & $1.04\pm0.08$
  & $1.09\pm0.08$ & $1.19\pm0.08$ \\
1 & 0.150 & $0.99\pm0.07$ & $1.15\pm0.02$ & $1.13\pm0.09$
  & $1.04\pm0.11$ & $1.17\pm0.10$ \\
3 & 0.360 & $1.12\pm0.03$ & $1.21\pm0.11$ & $1.37\pm0.13$
  & $1.02\pm0.04$ & $1.14\pm0.05$ \\
10 & 0.885 & $1.29\pm0.01$ & $1.33\pm0.03$ & $1.72\pm0.04$
  & $1.05\pm0.05$ & $1.12\pm0.05$ \\
30 & 1.935 & $1.90\pm0.14$ & $1.48\pm0.05$ & $2.82\pm0.19$
  & $1.42\pm0.05$ & $1.13\pm0.08$ \\
\bottomrule
\end{tabular}
\end{table}

Up to $W\Delta t=0.15$ ($\chi_e\le1$) the sub-steps cost nothing measurable and the exact decrement at most $15\%$; above, the cost grows linearly with $W\Delta t$, and at $W\Delta t=1.9$ the two options together make a step $2.8$ times slower. The legacy step is cheaper there only because it drops every emission after the first in a step; to be accurate it needs a time step about 13 times shorter at $\chi_e=30$. Spin QED costs $12$--$19\%$ more than spin-averaged QED. These runs create no photons, so in production runs, where photons are pushed and decay, the ratios are smaller. The cost of the polarised LBW, VB, and BH modules has not been measured yet.

\bibliography{references}

\end{document}